\documentclass[aps,prx,reprint,amsmath,amssymb,nofootinbib,longbibliography]{revtex4-2}
\usepackage[T1]{fontenc}
\usepackage{lmodern,graphicx,bm,xcolor}
\definecolor{ink}{HTML}{145689}
\usepackage[colorlinks=true,allcolors=ink,pdfencoding=auto]{hyperref}
\hypersetup{pdftitle={Learning to Control Topological Correlations in Superconducting Neural Fields},pdfauthor={A. Barış Özgüler}}
\newcommand{\ue}{\ensuremath{\mu\mathrm{eV}}}
\newcommand{\avg}[1]{\langle #1\rangle}
\newcommand{\KL}{D_{\mathrm{KL}}}
\newcommand{\Var}{\operatorname{Var}}
\newcommand{\Cov}{\operatorname{Cov}}

\newcommand{\od}{\mathcal{O}}
\newcommand{\vd}{\boldsymbol}

\hypersetup{hypertexnames=false,bookmarksnumbered=true}
\begin{document}
\title{Learning to Control Topological Correlations\\in Superconducting Neural Fields}
\author{A. Bar{\i}\c{s} \"Ozg\"uler}
\email{barisozguler@geeqchiqtech.com}
\affiliation{GeeQChiQ Technologies LLC, Berkeley, California, USA}
\affiliation{Haas School of Business, University of California, Berkeley, California 94720, USA}
\date{December 22, 2026}
\begin{abstract}
We control vortex pairing in simulated multiterminal Josephson junction arrays while keeping the distribution of global coherence close to a prescribed target. A neural controller inspects each phase configuration before choosing a perturbation. Its task is to set how often every possible pairing of vortices and antivortices requires at least one long link. Near the ordering crossover, the controller can make this event more frequent in fields of lower coherence or reverse the ordering. For both requests at two gate settings, simultaneous error bounds establish an advantage over every field-independent mixture of the same perturbations. An affine softmax controller with the same inputs performs comparably. The policies transfer between gates at the tested array size and crossover scale. Changing the size or temperature reduces their accuracy. We also prove an exact limit on inference from a binary phase measurement. Local readings predict vortex activity, yet reflection symmetry hides the direction of circulation even from a complete ideal binary snapshot. The array thus provides a model for topological neural network field theory in which the measurement limits and the attainable control can both be quantified.
\end{abstract}
\maketitle

\section{Introduction}
A smooth wave and a widely separated vortex pair can suppress global superconducting coherence by the same amount. Around every elementary loop the smooth wave has zero winding. The vortex and antivortex carry opposite windings around their cores. A generator calibrated to the frequency of weak coherence can therefore assign the wrong probability to a vortex configuration.

Neural network field theory (NNFT) describes a probability distribution on fields through a network and a measure on its parameters~\cite{halverson,neurons,actions,width}. For a compact phase field, the distribution includes discrete winding data~\cite{ferko,compact}. Earlier work identifies phases and defects~\cite{melko,beach,learnxy,correlator,generative}, generates XY configurations with vortex observables~\cite{zhangxy}, and uses topological moves in lattice sampling~\cite{winding}. We make a topological correlation the target of generation. We control how often a distant partner is necessary in each of two groups defined by global coherence.

Multiterminal Josephson junctions (MTJJs) give us a microscopic model for this task. Four superconducting phases couple through a common electronic region~\cite{mt,graziano,cohen,quartet,transport}. Gates tune their joint energy, and neighboring junctions share islands. In a parallel-branch geometry we change a four-phase correlation while preserving every three-site marginal. A simpler single-path array lets us train and test a controller that reads all the phases.

A vortex carries the integer winding of the phase around a lattice face~\cite{beach}. We call the association between global coherence and the spatial arrangement of these charges a topological correlation. Section~\ref{sec:phase} defines the charge, and Eq.~\eqref{eq:association} specifies the correlation.

We simulate classical phase configurations and run the neural model in software. Equilibrium samples provide a benchmark for thermal generation. In the control experiment we instead specify a joint target and measure how closely the generator attains it.

The key decision is whether to choose the perturbation before or after inspecting the field. At two gate settings, a controller that inspects the field reverses the association between coherence and vortex separation [Fig.~\ref{fig:steering}]. For both reversal requests we bound the error of every fixed mixture of the same actions. This comparison tests the value of conditioning the intervention on the configuration and its proposed placement.

\section{Winding numbers of the lattice phase field}

\label{sec:phase}
The four terminals in Fig.~\ref{fig:field}(a) are indexed in the order southwest, northeast, southeast, northwest. With $q$ angles per island and $\theta_i=2\pi n_i/q$, the finite Gibbs measure is
\begin{equation}
 P_g(\theta)=Z_g^{-1}\exp[-S_g(\theta)],\quad
 S_g=\sum_c U_{g,c}(\theta_c).
 \label{eq:gibbs}
\end{equation}
The dimensionless action of one path is its electronic free energy divided by $u=k_BT$, up to an additive constant. We compute this energy using finite-temperature Green functions for a $130$ nm square normal region with four $40$ nm contacts~\cite{transport}. We neglect charging dynamics, magnetic screening, and electronic paths connecting distinct normal regions. The Supplemental Material (SM) gives the microscopic inputs and the controlled single-path experiment.

\subsection{Loop degree and vortex charge}
Write $a_i=\theta_i/(2\pi)$ in turns and $z_i=e^{2\pi i a_i}\in S^1$. For an oriented closed lattice path $C$ with no antipodal neighbors, join successive $z_i$ along the shorter arcs of $S^1$. The interpolated loop $f_C:S^1\to S^1$ has degree
\begin{equation}
 W(C)=\deg f_C=\sum_{(i,j)\in C}\beta_{ij}\in\mathbb Z,
 \label{eq:loopdegree}
\end{equation}
where $\beta_{ij}$ is the unique representative of $a_j-a_i$ in $(-1/2,1/2)$. The differences telescope up to integers, and the sum gives the net change of a continuous lift in turns. This integer labels the class in $\pi_1(S^1)\cong\mathbb Z$. We use the standard lattice vortex convention~\cite{beach}.

For a counterclockwise face boundary $\partial c$, set $v_c=W(\partial c)$. With $D_\mu$ the forward lattice difference and $\beta_\mu$ the corresponding directed bond, the charges and the periods along the two reference cycles are
\begin{align}
 v&=D_x\beta_y-D_y\beta_x,\\
 w_x&=\sum_x\beta_x(x,0),\qquad w_y=\sum_y\beta_y(0,y).
\end{align}
A positive unit charge is a vortex and a negative one an antivortex. Interior edges cancel in any sum of face windings. Thus the net charge on a torus vanishes, and moving a loop across a charged face changes its winding by the oriented charge. In a vortex-free field the periods depend only on the homology classes of the two cycles.

The degree is constant under continuous changes of the phases that avoid antipodal bonds on the loop. At a phase difference of $\pi$ the two arcs tie. For even $q$ the decoder assigns $-1/2$ to such a forward bond and $+1/2$ to its reverse. We exclude tied faces from the signed readout. The $17$-angle control experiment has no ties.

\subsection{Compact field coordinates}

Resolve $\beta=D\psi+A(v,w)$ with $\psi$ of mean zero and $A$ divergence free. The longitudinal projection at nonzero momenta fixes the Fourier coefficients $\widehat\psi$. The curl and two reference periods fix $A$. With parameters $\eta=(a_0,\widehat\psi,v,w)$ the network evaluates a Fourier layer, adds a line integral and wraps the result,
\begin{equation}
 {\cal D}_i(\eta)=2\pi\left[a_0+\psi_i-\psi_0+
              \sum_{\ell\in\gamma_{0i}} A_\ell\right]\bmod 2\pi .
\end{equation}
Integer loop degrees make the decoded phase path independent modulo $2\pi$. On the allowed principal bonds and clock phases this map is invertible (SM, Appendix~\ref{supplement:app:map}). The parameter weights are proportional to $\exp[-S_g({\cal D}\eta)]$. For observables $O$ we obtain
\begin{equation}
 {\cal Z}_g[J]=
 \frac{\sum_\eta e^{-S_g({\cal D}\eta)+J\cdot O({\cal D}\eta)}}
 {\sum_\eta e^{-S_g({\cal D}\eta)}} .
\end{equation}
Each allowed field has exactly one representation. The parameter count grows with the volume, and generation still requires sampling a correlated measure. We learn the cell energy and the approximate distribution of long wavelengths separately.

\begin{figure*}[t]
\centering
\includegraphics[width=.99\textwidth,height=.684\textheight,keepaspectratio]{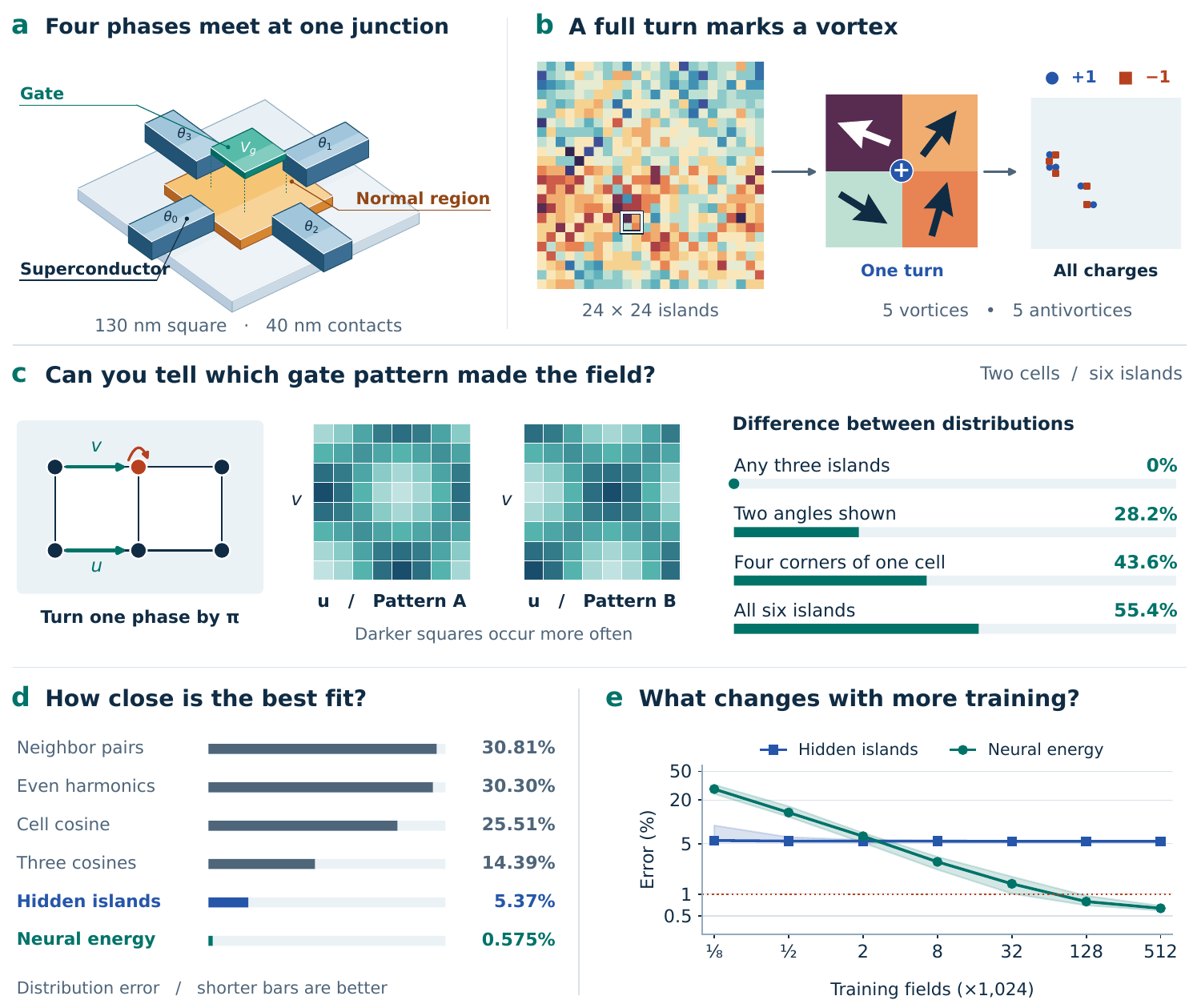}
\caption{\label{fig:field}Reading a phase field. (a) Four contacts share a normal region. Heights and gate placement are schematic. (b) Colors give the phase relative to the circular mean in a $24\times24$ single-path field with 17 angles. The four arrows in the boxed face turn once when followed around the square. The right map shows all five charges of each sign. (c) A separate six-site strip has eight branches per face and eight angles per site. Horizontal ($u$) and vertical ($v$) map coordinates are the directed bond angles shown at left. Bars give total variation (TV) between programs. The two-angle maps retain only part of the information in the four phases. (d) Population fits to program A. (e) Medians and full ranges over 24 training sets. The dotted line marks 1\% TV. The neural median at 131\,072 fields is 0.788\%. All strip probabilities use exact normalization.}
\end{figure*}

The two geometries in Fig.~\ref{fig:field} isolate different sources of information. Full phases fix the circulation on every face. Restricting the measurement to a subset of sites or to one bit per site creates distinct ambiguities.

\subsection{A four-phase correlation invisible to triples}
Consider first eight parallel branches per face. Use the onsite levels $H=1.3407103$ and $L=1.3339103$ meV at $u=1.225\,\ue$. These are distinct from the two single-path gates used below.

Let $\phi$ contain the three relative terminal phases measured from the first terminal. We sum eight positive branch contributions in parallel, with offsets $\pi b$ for $b\in\{0,1\}^3$. The ideal program has action
\begin{equation}
 U(\phi)=\sum_b U_{\sigma(b)}(\phi+\pi b),
 \quad \sigma(b)=\begin{cases}H& |b|\ \mathrm{even},\\ L& |b|\ \mathrm{odd}.\end{cases}
 \label{eq:program}
\end{equation}
Here $|b|$ counts ones, and $H,L$ denote the higher and lower onsite energies given above. Filtering by parity retains relative harmonics with indices all even or all odd. In particular, shifting any two terminal phases by $\pi$ permutes branches of the same parity, even when one terminal is the reference. Shifting a whole row or column thus costs zero action. Its effect on the observation is a line of flipped signs. This is related to the subsystem symmetry of plaquette spin models~\cite{plaq}.

Call the assignment in Eq.~\eqref{eq:program} A and its interchange of $H,L$ B. These labels refer to branch patterns here. For even clock size and even torus side, a site shift $\theta_{xy}\mapsto\theta_{xy}+\pi xy$ interchanges the uniform programs because every face has an odd number of shifted corners. The same site shift works on the open strip used below, where a row or column still meets each incident face in two sites. On any three or fewer observed sites the shifts can be canceled by flipping whole rows and columns. Indeed, a site specifies an edge between its row and column. Three distinct edges cannot contain a cycle in this bipartite graph, so one may solve the required flip equations successively along each tree. The two programs therefore have identical marginals on those sites, whereas a four-phase cosine around one face reverses sign.

This construction supplies a small benchmark for a learned field action. With eight clock angles on an open two-cell strip, enumeration of all $8^6$ states gives total variation distance (TV) $0.554$ between the programs. A single face retains $0.436$ and the largest TV over the twenty triples is below $10^{-12}$. Reducing one branch gain by $5\%$ per cell raises the maximum to $0.0147$. Thus the exact equality relies on the circuit symmetry.

With exact normalization on the strip, the learned energy in Fig.~\ref{fig:field} reaches a median full-law TV of $0.788\%$ over 24 fits to 131\,072 training draws. It uses six pair cosines per face, sixteen hidden tanh units and a linear output averaged over even phase shifts by $\pi$. This error measures the fit on the strip. Sampling on a torus introduces a separate finite-run error. Auxiliary islands with pairwise interactions can also induce higher-order potentials on observed sites (Fig.~\ref{extended:fig:comparison}).

\subsection{Reflection fixes the limit on circulation inference}
For the twelve-angle array let $s_i$ record whether $n_i$ lies in the first or the second half of the clock. A face counts as active if its charge has magnitude one and no bond is antipodal. An ambiguous face contributes zero to the active fraction.

The ideal action table is invariant under phase reversal. The reflection $n_i\mapsto5-n_i\bmod12$ combines reversal with a common rotation. It fixes every observed sign while reversing all unambiguous circulations. Thus, for the ideal law, at every sign configuration of positive probability,
\begin{equation}
 {\mathbb E}\big[v_c\,\mathbf1_{\rm unambiguous}\mid s\big]=0 .
 \label{eq:reflection}
\end{equation}

For every sign pattern with positive probability and nonzero conditional activity, the two circulation directions are equally probable on an active face. Even the Bayes classifier supplied with the entire sign field achieves accuracy $1/2$. This limit applies to every architecture under the ideal law.

\begin{figure*}[t]
\centering
\includegraphics[width=.87\textwidth]{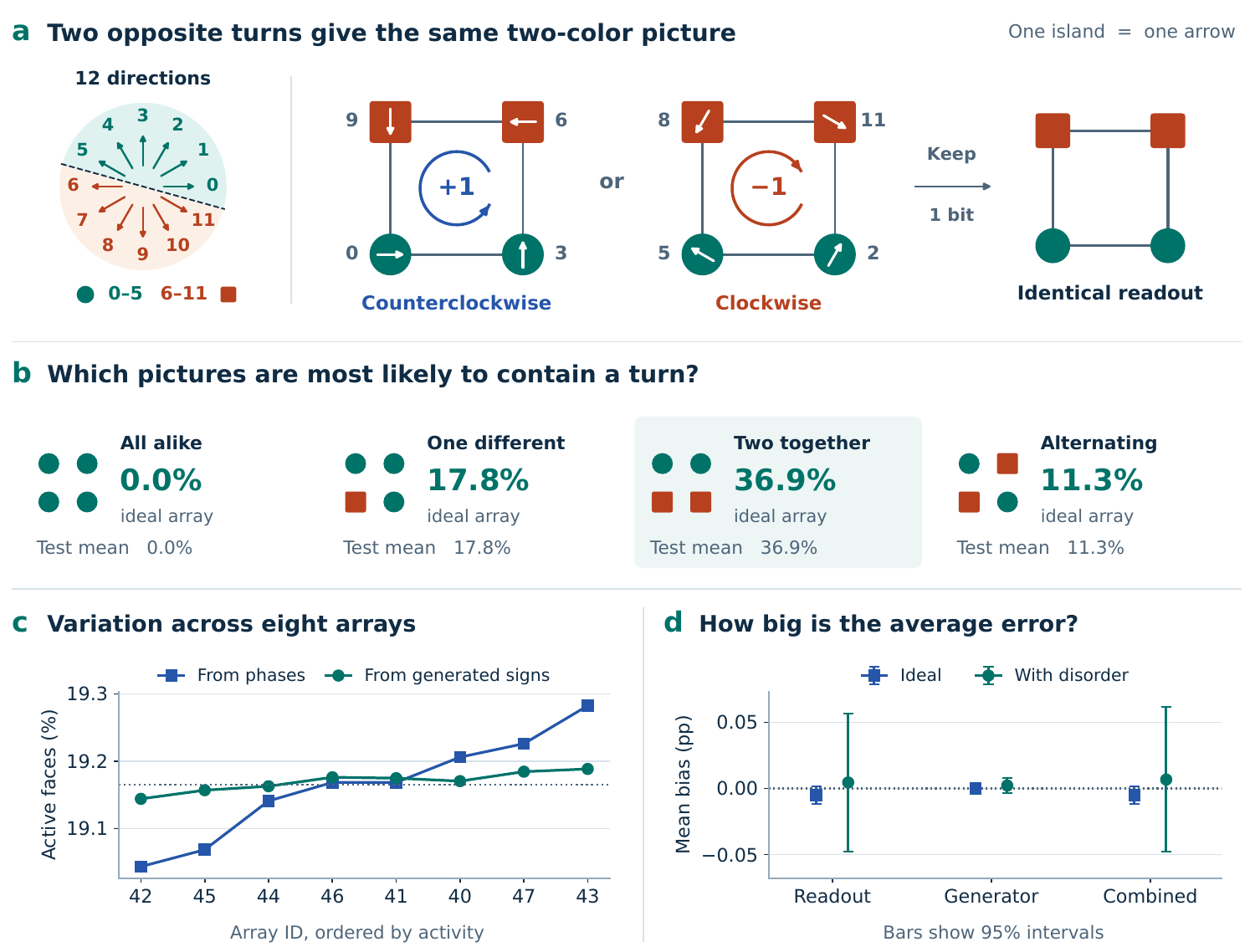}
\caption{\label{fig:defects}What survives a binary measurement? (a) Each arrow is a phase. The detector reports only the half-circle, shown by both color and shape. Follow the corners counterclockwise from the lower left. The two sequences have opposite charges and identical binary readings. (b) Estimated activity conditional on four groups of sign patterns. The model retains all 16 patterns. Test means use eight disordered arrays. (c) Active-face fractions in the thermal simulations and inferred from generated signs, ordered by the former. Dotted line, constant training rate. (d) Contributions to the mean bias in percentage points (pp), with pointwise 95\% intervals across eight replicates.}
\end{figure*}

We estimate the activity probability given the four local signs from 16\,384 fields in an ideal training bank on a $16\times16$ array. A uniform pattern excludes activity since all four phases lie in an open semicircle. Two adjacent signs of each kind give an estimated probability near $0.37$. On eight disordered simulated arrays of side 24 the table lowers the Brier score from $0.15491$ for the constant training rate to $0.14440$. The disordered test uses fixed branch gain and offset errors with rms $5\%$ and $0.001$ rad, respectively. The sign generator compresses the variation between devices [Fig.~\ref{fig:defects}(c)]. The SM gives the sign models, held-out device splits and angular replay. Offset errors can break reflection, so the direction bound is asserted only for the ideal array.

\section{Learning long wavelengths near the ordering crossover}
The remaining experiments use the full phase field and one electronic path per cell. Here A and B label onsite energies of $-6.499024631$ and $2.934197606$ meV, respectively, independent of the preceding parallel-branch assignments. We recompute the electronic energy at each gate and temperature. A periodic $17$-angle clock avoids antipodal ties. We train the spectral initializer at $L=16$, test generation at $L=32$ and simulate equilibrium fields up to $L=256$.

Vortex unbinding in two dimensions motivates our choice of temperature~\cite{kt,arrays,networks}. We locate a level crossing on a finite cylinder independently of the generator~\cite{ueda,hotrg}. At width 32 the crossing energies are $u=1.07310$ and $0.95365\,\ue$ at A and B. We use these values to locate the finite-array crossover. Extrapolating to a thermodynamic transition requires control of the circumference, tensor truncation and clock discretization~\cite{clock}. The numerical appendix defines the crossing. The SM gives the transfer calculation and a separate perturbation test.

\subsection{Coherence on doubling the array size}
\begin{figure*}[t]
\centering
\includegraphics[width=.98\textwidth,height=.76\textheight,keepaspectratio]{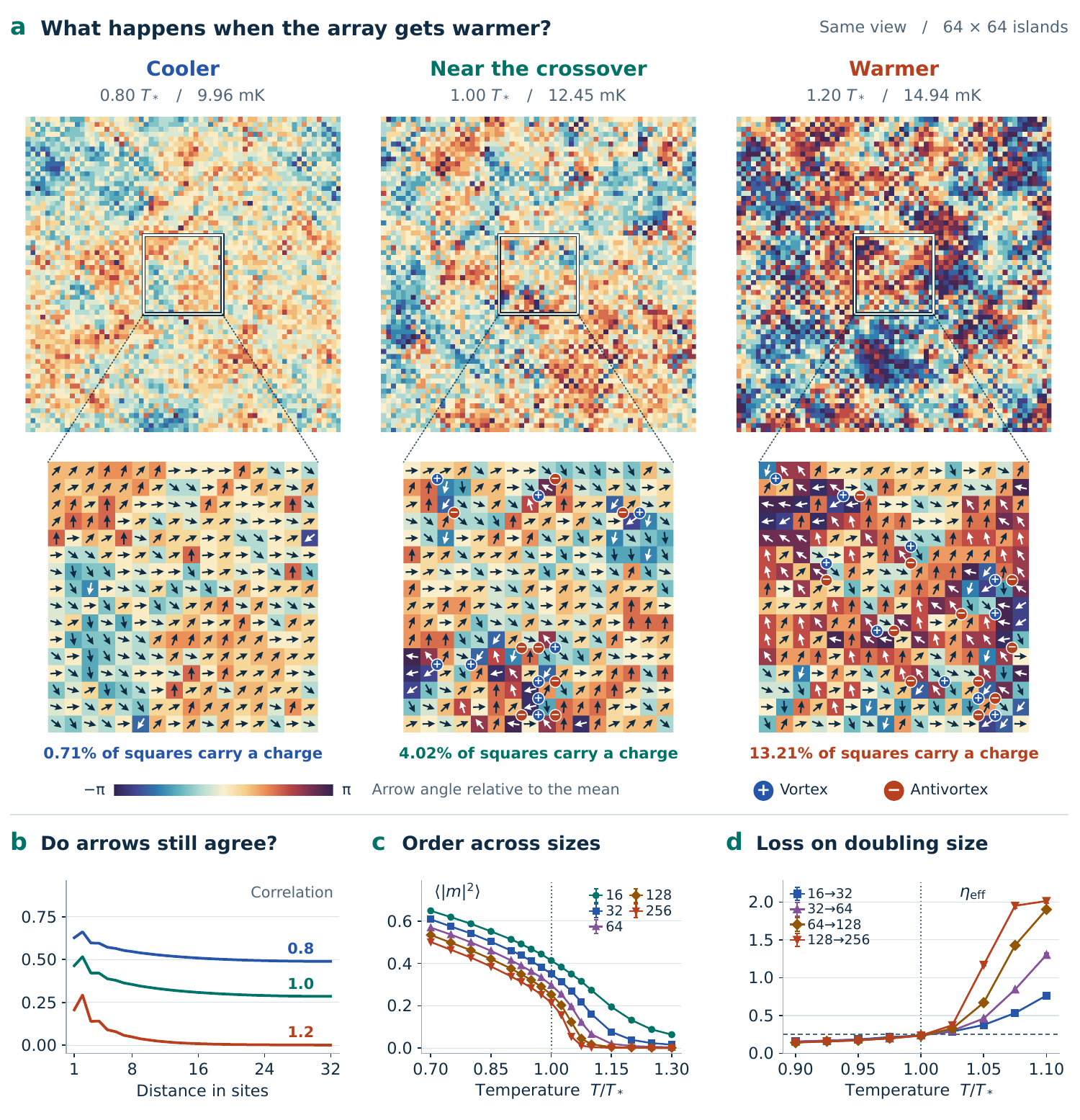}
\caption{\label{fig:thermal}Thermal evolution at gate A. (a) First retained field of the first chain at each indicated temperature. The color encodes phase relative to the circular mean. Enlargements show the central $16\times16$ sites and charges on fully enclosed faces. Percentages are ensemble means over the whole array. (b) Correlation along lattice axes at side 64 for the displayed temperature ratios. (c) Mean squared order by side length. (d) Effective decay exponent between successive sizes. The dashed line marks $1/4$, and the dotted lines indicate the independent crossing estimate $T_*$. Lines connect simulations. Error bars or bands show one standard error across eight chains, propagated for ratios.}
\end{figure*}

Figure~\ref{fig:thermal} separates the temperature dependence of equilibrium fields from the generator comparison. At gate A let $T_*$ denote the width-32 crossing estimate. We simulate seventeen values of $T/T_*$ from 0.70 to 1.30 on sides 16, 32, 64, 128 and 256. We recompute the electronic action at each temperature. Eight independent chains at each setting each supply 512 fields at spacing 16 after 1024 discarded passes. This gives 348\,160 fields across 85 settings. The displayed fields use the first retained draw of the first chain at each indicated temperature.

At $L=64$, the fraction of charged faces rises from $0.71\%$ through $4.02\%$ to $13.21\%$ across the three temperatures shown. Meanwhile $C(L/2)$ falls from $0.489$ through $0.285$ to nearly zero. Here $C(r)$ averages $\cos(\theta_{i+r\hat\mu}-\theta_i)$ over sites and both axes. Charge density counts defects but leaves their spatial organization undetermined.

To test how the correlations persist across sizes, define $M_L=\langle |L^{-2}\sum_i e^{i\theta_i}|^2\rangle$ and
\begin{equation}
 \eta_{\rm eff}(L)=\log_2(M_L/M_{2L}).
\end{equation}
Algebraic correlations $C(r)\sim r^{-\eta}$ give $M_L\sim L^{-\eta}$ for $0<\eta<2$ by spatial summation. For summable correlations the exponent approaches two. The conventional BKT value $1/4$ at the upper transition is an asymptotic reference subject to logarithmic corrections~\cite{kt,hsiehthermal}. At $T_*$ we find $0.239\pm0.006$ for $32\to64$ and $0.233\pm0.005$ for $64\to128$. At $1.10T_*$ the corresponding estimates are $1.302\pm0.021$ and $1.902\pm0.024$. On doubling the side once more, from 128 to 256, the exponents are $0.236\pm0.005$ at $T_*$ and $2.013\pm0.030$ at $1.10T_*$. 

\begin{figure*}[t]
\centering
\includegraphics[width=.98\textwidth,height=.765\textheight,keepaspectratio]{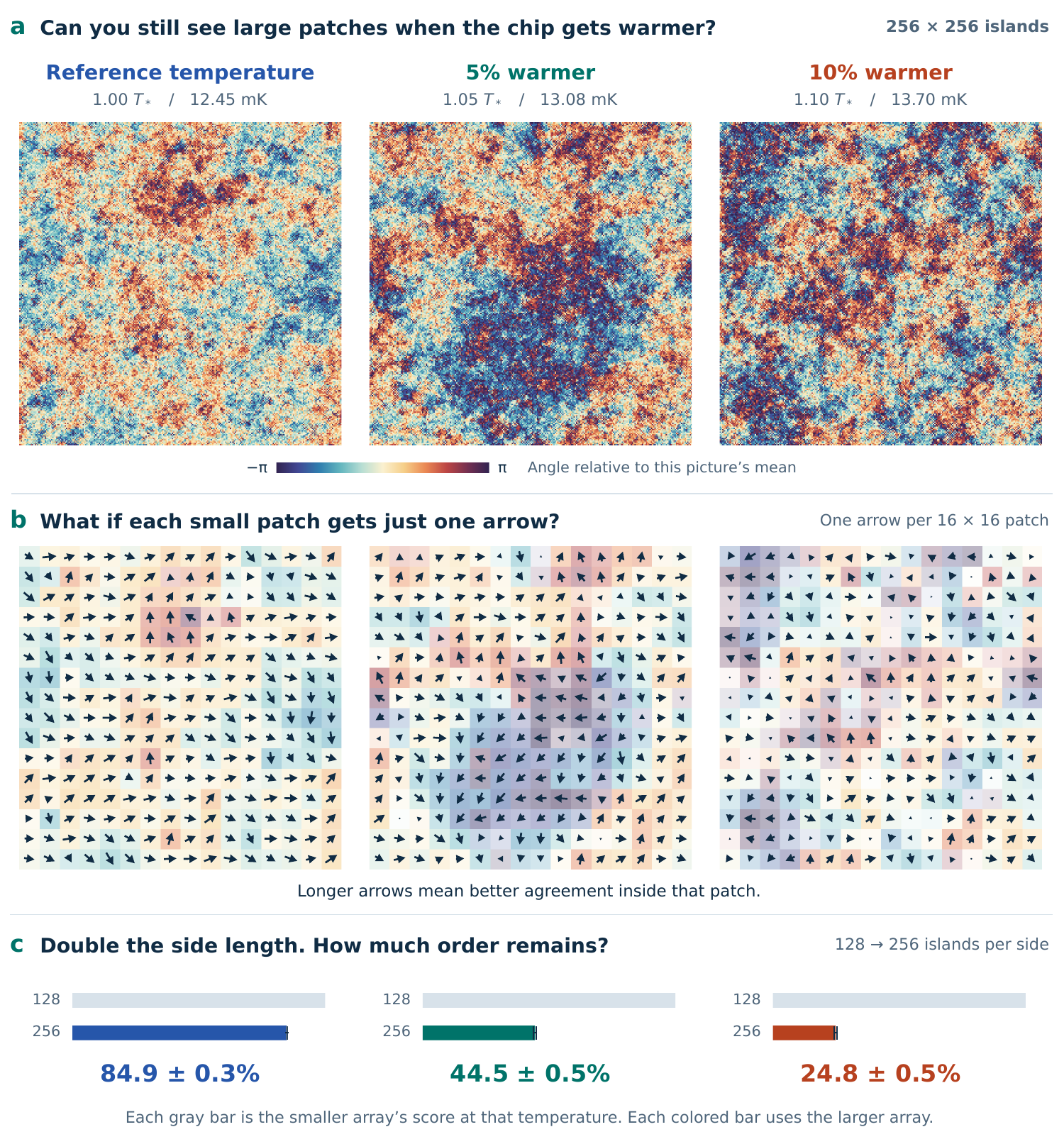}
\caption{\label{fig:patch}Does order survive on bigger chips? (a) First retained configuration of chain zero at gate A, with phases relative to the circular mean. (b) Each arrow is the complex mean of the 256 unit vectors in its block, rotated by the negative phase of the full sample mean. Hue indicates the angle. Saturation and arrow length increase with its magnitude. (c) Squared order on side 256 as a percentage of squared order on side 128. Each mean uses eight chains of 512 configurations. Whiskers show one propagated standard error.}
\end{figure*}

The arrows in Fig.~\ref{fig:patch} show how local order combines into global coherence. Within each square block $B$ of side 16, we compute $z_B=|B|^{-1}\sum_{i\in B}e^{i\theta_i}$ and apply a common rotation for display. Every site occurs once, so averaging the vectors recovers the full magnetization up to this rotation. Averaging their lengths would conceal cancellations between blocks.

Doubling the side from 128 to 256 retains $84.9\%$, $44.5\%$ and $24.8\%$ of the squared order at $T/T_*=1,1.05,1.10$, respectively. The bars compare independent arrays at the same temperature through $M_{256}/M_{128}=2^{-\eta_{\rm eff}(128)}$. A power law with exponent $1/4$ gives $84.1\%$ before finite-size corrections. Summable correlations give $25\%$ asymptotically. Longer runs with fresh seeds reproduce the trend (Sec.~\ref{sm:scale}). These values resolve a finite-size crossover consistent with BKT scaling.

Cancellations between ordered patches probe a generator more stringently than a single image. We test how often such cancellations produce weak global order across repeated draws.

\subsection{A spectral generator and a scalar control}
Let $m=L^{-2}\sum_i e^{i\theta_i}$ on a torus of side $L$. We train a real Gaussian field with a neural spectral filter. For the unitary Fourier transform $\mathcal F$, real independent standard normal variables $\xi_i$ and a common uniform angle $\alpha$, the initial field is
\begin{equation}
 \theta^{(0)}=Q_{17}\left[\alpha+
 \mathcal F^{-1}\left(\sqrt{S_\lambda(k)}\,\mathcal F\xi\right)\right].
\end{equation}
Here $Q_{17}$ rounds to the nearest clock value modulo $2\pi$. The zero mode of $S_\lambda$ vanishes. The network learns the spectrum. Random inputs give the parameter ensemble for this finite Fourier representation. Gaussianity applies before wrapping and rounding. This is an approximate generator, distinct from the exact compact coordinates of Sec.~\ref{sec:phase}.

For a translation-invariant Gaussian phase with covariance $G$, the spin correlation satisfies $\log C(r)=G(r)-G(0)$. We use this identity as a fitting prescription for the compact data. We Fourier transform the log of the measured cosine correlation and fit its nonzero modes after a rounding correction. Define $h_\mu=2-2\cos k_\mu$ and $h=h_x+h_y$. A shared neural network fits $\log(hS_\lambda)$ at three temperatures using only side-16 training chains at gate A. A scalar control sets $S(k)=a/h$ and matches total target power at each temperature. Both models evaluate the learned rule at the longer wavelengths on side 32.

\begin{figure*}[t]
\centering
\includegraphics[width=.98\textwidth,height=.765\textheight,keepaspectratio]{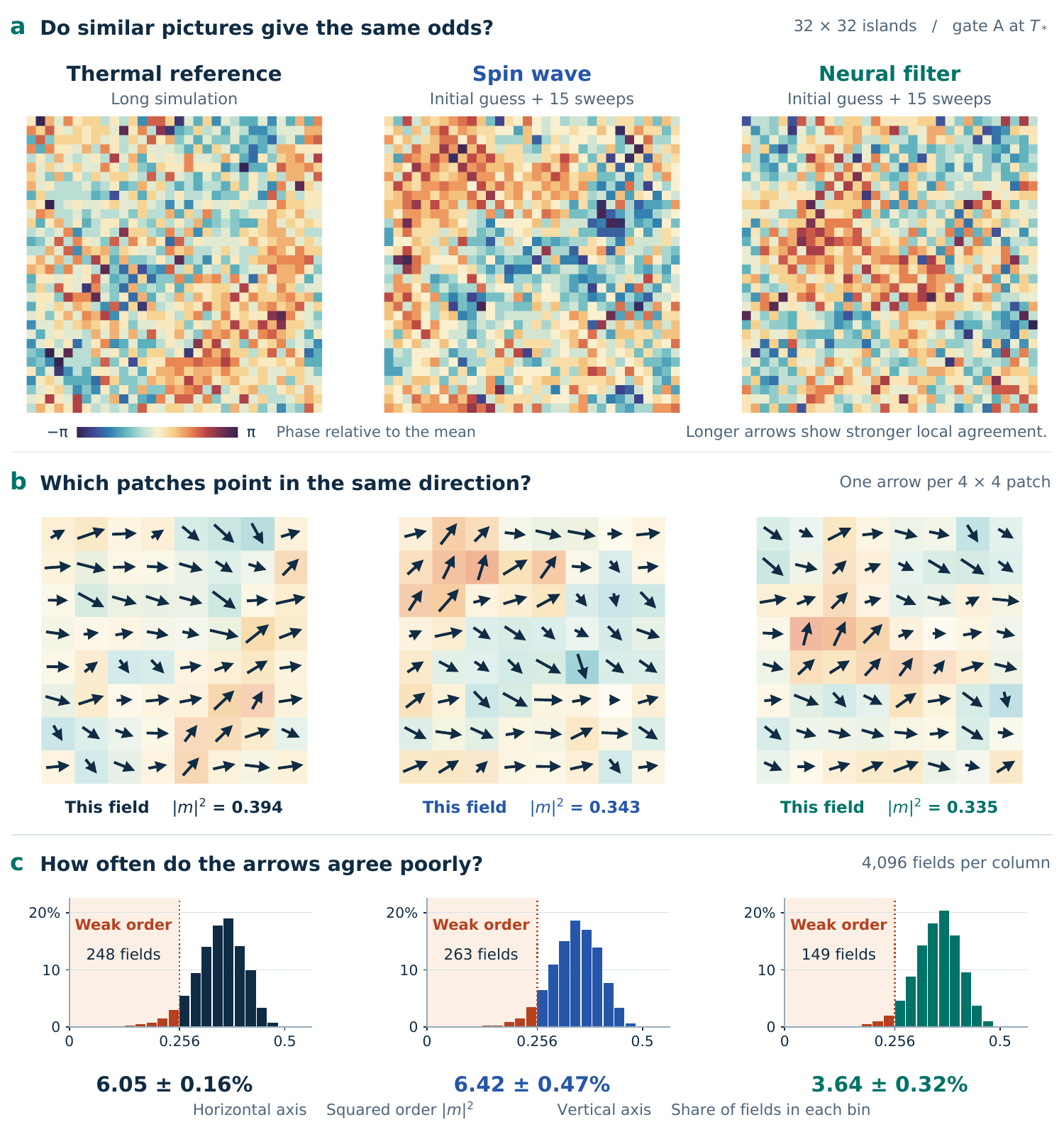}
\caption{\label{fig:critical}How often does a generator produce weak order? (a) One field from each ensemble at gate A and $T_*$. The two generators receive the same budget, including the initial draw and 15 sweeps. (b) Each arrow averages a $4\times4$ patch of the field above it, using the convention in Fig.~\ref{fig:patch}. Numbers below the maps describe individual fields. (c) Distributions of $|m|^2$ for 4096 fields per ensemble. The shaded bins lie below the fixed cutoff. Rates below the plots give the weak-order fraction and one standard error over four held-out thermal chains or eight generated batches.}
\end{figure*}

We update the phases in four sublattices. At each site a heat-bath step draws the angle from its conditional law given the incident cell actions. Each step preserves the Gibbs law, but the initial field affects a finite run. We compare random, aligned, scalar and neural starts at a budget that includes the initial draw. Collective Monte Carlo updates and learned proposals provide other routes to equilibration~\cite{tnsample,flows,wu,van}.

The four observables are $|m|^2$, the axial correlation at half the system size averaged over both axes, the density of charged faces, and the fraction of horizontal and vertical loops with nonzero winding. We divide the absolute error in each mean by its thermal standard deviation and average the four ratios. This diagnostic combines correlated observables and carries no full-distribution guarantee.

Both long-wavelength initializers sharply reduce the error at the central temperature. At a budget of sixteen sweeps the errors are $3.579$ for random angles, $0.361$ for aligned phases, $0.050$ for the scalar control and $0.087$ for the neural model. The simultaneous interval $[-0.074,0.015]$ for the scalar minus neural contrast of $-0.037$ includes zero. This test resolves the gain over the elementary starts but leaves the ranking of the fitted starts open. Figure~\ref{extended:fig:benchstarts} compares all four starts across time and temperature.

\subsection{Weak coherence in held-out fields}
The low end of the magnetization distribution gives a more discriminating test [Fig.~\ref{fig:critical}(c)]. We fixed the event $E=\{|m|^2<c\}$ at $c=0.2556905956$, the estimated fifth percentile from four initial reference chains. Figure~\ref{fig:critical}(a,b) shows similar patch structure in individual draws. Across 4096 fields per ensemble, the held-out thermal, scalar and neural counts below the cutoff are 248, 263 and 149. The four held-out thermal chains give $6.05\%$, compared with $3.64\%$ for the neural generator and $6.42\%$ for the scalar generator. This observation was exploratory. We retained the same cutoff for all subsequent experiments, including gate B.

\section{Weak coherence and vortex separation}
A field requires a distant partner when every one-to-one pairing contains a long link. To test this property, join each positive charge to all negative charges within periodic Euclidean distance $d$ on the neutral array. Define $B_d$ as the absence of a perfect matching in this graph and set $B_d$ false for an empty field. The charges are integer winding numbers. The matching criterion also uses the lattice metric and the cutoff $d$. It measures the spatial arrangement of the charges and gives no dynamical criterion for unbinding.

\begin{figure*}[t]
\centering
\includegraphics[width=.98\textwidth,height=.765\textheight,keepaspectratio]{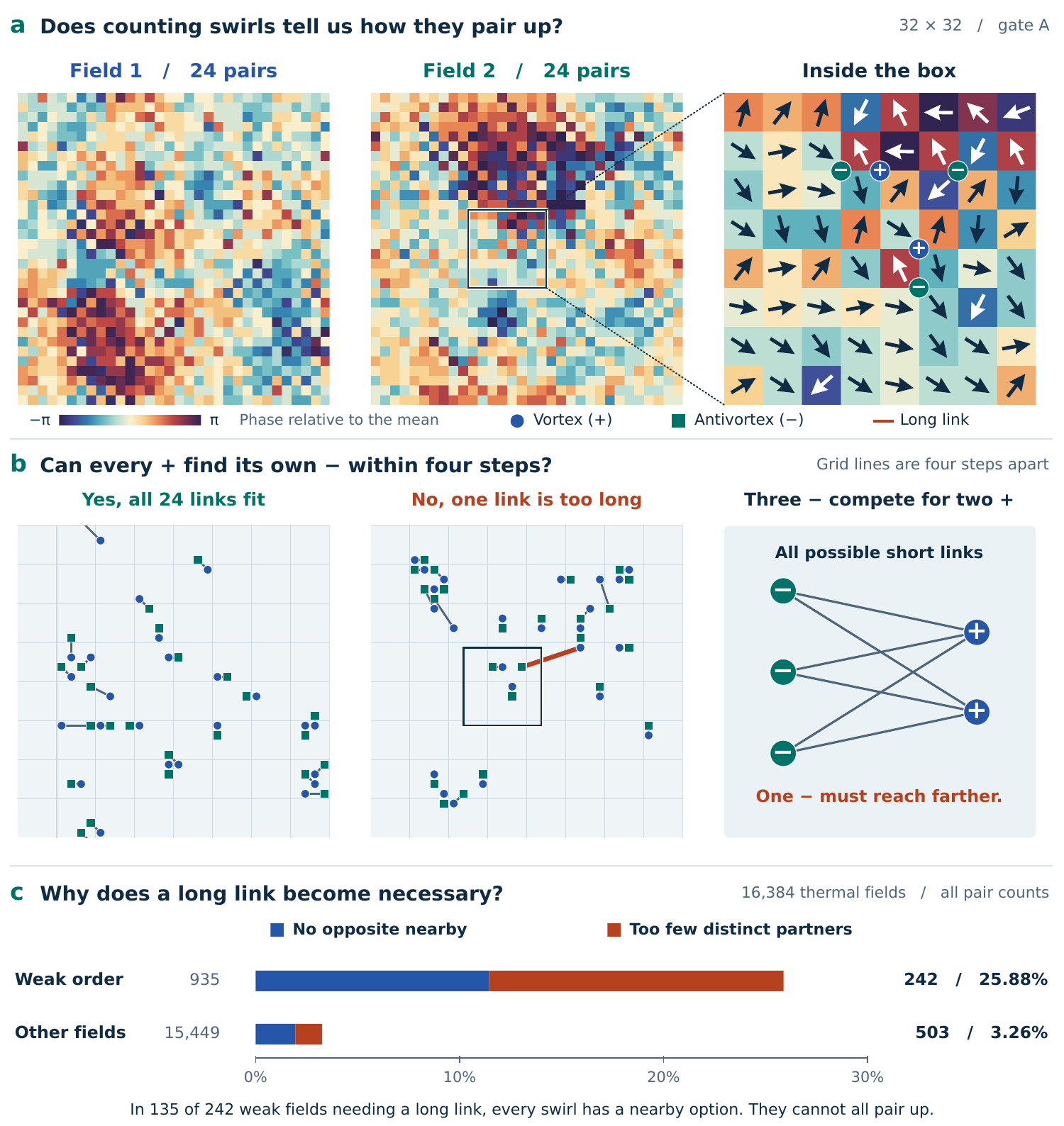}
\caption{\label{fig:matching}Why a nearby opposite charge can be insufficient. (a) Two weakly ordered thermal fields at gate A, each with 24 vortices and 24 antivortices. The enlargement shows the boxed sites in field 2. (b) Assignments minimize the number of links exceeding four lattice spacings, then the sum of periodic distances. The diagram at right shows every allowed short link for the three boxed negative charges. (c) Exploratory split of fields requiring a long link by whether any charge lacks a nearby opposite. The bars use all pair counts. Labels at right give counts and percentages within each row.}
\end{figure*}

Figure~\ref{fig:matching} shows the separation test. In a new bank of 16\,384 gate A reference fields, 935 satisfy $E$. Of these, 242 require a link longer than four lattice spacings. The probability of $B_4$ is $25.88\%$ inside $E$ and $3.26\%$ outside. The mean number of vortex pairs changes from $19.89$ outside to $26.23$ inside. Comparing at equal pair counts, weighted by the distribution within $E$ on common support, still gives a gap of $21.90$ percentage points (pp). The common counts cover $98.93\%$ of $E$. The fraction of loops with nonzero period rises from $29.91\%$ to $38.78\%$. A loop can wind even in the absence of local charges.

In the boxed example, three negative charges share just two possible short partners, even across periodic boundaries. At least one must pair farther away. This example motivated an exploratory split of the 242 weak fields requiring a long link. Only 107 contain an isolated charge at this radius. In the other 135 every charge has a nearby opposite, yet no complete short assignment exists. Among the remaining 15\,449 fields the corresponding counts are 301 and 202.

After fifteen sweeps from the neural start, the deficit in $P(E)$ is $1.794$ pp and the deficit in $P(E\cap B_4)$ is $0.659$ pp. Most of the missing probability lies in fields that admit a short matching. The joint deficit changes to $1.294$ and $0.311$ pp at distances three and five. The association thus depends on the matching radius and measures a static property of the ensemble.

\subsection{Changing the fourth moment at fixed covariance}
We multiply all nonzero Fourier amplitudes with integer wave vector of length at most two by one independent random factor $S$ per draw. A mixture fitted to side-16 data assigns probabilities approximately $(0.225,0.475,0.300)$ to $S=(0.5,1,1.25)$. Since $\avg{S^2}=1$, this leaves the entire unwrapped latent covariance unchanged. For a centered real Gaussian coordinate $X$ in this subspace, the connected fourth moment becomes
\begin{equation}
 \avg{(SX)^4}-3\avg{(SX)^2}^2
 =3(\avg{S^4}-1)\avg{X^2}^2.
\end{equation}
Here $\avg{S^4}=1.2215$. Neither compactification nor local updates need preserve the covariance identity.

The mixture reduces absolute error on $E$ by $0.592$ pp with simultaneous interval $[0.250,0.940]$. For $E\cap B_4$ the reduction is $0.110$ pp with interval $[-0.061,0.275]$. The simultaneous intervals establish improvement only for the weak-order rate (Fig.~\ref{extended:fig:benchcontrols}(a,b)). After 31 sweeps the two weak-coherence rates are already close ($4.74\%$ and $4.80\%$). Matching more of the magnetization distribution early in a run need not resolve its vortex content.

\section{A controlled test of vortex insertion}
\begin{figure*}[t]
\centering
\includegraphics[width=.98\textwidth,height=.765\textheight,keepaspectratio]{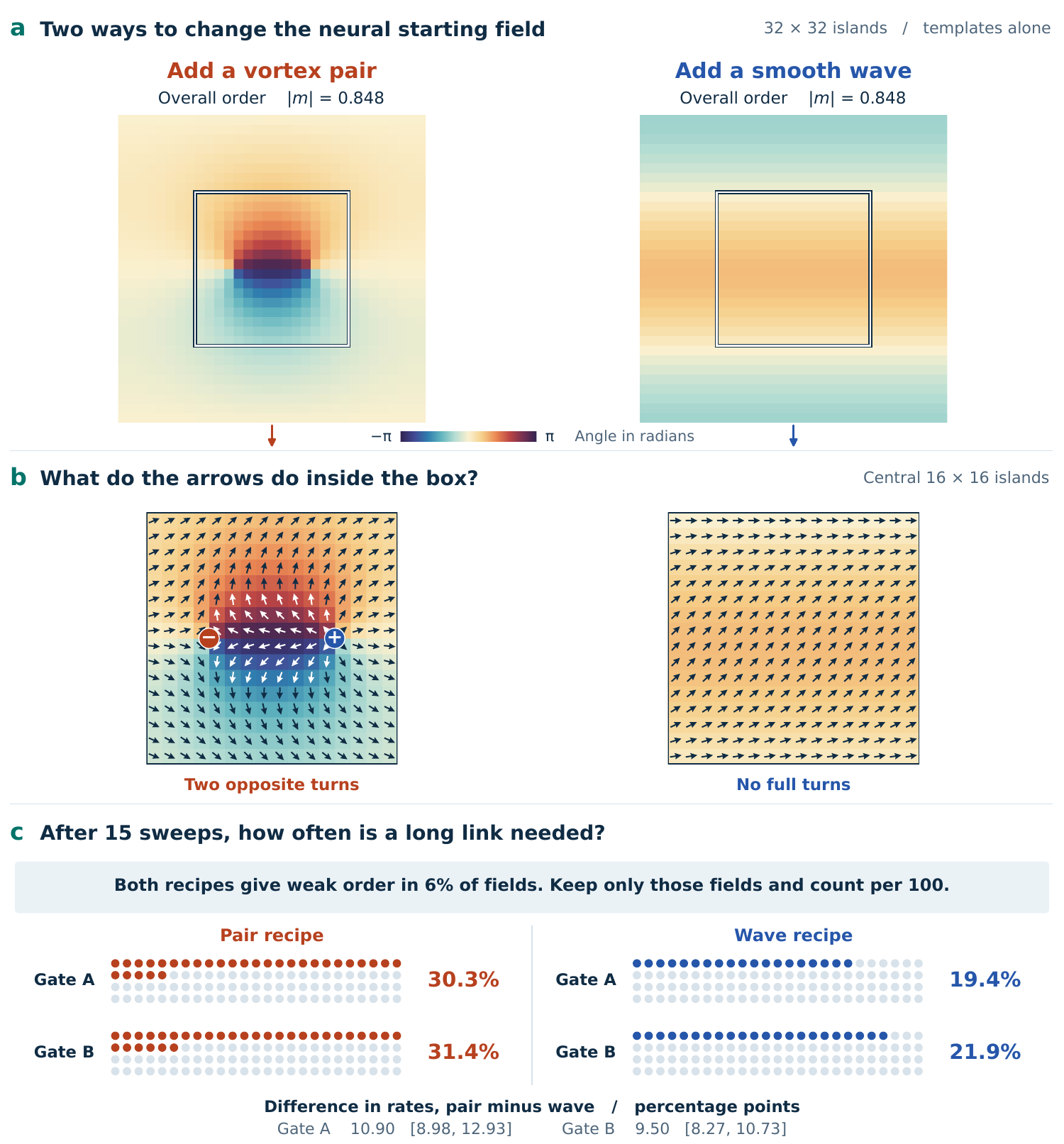}
\caption{\label{fig:dipoles}Two routes to the same weak-order frequency. (a) The isolated templates have equal magnetization magnitude before rounding. (b) Center enlargements show one vortex and one antivortex in the pair template and no winding in the wave template. (c) We mix each modified start with the unmodified neural start to match $Q(E)=0.06$ at each gate. Colored dots show the rounded number per hundred weak fields requiring a link longer than four lattice spacings. Percentages use the underlying interpolations. Brackets give simultaneous 95\% intervals on differences. The fixed-rate accuracy test is separate.}
\end{figure*}

We compare two initial perturbations (SM, Appendix~\ref{supplement:app:steering}) with equal $|m|$ in isolation [Fig.~\ref{fig:dipoles}(a,b)]. One is a neutral dipole with charges eight sites apart. The other is a smooth sinusoid with zero circulation. Before rounding the neural field, we add a randomly translated template with random sign and optional axis exchange. The resulting charges depend on the initial field and subsequent updates, so we measure them in the final configuration.

\subsection{Thermal accuracy at fixed insertion rates}
Let $P_0$ denote the output law after fifteen sweeps from the neural start, and $P_t$ the corresponding law with template $t$ always added. With insertion probability $p$ the output law is exactly
\begin{equation}
 Q_{t,p}=(1-p)P_0+pP_t.
 \label{eq:mix}
\end{equation}
In a pilot at gate A we choose $p$ separately for each template to reproduce the previous estimate $935/16\,384$ of $P(E)$. No separation statistic enters the fit. The probabilities are $0.1024$ for the dipole and $0.1122$ for the wave. We freeze these rates and the neural spectrum for fresh tests at both gates. Only the heat-bath energy changes with the gate. This step uses size-32 calibration data.

\begin{table}[b]
\caption{\label{tab:fixed}Fresh thermal and generated probabilities in percent. $J=E\cap B_4$. Template rows use the gate A pilot rates at both gates.}
\centering
\begin{tabular}{lrrrr}
\hline\hline
&\multicolumn{2}{c}{Gate A}&\multicolumn{2}{c}{Gate B}\\
Law&$E$&$J$&$E$&$J$\\\hline
Thermal reference&5.44&1.39&5.11&1.31\\
Neural&4.14&0.71&4.04&0.82\\
Dipole&6.13&1.69&5.91&1.73\\
Smooth wave&6.09&1.13&5.90&1.24\\
Scalar spin wave&7.07&1.62&6.47&1.39\\
\hline\hline
\end{tabular}
\end{table}

Dipole insertion overshoots the thermal joint probability at both gates (Table~\ref{tab:fixed}). The criterion required improvement over both the neural and smooth starts at both gates. All four simultaneous intervals include zero (Fig.~\ref{extended:fig:benchcontrols}(d)). The scalar control remains competitive on the joint event despite overpredicting weak coherence.

\subsection{Equal coherence rates admit different vortex statistics}
The two templates in Table~\ref{tab:fixed} produce similar weak-coherence frequencies. This observation motivated an independent experiment. We fix the same $Q(E)=a$ for each generator and compare their conditional probabilities of a long link. Here $a$ is a design target, independent of the thermal rate.

Write $e_t=P_t(E)$ and $j_t=P_t(J)$, with subscript zero for the bare start. When $e_t\ne e_0$ and $a>0$ lies between them, Eq.~\eqref{eq:mix} fixes $p=(a-e_0)/(e_t-e_0)$. The conditional separation probability is then
\begin{equation}
 Q_{t,p}(B_4\mid E)=\frac{j_0}{a}
 +\frac{a-e_0}{a}\frac{j_t-j_0}{e_t-e_0}.
 \label{eq:slope}
\end{equation}
Thus the relevant quantity is the slope in the plane of event probabilities (Fig.~\ref{extended:fig:benchcontrols}(c)). Two paths with different slopes disagree at every shared $a\ne e_0$. In the independent test [Fig.~\ref{fig:dipoles}(c)] we fix $a=0.06$ and estimate each interpolation from independent component samples, recomputing weights inside every bootstrap replicate. The two paths bracket $a$ in every replicate. At A the fitted insertion probabilities are 0.1181 and 0.1368 for the dipole and wave, respectively. At B they are 0.1183 and 0.1354. Conditional on weak coherence, the estimated probabilities of a long link are $30.26\%$ and $19.36\%$ at A and $31.44\%$ and $21.94\%$ at B, for dipole and wave respectively. The differences are $10.90$ pp with simultaneous interval $[8.98,12.93]$ and $9.50$ pp with interval $[8.27,10.73]$. The individual paths are recalibrated here. They are distinct from the frozen generators in Table~\ref{tab:fixed}.

This difference has a direct interpretation for prediction. At a fixed gate let $r_d$ and $r_s$ denote the conditional probabilities for the dipole and smooth mixtures. A predictor that receives only the common marginal must return the same number $z$ in both cases. Its smallest possible worst-case absolute error on this pair of laws is
\begin{equation}
 \min_z\max\{|z-r_d|,|z-r_s|\}=\tfrac12|r_d-r_s|.
 \label{eq:diameter}
\end{equation}
The midpoint attains the triangle-inequality bound. The plug-in values are 5.45 and 4.75 percentage points at A and B. Halving the lower endpoints of the simultaneous intervals gives 4.49 and 4.14 points, respectively, to two decimals. These bounds concern the two interpolated laws at each gate. They do not bound the error of an estimator given full fields or the identity of the generator.

\begin{figure*}[t]
\centering
\includegraphics[width=.99\textwidth]{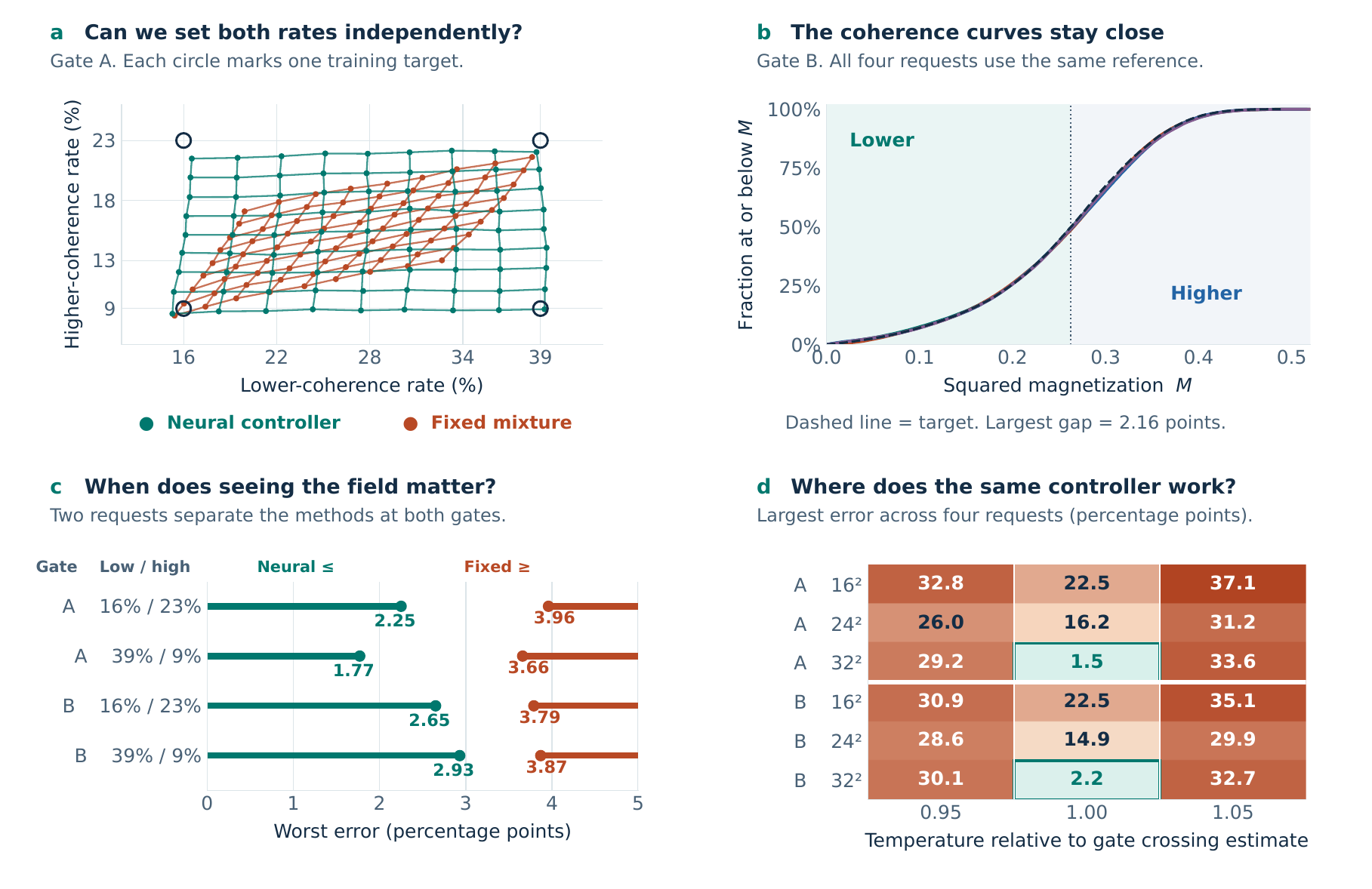}
\caption{\label{fig:steering}Targeted generation of vortex configurations. A long link is necessary if no one-to-one assignment pairs all opposite charges within four lattice spacings. (a) Each point shows two achieved probabilities of this event, one on each side of the target median of $M$. Lines connect neighboring requests. The orange grid uses mixtures optimized on the training data. (b) At gate B, the four corner requests produce nearly overlapping cumulative distributions of $M$. (c) Simultaneous 95\% bounds on the maximum error in Eq.~\eqref{eq:targeterror}. Teal marks an upper bound for the trained controller. Orange marks a lower bound for \emph{all} fixed mixtures in this library. (d) Holding the target and controller fixed as size and temperature vary. The outlined cells are the primary tests.}
\end{figure*}

The distinction also survives narrower comparisons. Descriptively, matching the distributions within $E$ by bins of width $0.025$ in $|m|^2$ and four in vortex pair count gives differences of $10.34$ and $9.26$ pp. We weight by the smaller of the two conditional masses per bin, normalized over bins. Overlap exceeds $95\%$ at each gate. With the primary interpolation and $d=3,5$ the differences are respectively $11.25,6.78$ pp at A and $8.68,6.17$ pp at B. These comparisons hold fixed one event probability. We next train a controller against an entire distribution of coherence values.

\section{Targeted topological generation}
\label{sec:steering}

We prescribe the frequency of $B_4$ separately in two coherence groups while constraining the full distribution of $M=|m|^2$. Figure~\ref{fig:steering} shows that the controller can reverse which group more often requires a distant partner.

Local steering terms can suppress transitions in disordered quantum spins~\cite{ozsteering}, and neural networks can predict pulse parameters for qubit rotations~\cite{xuaccelerator}. Our controller acts on a classical phase ensemble. It chooses a perturbation for each realization, with the goal of controlling probabilities across the ensemble.

We construct a reference cumulative distribution function (CDF) $F_*$ from gate A training data. Its median $t=0.262737$ (rounded) defines the low- and high-coherence groups $M<t$ and $M\ge t$. This split replaces the earlier tail event $E$. For requested long-link rates $r,s$ in the two groups, let $F$ be the generated CDF and $r',s'$ the achieved rates. The largest error is
\begin{equation}
 \Delta=\max\{\sup_x|F(x)-F_*(x)|,\,|r'-r|,\,|s'-s|\}.
 \label{eq:targeterror}
\end{equation}
The correlation we control has an explicit sign. Write $X=\mathbf{1}_{B_4}$, $Y=\mathbf{1}_{\{M\ge t\}}$ and $p=P(Y=0)$. For $0<p<1$, conditioning on $Y$ gives
\begin{equation}
 \Cov(X,Y)=p(1-p)(s'-r').
 \label{eq:association}
\end{equation}
Thus exchanging the ordering of the conditional rates reverses a correlation between coherence and a spatial statistic of the vortex charges. Its magnitude depends on the matching radius and the coherence split.

After twelve heat-bath sweeps from the neural spectral start, the controller inspects the field and a proposed placement. It selects one of ten actions, including no change, waves and vortex-pair templates. We retain every field after three further sweeps. At gate A we train one policy for each corner of the rectangle
$[0.16,0.39]\times[0.09,0.23]$. Mixing their outputs with bilinear weights gives intermediate requests [Fig.~\ref{fig:steering}(a)]. Appendix~\ref{supplement:app:steering} of the SM gives the design, inference and an error bound for the entire rectangle.

At $L=32$ and each gate's crossing estimate, we evaluate the unchanged policies on $65\,536$ independent test inputs per gate. At A, requesting $(16\%,23\%)$ yields $(16.53\%,21.49\%)$. Requesting $(39\%,9\%)$ yields $(39.27\%,8.94\%)$. The ordering also reverses at B. Across the four corners, the largest measured CDF gaps are 1.21 and 2.16 pp at A and B. With simultaneous 95\% coverage conditional on training, $\Delta$ is bounded above throughout the rectangle by 2.54 pp at A and 2.93 pp at B. The smaller absolute rate difference in the two reversal requests is seven points, greater than twice either bound. Both signs in Eq.~\eqref{eq:association} therefore survive the simultaneous uncertainty at each gate (SM, Appendix~\ref{supplement:app:steering}).

\subsection{The value of observing the field before acting}
For both reversal requests at both gates, every fixed mixture of the ten action laws has a larger error than the trained controller, within the simultaneous bounds [Fig.~\ref{fig:steering}(c)]. The fixed mixture can use the gate and the request. It lacks the field and placement information. Both methods use the same spectral initializer, random transformations and thermal schedule.

Reassigning action probabilities to unrelated fields raises the worst measured corner errors from 1.51 and 2.16 pp to 9.55 and 10.88 pp at A and B. An affine softmax using the same eight features achieves 1.73 and 2.59 pp. The comparison identifies the value of matching the intervention to the field and its proposed placement. It leaves the incremental benefit of the hidden layer unresolved.

At each of sixteen additional settings, the frozen controller misses at least one target by more than five percentage points [Fig.~\ref{fig:steering}(d)]. Local refitting brings all four requests within this descriptive tolerance at two settings.

\section{Discussion}
Even at the same weak-coherence rate, dipole and wave generators differ by about ten percentage points in how often a weakly coherent field requires a long link. By selecting a perturbation for each field, the controller reverses the ordering of these rates above and below the target median while preserving the coherence distribution to within the reported tolerance.

Reflection hides circulation direction in an ideal binary record. Measuring phases around complete faces would recover the conditional matching curve and coherence distribution. Reversing the parallel-branch assignment would probe four-phase correlations invisible to triples. Both tests require calibrated offsets and gains and an independent check of equilibration.

Can moving a Weyl point in terminal-phase space (SM Sec.~\ref{sm:joint}) change spatial vortex statistics at fixed coherence? A direct test would track the electronic spectrum and the array correlations across the same gate sweep.

Each wave spans the array, whereas dipole lengths stay fixed in lattice units. Comparing those dipoles with lengths scaled to an independently measured phase correlation length would test spatial transfer. Varying the number of subsequent heat-bath sweeps separately would isolate algorithmic relaxation. Physical time requires a dynamical calibration.

Our test uses one matching event in finite arrays, a synthetic reference and perturbations with distinct energies and spatial profiles. For both reversal requests, observing the field before choosing a perturbation gives greater control over vortex pairing than any fixed mixture.

\begin{acknowledgments}
This research was supported in part by the National Science Foundation under Grant No. PHY2309135 to the Kavli Institute for Theoretical Physics (KITP).
\end{acknowledgments}

\begingroup
\appendix
\section{Numerical methods}
Section~\ref{sm:scale} of the SM gives the scale-mixture fit. For each gate and temperature in the single-path simulations, we precompute the electronic free energy on a $25^3$ grid of three independent phase differences. We divide by $k_BT$ and use Fourier interpolation to obtain the dimensionless energies for the 17-angle clock. The array simulation looks up these values at each update. Finite clock results do not imply continuum convergence.

\paragraph{Temperature reference.}
For each gate we locate a zero of $g_L=\log(\lambda_{2,0}/\lambda_{0,\pi})$, comparing the leading periodic charge-two eigenvalue with the leading charge-zero eigenvalue under a $\pi$ twist. The subscripts label global charge and twist. We recompute the action as $u$ varies. The Boltzmann transform uses 33 angular points per relative phase, Fourier cutoff six, an initial splitting cap of 80 and a coarse-grained bond cap of 64. We use the width-32 root after one residual correction $u\mapsto u-g_{32}(u)/g'_{32}$ with the local secant slope. These choices set the temperature units for the generator tests independently of the threshold on $|m|^2$.

\paragraph{Training.}
Four training chains of 1024 fields each supply $C(r)$ at each of $0.9,1,1.1$ times the gate A crossover estimate. With the unnormalized forward transform, the target power is $\widehat{\log C}(k)-\pi^2/(3\cdot17^2)$ for nonzero $k$. The subtraction models rounding as independent uniform error. We fit the log of this power times $h$, with weights proportional to $1/h$ normalized separately at each temperature. Inputs are $(\log h)/2$, $(h_x-h_y)/h$, $\sin k_x\sin k_y/h$, $4h_xh_y/h^2$ and the relative temperature offset in tenths. Twelve tanh units and a linear output give 85 parameters. L-BFGS minimizes half the weighted squared loss plus $5\times10^{-6}\|\lambda\|^2$. The scalar model fixes $a$ by summing target powers and dividing by $\sum_{k\ne0}1/h$.

\paragraph{Sampling.}
The reference sampler adds a reflection cluster update every second Metropolis pass and a global twist or staggered proposal every eighth. The cluster construction expands each reflection-symmetric log weight in six pair products and one four-sign product. Satisfied terms of coefficient $J'$ activate with probability $1-e^{-2|J'|}$ and join all their vertices, allowing independent half-probability component flips~\cite{edwards}. For the insertion comparison, each chain discards 1024 passes and records 1024 draws spaced by 16. The temperature scan uses the shorter records specified in the main text. Starts cycle through aligned, random, staggered and twisted states. Conventional split $\widehat R$~\cite{gr,vehtari} stays below 1.001 on the four observables and joint event for the frozen insertion reference. These diagnostics cannot exclude common reference bias.

Generated fields update sites by parity classes $(0,0),(0,1),(1,0),(1,1)$. The initial budget comparison uses eight evaluation chains and eight independent batches of 512 per condition. We round the time remaining after initialization to the nearest number of local sweeps. The sixteen-sweep budget leaves fifteen sweeps for both spectral starts. Median online times are $0.86$--$0.90$ ms per field at the primary setting. In separate mixed-generator benchmarks, with component selection included, the four methods take $0.87$--$0.91$ ms at fifteen sweeps. Times are batch wall times per draw on the study computer, excluding training, static setup and scoring. We make no comparison of effective sample costs to cluster algorithms.

\paragraph{Inference.}
The mixture test uses sixteen new reference chains and 32 batches of 512 per model. For template calibration we use 8192 pilot draws per component. The frozen test uses 32 new chains per gate and 32 batches of 512 per component per gate. The independent interpolation uses another 32 batches per component and gate. We estimate mixtures by combining component sample means with their known weights. Generator comparisons after the initial budget study use common Gaussian inputs and update uniforms within each batch.

We resample whole chains and independent batches, retaining pairing and shared reference draws. Intervals are percentile bootstrap intervals conditional on training. Bonferroni adjustment gives nominal family coverage of $95\%$ separately for the three initial control contrasts (20\,000 replicates), five scale-mixture contrasts (30\,000), four frozen contrasts and two interpolation contrasts (40\,000 each). The five contrasts test the original deficit in $E$, enrichment of $B_4$ inside $E$, the joint deficit, and the two reductions in absolute error. Exploratory analyses have no simultaneous guarantee. The initial tail comparison and the split by isolation in Fig.~\ref{fig:matching}(c) are exploratory. The fixed-rate accuracy test preceded the design of the independent common-marginal comparison.

\paragraph{Computational assistance.}
OpenAI Codex and Claude Code assisted with research planning, literature searches, numerical implementation and analysis. Codex also assisted with derivations, figure preparation and drafting and revising the manuscript. Numerical plots were produced from simulations and analytic constructions.

\section*{Data and code availability}
All data are simulated. The ancillary files include paired counts and a replay script for Fig.~\ref{fig:dipoles}, summary tables for thermal and fixed-rate tests, and the trained primary controller, a field generator, numerical summaries and code for the bounds in Fig.~\ref{fig:steering}. They omit the raw simulation banks and full training histories. 

\clearpage
\endgroup
\counterwithout*{equation}{section}

\begingroup
\onecolumngrid
\setcounter{section}{0}
\setcounter{subsection}{0}
\setcounter{equation}{0}
\setcounter{figure}{0}
\setcounter{table}{0}
\pdfbookmark[0]{Supplemental Material}{part-supplement}
\begin{center}
{\large\bfseries Supplemental Material for Learning to Control\\Topological Correlations in Superconducting Neural Fields\par}
\end{center}

\renewcommand{\thesection}{S\arabic{section}}
\renewcommand{\thefigure}{S\arabic{figure}}
\renewcommand{\thetable}{S\arabic{table}}
\renewcommand{\theequation}{S\arabic{equation}}
\setlength{\textfloatsep}{16pt plus 2pt minus 2pt}
\noindent We follow the phase field from its microscopic energy to the observables available to a learner. Sections~\ref{sm:experiments}--\ref{sm:signscope} develop the inference and generation tests in the main article. Sections~\ref{sm:joint}--\ref{sm:scope} derive the effect of physical constraints on learning. Appendix~\ref{supplement:app:map} proves the winding and decoding identities. Appendix~\ref{supplement:app:steering} gives the controller, the bounds for main Fig.~8 and the test of correlation reversal.\par

\section{Physical constraints in inference and generation}
\label{sm:experiments}
A symmetry can reduce the number of parameters a learner must infer. It can also prevent a generator from representing the system it was trained to reproduce. The distinction depends on whether the symmetry survives the choice of gates, the measurement and disorder in the array.

In neural network field theory (NNFT), a network and a probability measure on its parameters define a field law~\cite{halverson,neurons,actions,width}. Ferko and collaborators introduced discrete topological labels and studied compact bosons in NNFT~\cite{ferko,compact}. We construct an invertible representation that retains vortex charge and winding around real-space cycles. This representation connects the microscopic cell energy to the statistics available to a trained readout and complements constraints derived from field identities~\cite{phi,schwinger}.

In a multiterminal Josephson junction (MTJJ), several phases couple through one electronic region~\cite{mt,graziano,transport}. Adjacent cells share islands. Averaging over a shared phase therefore couples the observations in neighboring cells, an effect that we calculate explicitly. Multipair transport~\cite{cohen,quartet} and quantum circuits~\cite{circuit,odd} probe other aspects of the junction.

Vortex representations and interpretable correlation features have helped identify phases of matter~\cite{melko,beach,learnxy,correlator,generative}. We study differences between probability laws within a finite array. With full phase observations we use equal winding probabilities to restrict the possible differences. With one bit per island we measure how accurately a generator reproduces device-specific correlations. Table~\ref{extended:tab:models} distinguishes the two gate programs, measurements and targets.

\begin{table}[!hb]
\caption{\label{extended:tab:models}Two computational experiments. Each uses a periodic square lattice and thermal energy $u=k_BT=1.225\,\ue$ at the reference point. Test data are simulations. Gate energies denote onsite shifts.}
\centering
\begin{tabular}{p{.16\textwidth}p{.36\textwidth}p{.38\textwidth}}
\hline\hline
& Controlled inference & Generation and physical readout\\\hline
Cell & Single path, reference gate $-6.4990$ meV & Eight parallel paths, $1.3339103$ and $1.3407103$ meV\\
Observation & Full phase configuration, primarily seven angles & Twelve angles reduced to one sign per site\\
Transfer & $4\times4$ training to $32\times32$ testing & Frozen size-16 generator to new devices up to $24\times24$\\
Question & Which action changes can be distinguished? & Which joint statistics and defect rates are reproduced?\\
Diagnostic & Ranking accuracy against a known likelihood & Event gaps, conditional scores, and angular validation\\
\hline\hline
\end{tabular}
\end{table}

\section{A compact neural field with explicit circulation}
\label{extended:sec:phase}
The four terminals in Fig.~\ref{extended:fig:field}(a) are indexed in the order southwest, northeast, southeast, northwest. With $q$ angles per island and $\theta_i=2\pi n_i/q$, the finite Gibbs measure is
\begin{equation}
 P_g(\theta)=Z_g^{-1}\exp[-S_g(\theta)],\quad
 S_g=\sum_c U_{g,c}(\theta_c).
 \label{extended:eq:gibbs}
\end{equation}
The dimensionless action of one path is its electronic free energy divided by $u$, up to an additive constant. We compute this energy using finite-temperature Green functions for a $130$ nm square normal region with four $40$ nm contacts~\cite{transport}. We neglect charging dynamics, magnetic screening, and electronic paths connecting distinct normal regions. Section~\ref{sm:cell} specifies the electronic inputs and the single-path model.

For the compact representation we measure phases in turns, $a_i=n_i/q$. Equation~\eqref{eq:loopdegree} of the main text defines the loop degree. On forward bonds we use $\beta_\mu=D_\mu a-\lfloor D_\mu a+1/2\rfloor$, and on a reversed edge we negate the assigned forward value. The curl and the two periods on the reference row and column are
\begin{align}
 v&=D_x\beta_y-D_y\beta_x,\\
 w_x&=\sum_x\beta_x(x,0),\qquad w_y=\sum_y\beta_y(0,y).
\end{align}
On the torus the sum of the charges vanishes. We fix the two reference paths because deforming a cycle across a vortex changes its winding.

Resolve $\beta=D\psi+A(v,w)$ with $\psi$ of mean zero and $A$ divergence free. The longitudinal projection at nonzero momenta fixes the Fourier coefficients $\widehat\psi$. The curl and two reference periods fix $A$. With parameters $\eta=(a_0,\widehat\psi,v,w)$ the network evaluates a Fourier layer, adds a line integral and wraps the result,
\begin{equation}
 {\cal D}_i(\eta)=2\pi\left[a_0+\psi_i-\psi_0+
              \sum_{\ell\in\gamma_{0i}} A_\ell\right]\bmod 2\pi .\label{supplement:eq:decode}
\end{equation}
Every closed path has integral circulation. Restricted to parameters giving the allowed principal bonds and clock phases, this map has an inverse (Appendix~\ref{supplement:app:map}). The correlated parameter measure is proportional to $\exp[-S_g({\cal D}\eta)]$ on that support. For any observable vector $O$, the normalized generating functional is
\begin{equation}
 {\cal Z}_g[J]=
 \frac{\sum_\eta e^{-S_g({\cal D}\eta)+J\cdot O({\cal D}\eta)}}
 {\sum_\eta e^{-S_g({\cal D}\eta)}} .
\end{equation}
The change of coordinates has unit multiplicity. The number of parameters still grows with volume and the sampler must explore the correlated measure. Learning enters the cell action, the discriminative scores and, separately, the distribution of observed signs.

\begin{figure}[t]
\centering
\includegraphics[width=.99\textwidth,height=.743\textheight,keepaspectratio]{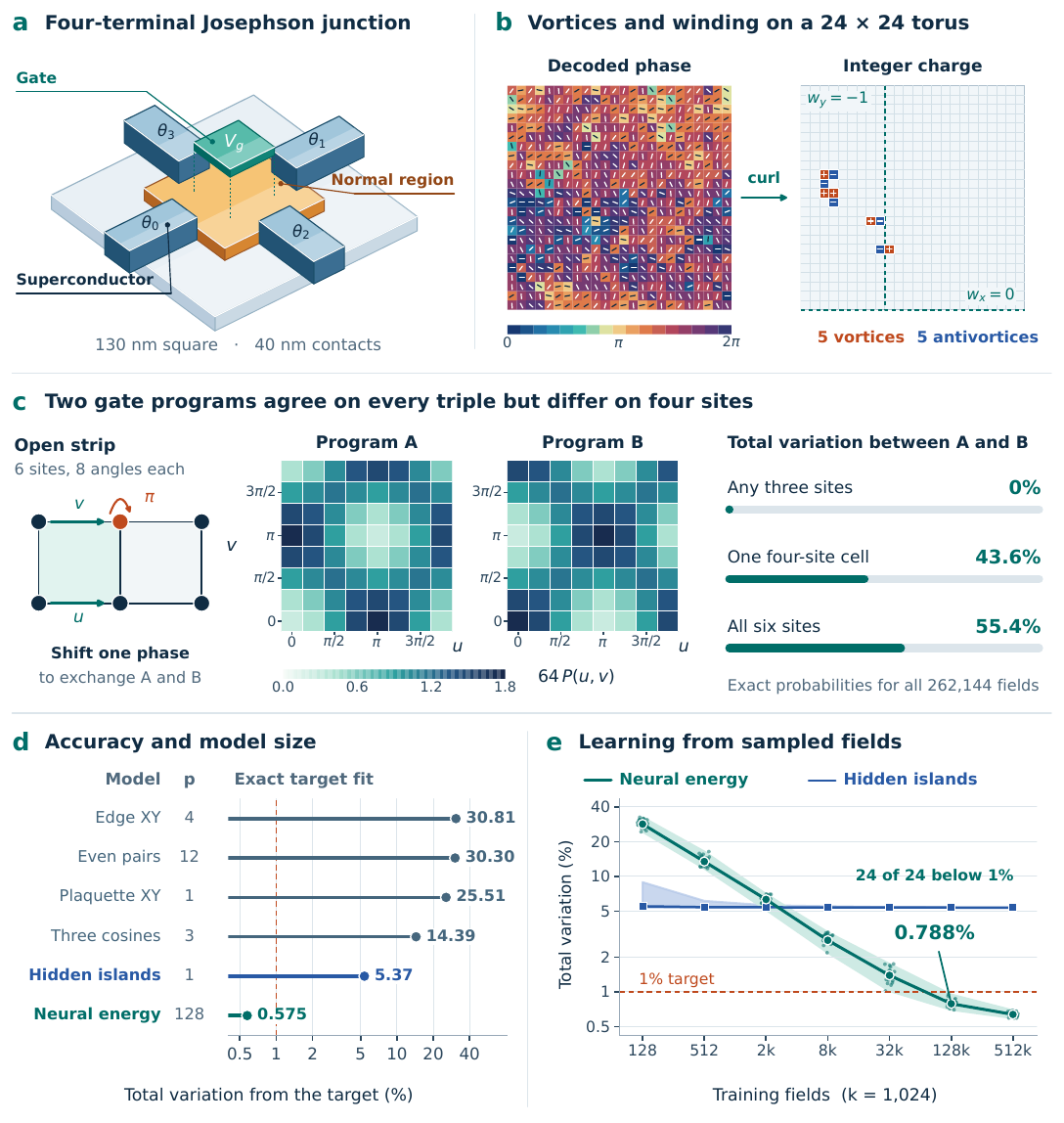}
\caption{\label{extended:fig:field}Learning a compact phase field. (a) Four contacts share a normal region. The gate controls onsite energy. Heights and gate placement are schematic. (b) A single-path $24\times24$ field at 17 angles per site. Principal phase differences give the signed charges and two periods on the dashed loops. (c) A separate six-site strip has eight branches per cell and eight angles per site. One $\pi$ shift exchanges programs. Maps show directed edge differences, bars the total variation (TV) of the indicated site marginals. (d) Full-law errors for population fits with $p$ fitted parameters. (e) Medians and ranges over 24 training sets with individual neural fits. Dashed lines mark 1\% TV. At $131{,}072$ training fields the neural median is $0.788\%$. This test sums over all $8^6$ configurations of the strip.}
\end{figure}

The periodic field in Fig.~\ref{extended:fig:field}(b) tests the decoder with noncontractible cycles. The open strip in panels (c--e) removes those cycles and isolates the local interaction.

\section{Equal winding probabilities reduce the learning problem}
\label{extended:sec:control}

Two sources can agree on every side and diagonal bond distribution, the probability of a vortex-free field and its conditional winding probability. Each of these measurements alone then carries no class information. Taken together, their equalities constrain the change in the action and identify which correlations a classifier should use.

We learn the single-path action with a cosine layer whose integer frequencies sum to zero. Pooling under square symmetry and sign reversal gives 85 features with $\|\vd k\|_1\leq12$. A linear readout fits energies without sector labels. For classification we vary twelve low-frequency coefficients, six on pairs of sites and six on groups of four sites. With $F$ the extensive feature vector, the perturbed action is $S_x=S_0+x^\mathsf{T}F$.

On the seven-angle $4\times4$ torus define $V$ by $v=0$ everywhere and $W$ by $w_x\ne0$. Write $a=\log P(V)$ and $b=\log[P(V,W)/P(V,\overline W)]$. Differentiation gives
\begin{align}
 \nabla a&=\langle F\rangle-\langle F\rangle_V,\\
 \nabla b&=\langle F\rangle_{V,\overline W}-\langle F\rangle_{V,W}.
\end{align}
A row transfer matrix sums the finite ensemble, including rare winding sectors. Six Fourier means determine the two even bond distributions. Their derivatives are rows of the negative feature covariance per cell. Together with two independent curvature constraints and $\nabla a,\nabla b$, they give a Jacobian of numerical rank ten. Independent unreduced row insertions confirm this rank. Details of the tensor contraction, singular values and residuals appear in Appendices~\ref{supplement:app:checks} and \ref{supplement:app:validation}.

\begin{figure}[t]
\centering
\includegraphics[width=.96\textwidth]{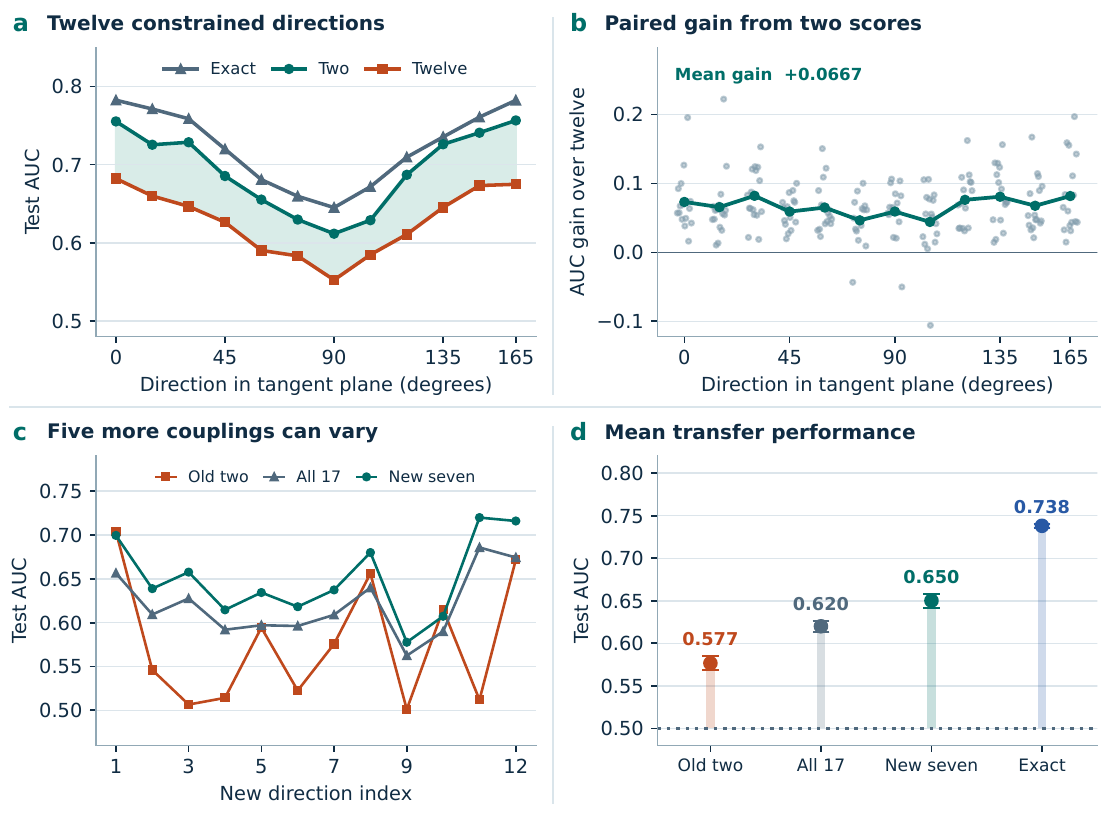}
\caption{\label{extended:fig:constraints}Learning with equilibrium constraints. (a) Area under the receiver operating characteristic curve (AUC) after transfer from $4\times4$ to $32\times32$ for twelve directions. Shading separates the two-score and twelve-score fits. (b) Paired differences for sixteen training sets per direction and their means. (c) Allowing five three-site weights to vary leaves seven free directions. Each of twelve new tasks compares the old two scores, all seventeen features and the updated seven scores. (d) Means with paired resampling intervals. Exact denotes likelihood ranking. Each fit uses 1024 examples per class.}
\end{figure}

Let the columns of $B$ span the two-dimensional null space. For opposite points on one smooth constraint-preserving path with tangent $Bh$, the centered log likelihood ratio has leading term
\begin{equation}
 -2t h^\mathsf{T}B^\mathsf{T}(F-\langle F\rangle_0)
 +O(t^3).
\end{equation}
Centering here subtracts a configuration-independent intercept. The remainder follows by subtracting the Taylor expansions at $\pm t$ at fixed volume. The common scores $B^\mathsf{T}F$ implement a physical form of local score compression~\cite{score,nuisance,ratio,sbi}. Computing $B$ requires the reference law and the constraints.

For twelve directions at $t=\pm0.02$, the mean test AUC is $0.6943$ with two fitted slopes and $0.6275$ with twelve. The paired gain is $0.0667$ with a resampling interval $[0.0610,0.0726]$ conditional on the chosen tasks. Each direction uses sixteen training sets and twelve test-chain pairs. When five three-site couplings can also move, the nullity increases to seven. The old scores give $0.577$, the seven new ones $0.650$, and the unrestricted fit $0.620$ (Fig.~\ref{extended:fig:constraints}). The equalities are imposed on the training torus. They need not survive a change of size. What transfers is a ranking trained with that prior.

\subsection{Training data required for a fixed ranking accuracy}
We measure the training cost of learning one prescribed perturbation using continuous-phase trajectories on a $4\times4$ torus and twelve pairs of $64\times64$ test chains. At each training count a fit passes if its mean test AUC reaches $0.90$. We report the first count at which at least $90\%$ of 128 paired fits pass and maintain that success fraction at every larger count tested. This criterion measures reliability on one task, separately from the mean across twelve directions.

\begin{figure}[t]
\centering
\includegraphics[width=.95\textwidth]{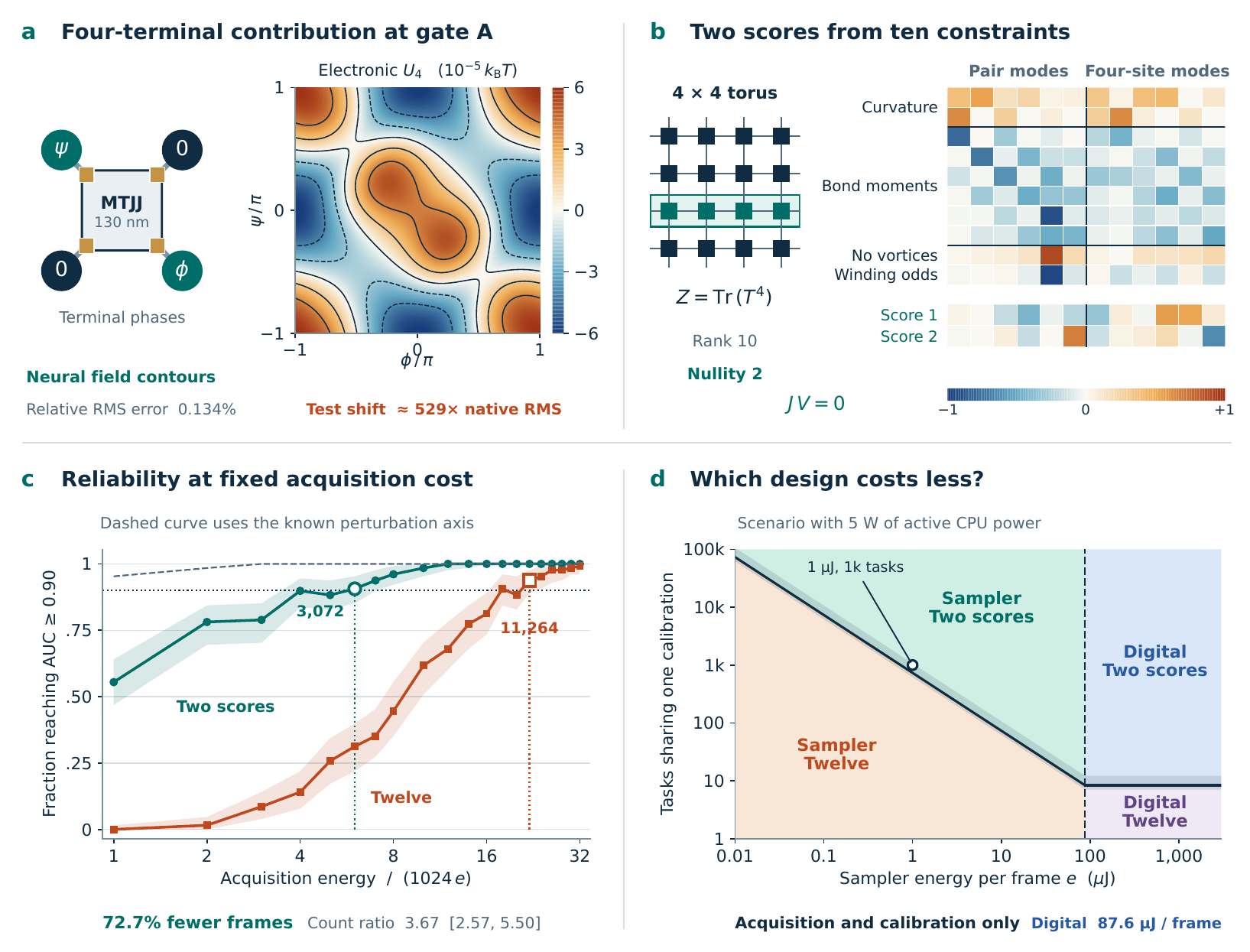}
\caption{\label{extended:fig:acquire}From the single-path junction to a training budget. (a) Neural contours overlay the four-terminal energy on an eleven-angle grid at gate A ($-6.4990$ meV). The imposed change is about $529$ times the native root-mean-square amplitude. (b) The ten response constraints leave two directions. (c) Open symbols mark sustained success on the sampled grid. The dashed curve supplies the direction in advance. (d) The four regions minimize acquisition and calibration cost under assumed prices. Shading in (c,d) gives 95\% bootstrap ranges over fits and test chains.}
\end{figure}

The two-score fit crosses at $3{,}072$ frames per class and the unrestricted fit at $11{,}264$ (Fig.~\ref{extended:fig:acquire}). The ratio is $3.67$ with a bootstrap interval of $[2.57,5.50]$. Knowing the perturbation axis in advance reduces the data requirement further. The price map assumes 5 W of active CPU power, giving an estimated $87.6\,\mu{\rm J}$ per digital frame. A reference calculation can itself be costly. For a frame price $e_f$ and $M$ tasks per calibration, the two-score design uses less energy when $2(11{,}264-3{,}072)e_f>E_{\rm cal}/M$. For example, assigning $12.02$ J to calibration, $1\,\mu{\rm J}$ to a frame, and $M=1000$ gives $18.16$ versus $22.53$ mJ per task. These illustrative budgets exclude setup, fitting and evaluation. Appendix~\ref{supplement:app:cost} examines sampling schedules and a separate driven circuit.

\section{From gate control to a thermal signal}
\subsection{Resolving a four-terminal current}
An engineered action change that is easy to learn could be very difficult to produce. The contour agreement in Fig.~\ref{extended:fig:acquire}(a) tests the representation of a small native term. To find a stronger physical response we sweep the model gate around $D=1.3339103$ meV. Clamp terminal 0 at $\pi/2$ and take the other terminals through the eight settings $\pi b$, where $b$ is a three-bit vector. With the convention $I_0=(2e/\hbar)\partial_{\theta_0}F_{\rm el}$, form
\begin{equation}
 {\cal I}=\tfrac18\sum_b(-1)^{|b|} I_0(\pi/2,\pi b).
\end{equation}
Each binary sum removes even harmonics on one terminal. Gauge invariance makes the remaining index on terminal 0 odd as well. The contrast therefore selects a subset of four-terminal modes.

\begin{figure}[t]
\centering
\includegraphics[width=.9\textwidth]{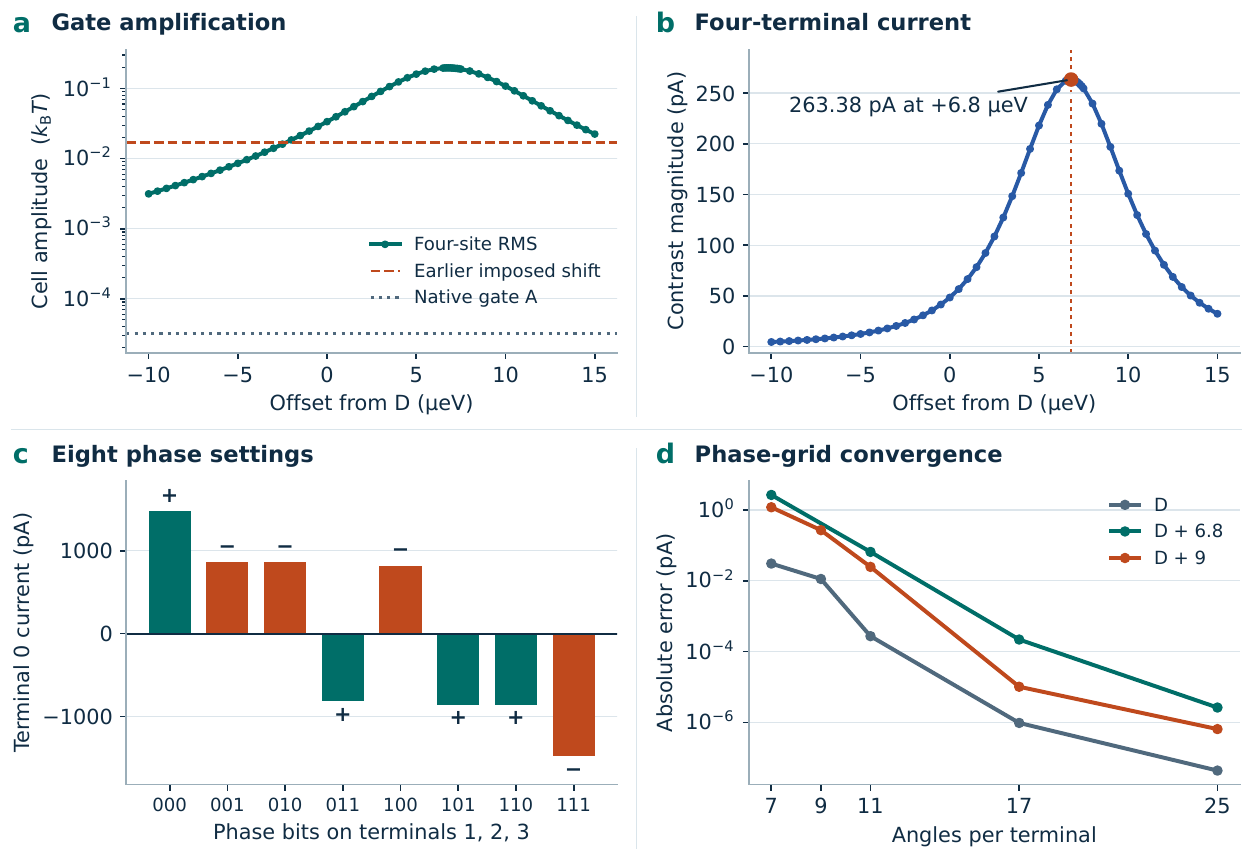}
\caption{\label{extended:fig:current}Gate scan in the phase-clamped electronic model. (a) Root-mean-square amplitude of all four-site modes. (b) Magnitude of the parity-weighted current. (c) The eight currents at the sampled maximum carry the indicated signs in the contrast. (d) Spectral differentiation approaches the direct electronic result as the phase grid is refined. Offsets are relative to $D=1.3339103$ meV.}
\end{figure}

Of 59 offsets from $-10$ to $+15\,\ue$, the largest sampled magnitude occurs at $+6.8\,\ue$ (Fig.~\ref{extended:fig:current}). The predicted contrast is $-263.38$ pA, compared with $-0.039$ pA at the single-path gate A. The 25-angle calculation agrees with direct evaluation using 2048 frequencies to within $10^{-5}$ pA. Here the full four-site root-mean-square amplitude reaches $0.19672\,k_BT$. This gives a reason to choose these gate levels for the parallel paths below. The sweep also changes lower-order couplings, so it does not implement the constrained perturbation of the preceding section.

\subsection{The thermal signature after refitting local interactions}
Allowing the phases to fluctuate changes the signature of the microscopic coupling. At the nearby offset $+7\,\ue$, deleting four-site terms costs $0.01485$ nats per $4\times4$ array on the seven-angle grid. Refitting interactions through three sites to match their moments reduces this divergence to $0.0000964$ nats. On $32\times32$ arrays the likelihood AUC falls from $0.805$ for deletion to $0.541$ for a local refit (Fig.~\ref{extended:fig:thermal}). Lower-order interactions absorb most of the measured thermal signature in this comparison.

\begin{figure}[t]
\centering
\includegraphics[width=.9\textwidth]{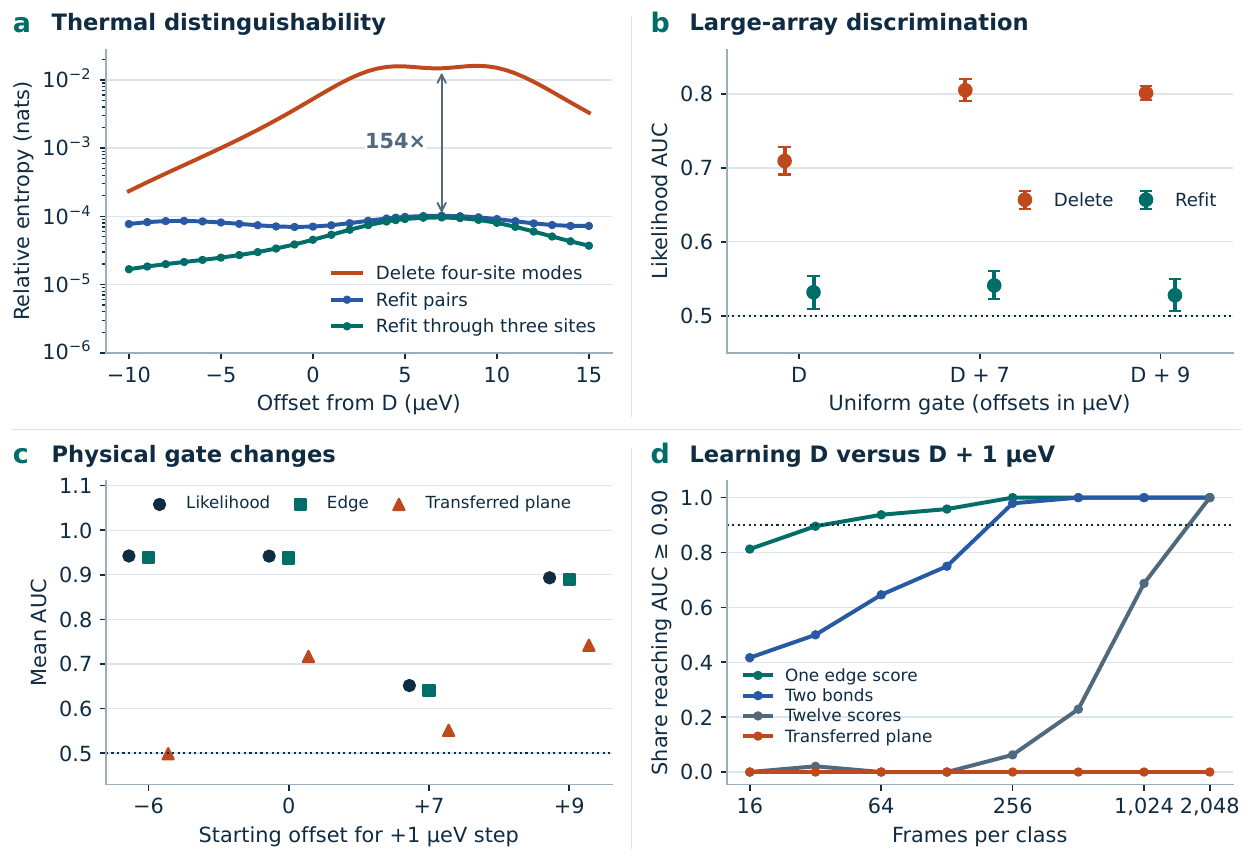}
\caption{\label{extended:fig:thermal}Thermal tests with freely fluctuating phases. (a) Exact finite-array divergence after deletion or moment matching. At $+7\,\ue$ the two divergences differ by a factor of 154 for the refit through three sites. (b) Likelihood discrimination on a 17-angle grid with $32\times32$ sites. Error bars give pointwise 95\% intervals over twelve test-chain pairs. (c,d) Transfer from $4\times4$ samples to $32\times32$ fields for gate steps on a seven-angle grid, using 2048 frames per class in (c). The transferred plane was constructed for a different constrained family. The horizontal dotted line in (d) marks 90\% success.}
\end{figure}

For the gate change from $D$ to $D+1\,\ue$, a single edge score passes the $0.90$ AUC criterion in 45 of 48 fits at 64 frames per class. The transferred plane misses this signal. To isolate a joint correlation experimentally, one would like a control that keeps low-order distributions fixed by construction. The eight settings used to filter the current suggest how to build such a control into the action.

\section{Vortex information in a half-circle readout}
\label{extended:sec:sign}
We encode the $q=12$ phases by $s_i=+1$ for $0\le n_i<6$ and $s_i=-1$ otherwise. Summing Eq.~\eqref{extended:eq:gibbs} over compatible clock fields gives the target sign marginal $P_g^s$. We first determine which topological quantities survive this projection, then test how accurately the generator reproduces the joint sign law.

\subsection{A programmable symmetry}
Let $\phi$ contain the three relative terminal phases measured from the first terminal. We sum eight positive branch contributions in parallel, with offsets $\pi b$ for $b\in\{0,1\}^3$. The ideal program has action
\begin{equation}
 U(\phi)=\sum_b U_{\sigma(b)}(\phi+\pi b),
 \quad \sigma(b)=\begin{cases}H& |b|\ \mathrm{even},\\ L& |b|\ \mathrm{odd}.\end{cases}
 \label{extended:eq:program}
\end{equation}
Here $|b|$ counts ones, and $H,L$ denote the higher and lower onsite energies in Table~\ref{extended:tab:models}. Filtering by parity retains relative harmonics with indices all even or all odd. In particular, shifting any two terminal phases by $\pi$ permutes branches of the same parity, even when one terminal is the reference. Shifting a whole row or column thus costs zero action. Its effect on the observation is a line of flipped signs. This is related to the subsystem symmetry of plaquette spin models~\cite{plaq}.

For each disordered sample we draw independent uniform branch gain errors of rms $0.05$ and three offset errors of rms $0.001$ rad per branch and face. These parameters are held fixed over the thermal ensemble. We interpolate the supplied 24-angle tables by Fourier shift and evaluate them on twelve angles. The model assumes independently adjustable branches and exact knowledge of their actions. Establishing these inputs on a fabricated device is a separate problem.

\subsection{A control invisible to three-site measurements}
Call the assignment in Eq.~\eqref{extended:eq:program} A and its interchange of $H,L$ B. These labels refer to branch patterns here. On an even torus a site shift $\theta_{xy}\mapsto\theta_{xy}+\pi xy$ interchanges the uniform programs because every face has an odd number of shifted corners. On any three or fewer observed sites the shifts can be canceled by flipping whole rows and columns. Indeed, a site specifies an edge between its row and column. Three distinct edges cannot contain a cycle in this bipartite graph, so one may solve the required flip equations successively along each tree. The two programs therefore have identical marginals on those sites, whereas a four-phase cosine around one face reverses sign.

\begin{figure}[t]
\centering
\includegraphics[width=.84\textwidth,height=.69\textheight,keepaspectratio]{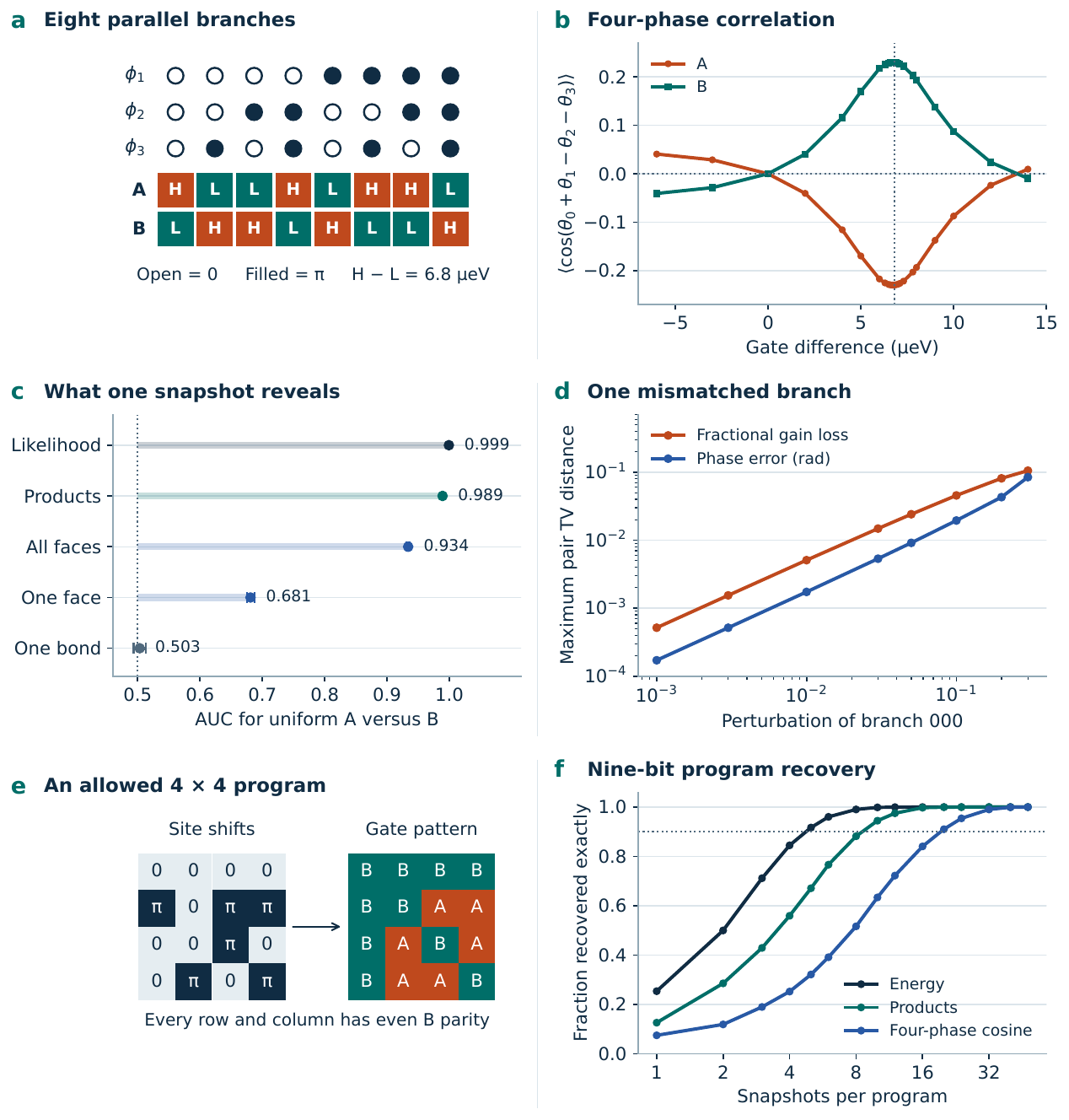}
\caption{\label{extended:fig:program}Encoding a correlation in the branch assignments. (a,b) Interchanging the two gate levels reverses the four-phase response. (c) One bond is uninformative in the ideal array. (d) A single branch mismatch leaks information into pairs. (e) Site shifts generate patterns with even B parity along each row and column. (f) Exact recovery of all nine program bits on a $4\times4$ torus. Panels (b,d) use eight angles and (c,f) use 24.}
\end{figure}

The row and column checks leave $(4-1)^2=9$ free program bits on a $4\times4$ torus. At eight phase snapshots spaced eight sweeps apart, the constrained energy decoder recovers $4056$ of $4096$ trials over all 512 patterns, compared with $64.18\%$ complete recovery when scoring faces independently (Fig.~\ref{extended:fig:program}). This decoder receives the phases. The neural generator below faces a different problem because it sees only signs.

\subsection{Sensitivity to the circuit}
A classical inductive lead introduces a fluctuating phase drop $\delta$ with energy $(\hbar/2e)^2\delta^2/(2L_{\rm lead})$. Integrating independent unwrapped drops convolves each branch Boltzmann weight with a Gaussian in the terminal phases. Identical leads preserve the permutation argument. Branch mismatches can break it. We therefore test a separate calibrated design with gate offsets $-10$ and $+4.5\,\ue$ and adjustments to both gates and phases (Fig.~\ref{extended:fig:leads}).

\begin{figure}[t]
\centering
\includegraphics[width=.9\textwidth,height=.67\textheight,keepaspectratio]{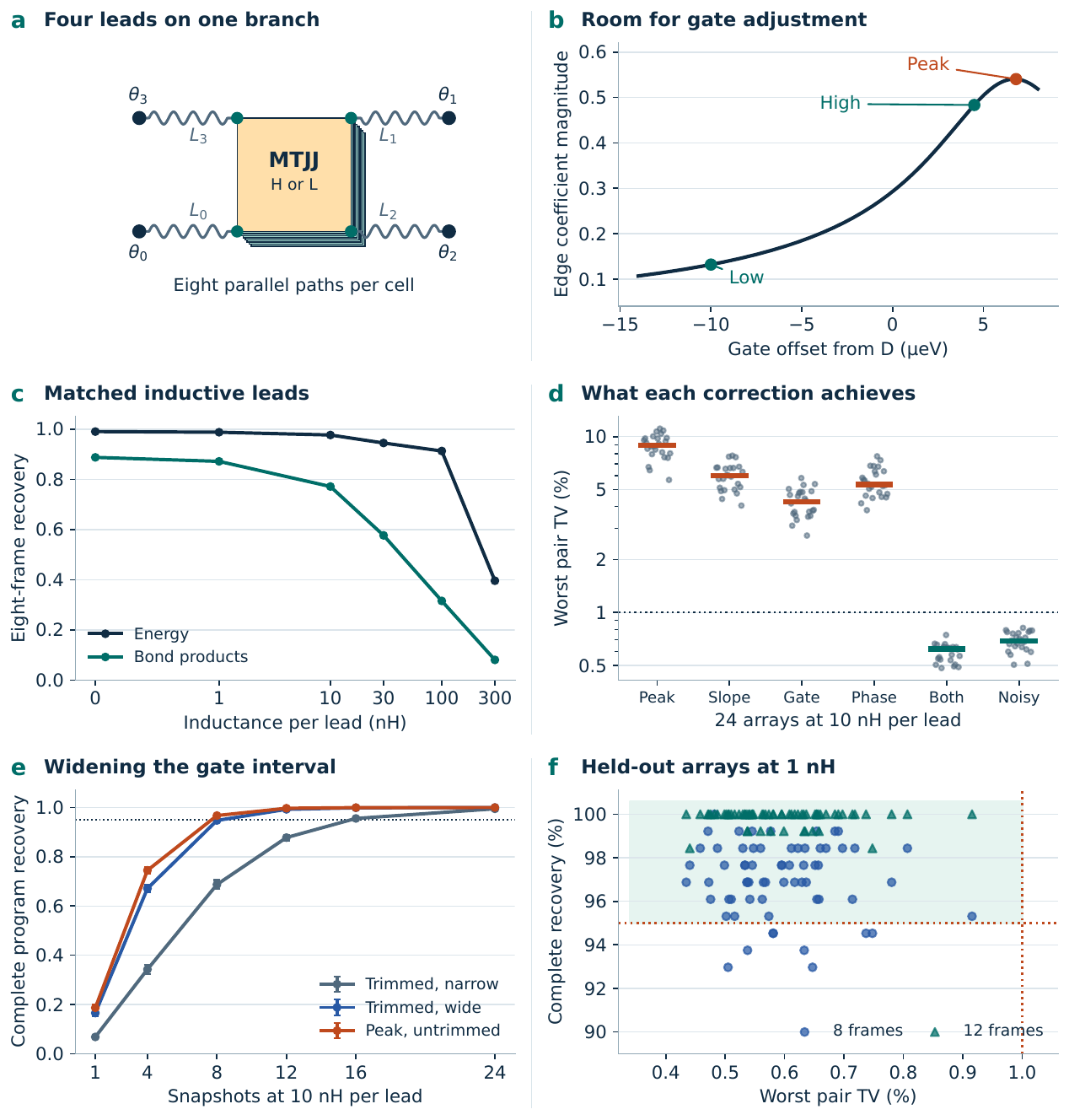}
\caption{\label{extended:fig:leads}Circuit tolerance in simulated four-by-four arrays. (a,b) Inductive leads and gate choices. (c) Recovery with matched leads. (d,e) Calibration on the slope of the response trades pair leakage against frames needed for decoding. (f) Each held-out device contributes two recovery rates at the same pair leakage. Dotted lines mark the design criteria of 95\% recovery and 1\% worst-pair total variation.}
\end{figure}

Assuming residual phase errors of $0.001$ rad rms and gain estimation errors of $0.2\%$ rms, we test this design at $1$ nH per lead. In this case, all 64 held-out simulated devices met both criteria with twelve frames. The decoder recovered $8179$ of $8192$ trials. For uniform A versus B the largest total variation over 120 phase pairs and all devices was $0.916\%$ on the six-angle grid. This maximum concerns an observed collection of pair marginals. The ideal construction itself shows why such agreement allows very different joint laws. To test the distinction directly, we first compare entire laws on a smaller system.

\subsection{What the observations determine about the circuit}
The compact decoder represents conventional XY arrays and multiterminal arrays alike. A plaquette XY interaction already supports independent line symmetries~\cite{rotor}. The junction calculation supplies a microscopic route to a specific combination of harmonics. We determine which interactions the observed phases require and how hidden circuit elements affect that inference.

\textbf{Proposition (separation on observed sites).}
Let $P_A,P_B$ be positive laws on a finite phase grid with identical marginals on every set of at most three sites. Let $Q$ be any positive Gibbs law on these same variables with arbitrary potentials of support at most three. For $M=(P_A+P_B)/2$ and either $i=A,B$,
\begin{equation}
 \KL(P_i\Vert Q)=\KL(P_i\Vert M)+\KL(M\Vert Q)
 \label{extended:eq:sep}
\end{equation}
provided the two programs are interchanged by an involutive relabeling of configurations.

\emph{Proof.} The expectation of $\log Q$ depends only on the specified marginals, so it agrees under $P_i$ and $M$. The relabeling leaves $M$ invariant, hence the same holds for $\log M$. Subtracting the two expectations of $\log(M/Q)$ gives Eq.~\eqref{extended:eq:sep}. More generally, even without a relabeling, two such lower-order laws with the same marginals coincide. The expectation of their log ratio agrees under both laws, so their two directed divergences sum to zero~\cite{expo}. \hfill$\square$

The first term on the right equals the Jensen--Shannon divergence of the programs. It bounds the error of \emph{each} lower-order fit, even if fitted separately and with arbitrary interaction range. A common mixture need not itself be lower order. The result gives a floor in nats, with no direct lower bound on total variation (TV) from Pinsker's inequality.

\begin{figure}[t]
\centering
\includegraphics[width=.9\textwidth,height=.71\textheight,keepaspectratio]{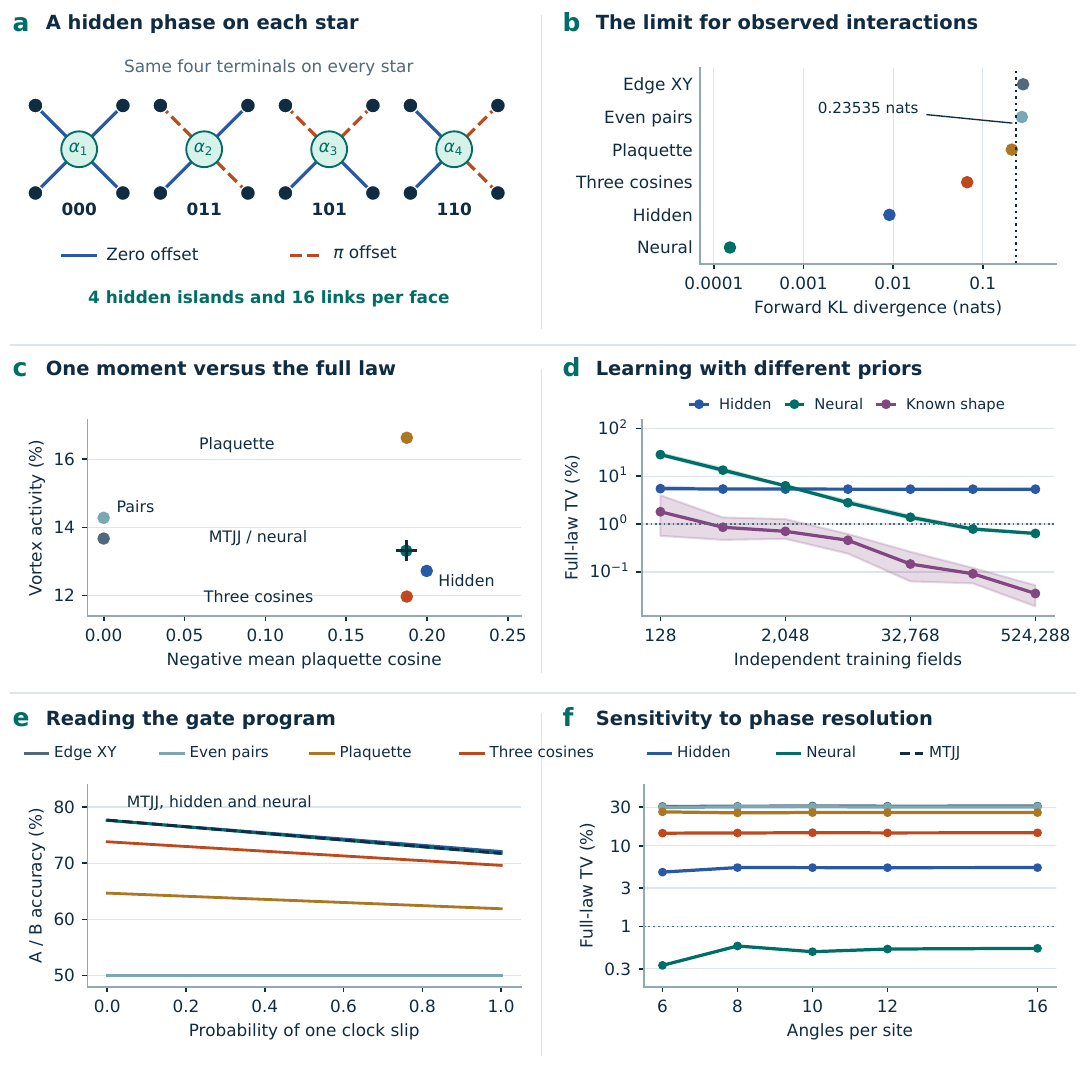}
\caption{\label{extended:fig:comparison}What can a lower-order circuit reproduce? (a) Each hidden phase couples to the same four corners. Bits specify offsets at terminals 1--3. (b) Forward divergence at eight angles. The dotted bound applies to observed interactions through three sites. The hidden and four-site models lie outside that class. (c) The plaquette cosine alone misses the frequency of unambiguous unit charges. (d) Medians and interquartile ranges over 24 training sets. Known shape fits one multiplier of the supplied MTJJ action. (e) Optimal equal-prior accuracy for each model after a random one-step read error at one site. (f) Population fits at each resolution. Colors in (c,e,f) follow (b). The dark cross in (c) and dashed line in (e) mark the MTJJ target.}
\end{figure}

\textbf{Two adjacent cells.}
Consider an open $2\times3$ array with the two ideal gate assignments. Shifting the top middle site by $\pi$ exchanges the programs. The row and column argument still applies. We enumerate all $8^6$ phase fields, using a global phase quotient for fitting. The divergence floor is $0.23535$ nats per strip. Enumeration of all twenty three-site marginals gives a maximum A/B TV below $2\times10^{-15}$. Reducing the gain of branch 000 by 5\% in each cell raises it to $1.47\%$. The exact theorem cannot be applied to that perturbed law.

The conventional edge XY fit gives TV $30.81\%$ from program A [Fig.~\ref{extended:fig:field}(d)]. Its forward divergence is above the lower bound in Fig.~\ref{extended:fig:comparison}(b). A single plaquette cosine matches its target expectation of $-0.18746$, yet misses the full law by $25.51\%$. Including all three inequivalent two-plus, two-minus cosines reduces the error to $14.39\%$. This comparison isolates information beyond the selected four-phase moment.

\textbf{A pairwise circuit with hidden islands.}
Give each face four independent auxiliary phases. Each couples to all four corners by ordinary cosine links with fixed offsets [Fig.~\ref{extended:fig:comparison}(a)]. Summing over the auxiliary phases generates a four-site potential. With one fitted link strength the resulting strip has TV $5.37\%$. Its optimal program discrimination accuracy is $77.64\%$, close to the target $77.70\%$. Thus program discrimination alone cannot identify the circuit. This construction uses eight auxiliary phases and 32 links across the strip. The target assumes sixteen four-terminal branches. These component counts carry different calibration costs.

\textbf{Learning the entire distribution.}
A symmetry-averaged neural energy fitted to the population gives TV $0.575\%$. At 2048 independent training fields the median neural error is $6.32\%$, compared with $5.41\%$ for hidden islands. At 8192 fields the medians are $2.80\%$ and $5.39\%$, respectively [Fig.~\ref{extended:fig:field}(e)]. With $32{,}768$ independent training draws, none of 24 fits reach $1\%$. At $131{,}072$, all 24 pass, with median $0.788\%$ and maximum $0.948\%$. A second set of 24 fits with new initializations and draws also passes. Here the network learns a local energy, and exact normalization supplies the probability law. This result covers six fully observed sites. The large-array tests use a different readout and a generator that must sample the joint sign law.

\subsection{Signed circulation and unsigned activity}
We return to the twelve-angle sign experiment in Table~\ref{extended:tab:models}.
On an even clock, a phase difference of $\pi$ has two equally short paths. For the following physical readout set a face aside as ambiguous if any of its edges is antipodal. Define $D_c=1$ if the face is unambiguous and $|v_c|=1$, and $D_c=0$ otherwise. Its unconditional mean counts resolved active faces per lattice face. It excludes all ambiguous events from the numerator. We also record the ambiguity rate.

The ideal action table is invariant under phase reversal. The reflection $n_i\mapsto5-n_i\bmod12$ combines reversal with a common rotation. It fixes every observed sign while reversing all unambiguous circulations. Thus, for the ideal law, at every sign configuration of positive probability,
\begin{equation}
 {\mathbb E}\big[v_c\,\mathbf1_{\rm unambiguous}\mid s\big]=0 .
 \label{extended:eq:reflection}
\end{equation}
The same reflection reverses a reference period on a loop free of ties. Access to all 576 signs leaves this ambiguity intact. Offset errors can break the reflection, so the exact result applies to the ideal array.

\begin{figure}[t]
\centering
\includegraphics[width=.96\textwidth]{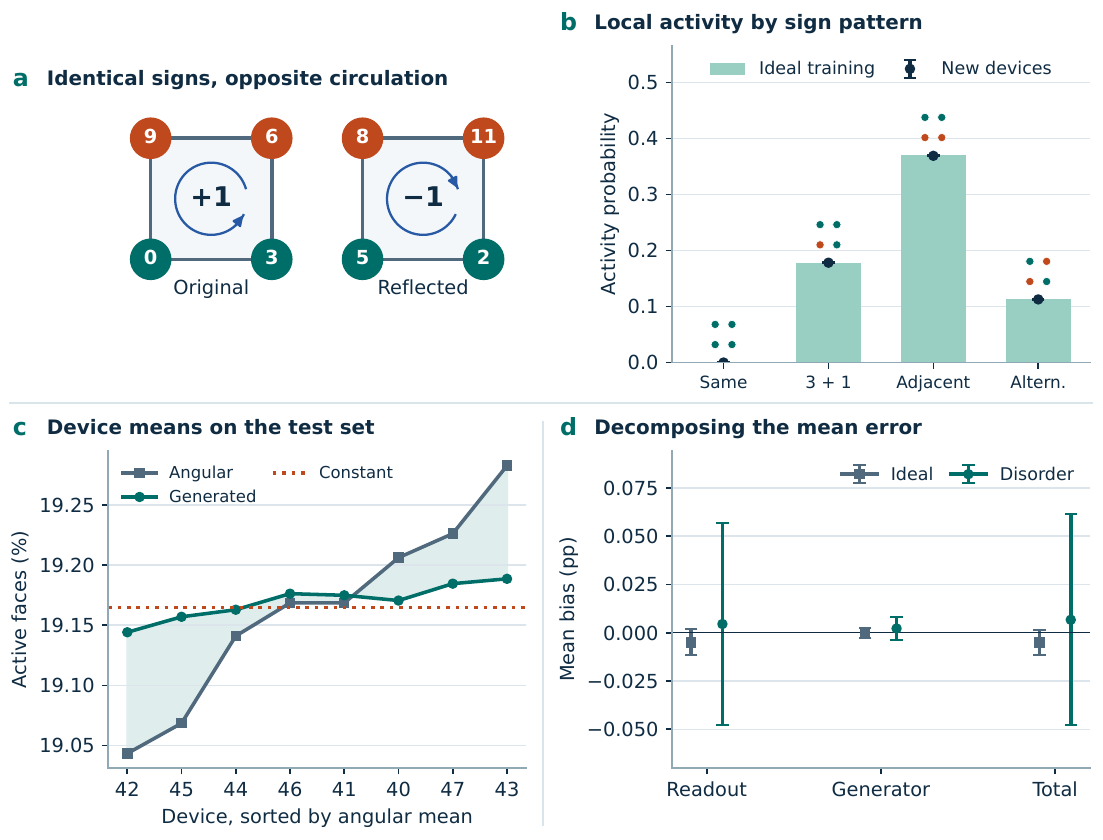}
\caption{\label{extended:fig:defects}Testing topology after projection. (a) Two clock configurations related by reflection. Numbers label bins in counterclockwise order from the lower left. Green and orange represent the two observed signs. (b) Activity probability for equal signs, a lone minority, an adjacent pair and an alternating pattern. The dot arrangements illustrate each group. The readout uses all sixteen patterns separately. (c) Angular and inferred activity rates for eight new devices, sorted by the measured rate. The dotted line is the constant training rate. (d) Bias from the readout, sign generation, and their sum in percentage points (pp). Error bars give pointwise 95\% intervals across eight independent replicates.}
\end{figure}

Unsigned activity remains predictable. We estimated a sixteen-entry table $f(s_c)=P(D_c=1\mid s_c)$ from one independent ideal $16\times16$ simulation of 16\,384 fields. Its entries range from zero for a uniform sign to approximately $0.37$ for two adjacent signs of each kind. In the first case the four phases lie within a single open semicircle and cannot wind. The pattern effects are visible in Fig.~\ref{extended:fig:defects}. We return to the quantitative test of this readout after defining the generator.

\section{Testing the joint sign distribution}
\label{extended:sec:tests}
Let $Q$ denote the law actually sampled, including a finite number of local updates when used. For any event $E$ and any function with $|h|\le1$,
\begin{align}
 \|P_g^s-Q\|_{\rm TV}
 &=\sup_E |P_g^s(E)-Q(E)|\nonumber\\
 &\ge \tfrac12|\langle h\rangle_{P_g^s}-\langle h\rangle_Q|.
 \label{extended:eq:witness}
\end{align}
Writing $(1+h)/2$ as an integral over its threshold events proves the inequality. It also bounds the mean device distance when we take the absolute value after averaging the differences, even for device-specific tests. Our one-percentage-point tolerance applies to the joint law of the entire sign field.

We select linear threshold events on physical features using a classifier two-sample procedure~\cite{two}. For two samples, let $m_P,m_Q$ denote the training means of a feature vector and $C$ its covariance on the pooled training sample. Set
\begin{equation}
 w=(C+0.1\,\mathrm{diag}\,C)^{-1}(m_P-m_Q).
 \label{extended:eq:det}
\end{equation}
The event is $w^\mathsf{T}(z-(m_P+m_Q)/2)>0$. For the high-dimensional position-specific pair test we instead take $w=m_P-m_Q$. Separate samples give the signed probability difference, in percentage points (pp). Negative estimates are retained. Population gaps need not add, and selecting many tests cannot provide an upper bound by Eq.~\eqref{extended:eq:witness}.

\subsection{Architecture and periodic boundary information}
A convenient coordinate is the plaquette sign $p_c=\prod_{i\in c}s_i$. The product along any complete row or column of plaquettes equals one. It suffices to specify an $(L-1)^2$ square of plaquettes, $2(L-1)$ first-row and first-column bonds, and an origin sign. Successive multiplication reconstructs the whole field. Configurations with the same plaquettes differ by row and column flips. The ideal symmetry therefore makes the remaining $2L-1$ bits uniform conditional on the plaquettes.

We first compare models trained on individual simulated devices, using the same data budget and the same fitted law for the boundary bits. We include local linear, multilayer, tied convolutional, Born-amplitude and attention predictors, an autoregressive attention model with access to all earlier plaquettes, and a real matrix product state (MPS) Born machine of bond dimension four~\cite{van,att,mps,peps}. A periodic control assigns each of five types of translated plaquette products to its last independent variable, after eliminating the closing row and column. This makes some of its inputs long products. The models have different parameter counts and training costs.

\begin{figure}[t]
\centering
\includegraphics[width=.94\textwidth]{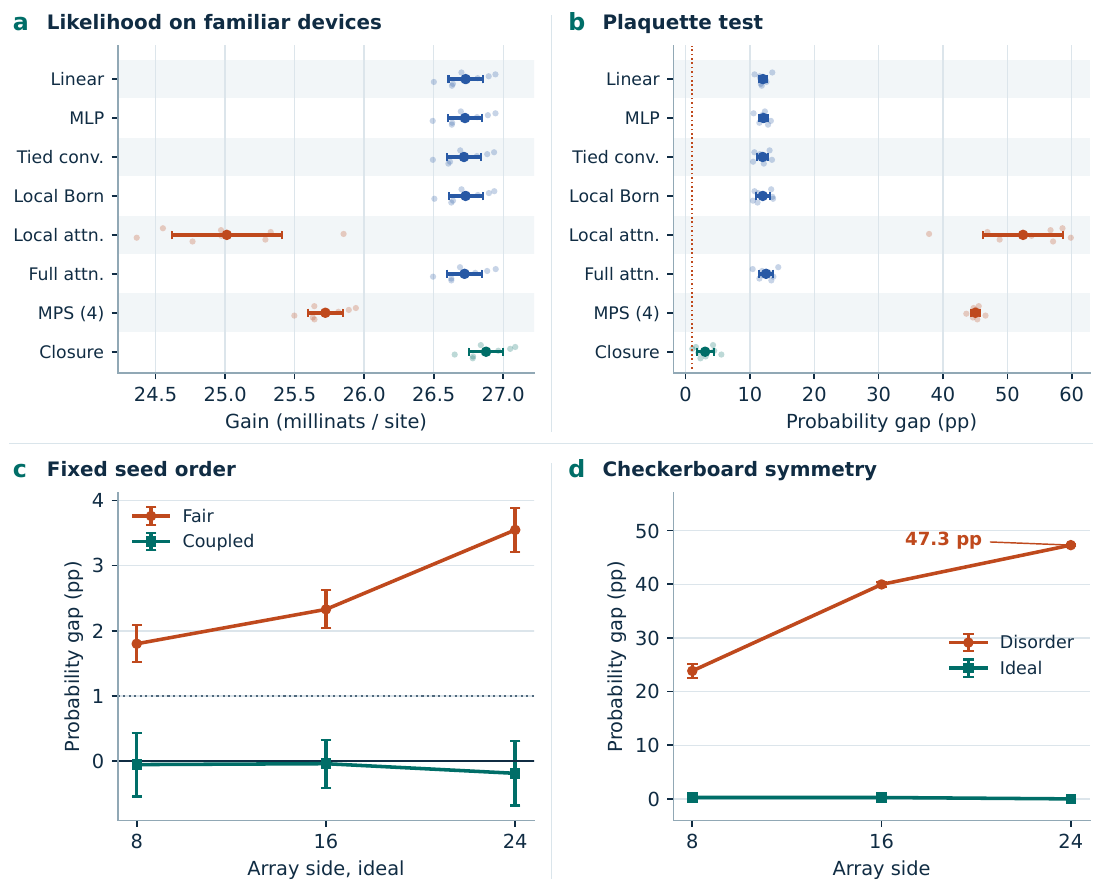}
\caption{\label{extended:fig:tests}Architecture, sampling order and symmetry. (a,b) Log gain above uniform and held-out plaquette event gap for the same disordered $24\times24$ devices. Full attention and closure use different nonlocal features. The local Born predictor differs from the global MPS. (c) On ideal arrays the fixed seed order assigns an exact probability to a ring event. Coupling the seed spins changes that probability. (d) Estimated lower bound from a checkerboard-odd score for any generator invariant under this transformation. Intervals are pointwise 95\% across eight replicates. Faint points in (a,b) show individual devices.}
\end{figure}

At $L=24$ and 5\% disorder, the linear, multilayer, local Born and full-attention models gain $26.72$ to $26.73$ millinats per site over uniform (Fig.~\ref{extended:fig:tests}). Their plaquette event gaps span $12.0$ to $12.5$ pp. The periodic control reaches $26.88$ millinats and a gap of $3.05$ pp. The global MPS gives $25.72$ millinats and $45.04$ pp. At the tested capacities and budgets, supplying the periodic closure information changes this observable more than switching predictors on a fixed context.

\subsection{An obstruction from the order of generation}
Consider a discrete inverse renormalization group (RG) generator inspired by multiscale tensor and neural constructions~\cite{mera,rg}. It begins with a uniform sign grid of side $L/8$ and doubles the resolution three times. Each step retains old sites at even--even coordinates. It fills odd rows at even columns, then the transposed group, then the remaining corners. Conditional probabilities depend on products of the other three corners of previously available rectangles. Odd functions of those products preserve the line symmetries. We use a neural logit with a linear term and eight hyperbolic tangent units.

At the final step suppose the first signs $s_{2i+1,4j}$ and $s_{4j,2i+1}$ are jointly independent fair coins conditional on the old sites. Later updates within the hierarchy leave them fixed. Then
\begin{equation}
 b_{ij}=s_{2i,4j}s_{2i+1,4j},\quad
 b'_{ij}=s_{4j,2i}s_{4j,2i+1}
\end{equation}
are also independent fair signs. Each uses a distinct new coin. The conditional law is independent of the inherited sites, including those shared by multiple bonds.

Along each of the $L$ rings obtained by fixing $i$ and orientation, the products $b_{ij}b_{i,j+1}$ are $1\times4$ rectangle observables, with the axes interchanged for $b'$. Write $p=L/4$. Each sequence with an even number of negative products has two preimages. The probability generating polynomial for that count is
\begin{equation}
 G_p(z)=2^{1-p}\sum_{k\ {\rm even}}\binom{p}{k}z^k .
\end{equation}
The probability that the sum of all rectangle products is nonnegative equals the sum of coefficients through degree $\lfloor Lp/2\rfloor$ of $G_p^L$. At $L=24$ this is $0.56637$. Independent ideal confirmation chains give $0.60184$, a gap of $3.55\pm0.34$ pp. No change to the later logits affects this event.

As a control, draw each seed ring jointly with log weight $\lambda\sum_j x_jx_{j+1}(a_ja_{j+1}+b_jb_{j+1})$, where $x$ is the new line and $a,b$ the adjacent inherited lines at the corresponding sites. Fitting one coefficient and summing over at most 64 states gives a gap of $-0.19\pm0.49$ pp. A separate rectangle detector still finds $7.68$ pp. The obstruction applies to the fixed order above. Random origins, conditional seeds, or subsequent sweeps that change them need separate tests.

\subsection{An obstruction from an incorrect symmetry}
Let $T$ flip the signs on one checkerboard sublattice. It is a product of odd-row and odd-column flips. For an even torus each nearest-neighbor product changes sign. Take any fixed weights $a_{ij}$ and define
\begin{equation}
 h(s)=\mathrm{sgn}\!\left(\sum_{\langle i,j\rangle}
                         a_{ij}s_i s_j\right),\qquad \mathrm{sgn}(0)=0.
\end{equation}
If $Q$ is $T$ invariant, $\langle h\rangle_Q=0$. Equation~\eqref{extended:eq:witness} gives a lower bound for every generator with this symmetry, including the coupled rings. The bound uses only the target expectation. It is independent of network depth and optimizer.

For the first device cohort we fixed $a_{ij}$ to training means of the corresponding bonds and evaluated the score on independent confirmation chains. Estimated mean lower bounds for 5\% disorder are $0.239$, $0.400$ and $0.473$ at $L=8,16,24$, respectively. The last estimate has a pointwise 95\% half-width of $0.0016$. The ideal control is consistent with zero at $L=24$. These are estimates for the chosen simulation ensemble. Disorder averaging before conditioning on a device could conceal this discrepancy.

\section{Recovering device-specific correlations}
\subsection{An isolated-cell calculation predicts the response}
For fixed signs $s_c$ on one face, let $W_c=\exp(-U_c)$ and average uniformly over the $6^4$ compatible phase assignments. A common shift by $\pi$ reverses the four signs and leaves the action unchanged. The exact isolated sign weight therefore has the expansion
\begin{equation}
 \log\langle W_c\rangle_{s_c}=C_c+
 \sum_{i<j} J_{c,ij}s_i s_j+K_c p_c .
 \label{extended:eq:cell}
\end{equation}
Each nonconstant coefficient is the uniform average of the left side times the corresponding sign product over sixteen sectors. For the ideal program all $J$ vanish and $K_0=-0.225827$.

For a new sign $i$ on an incomplete face, let $j$ be known and let $k,l$ denote the opposite pair of sites. When at least one of $k,l$ is unknown, the ideal conditional expectation of $s_ks_l$ given $s_i,s_j$ and any known partner is $\tanh(K_0)s_is_j$. Differentiating the marginal log weight of the face gives the first-order increment of the half log odds for $i$,
\begin{equation}
 \delta f_i=\sum_{j\ {\rm known}}
       [J_{c,ij}+\tanh(K_0)J_{c,kl}]s_j .
 \label{extended:eq:response}
\end{equation}
Terms independent of $i$ cancel. When the three other corners are known, the increment is $\sum_{j\ne i}J_{c,ij}s_j+(K_c-K_0)\prod_{j\ne i}s_j$. Summing such terms over incident faces is an approximation to the full conditional response.

We fit a shared neural hierarchy on eight size-16 devices and freeze it. We then fit nine scalar responses in the final refinement, including the previously uniform seeds. We distinguish direct and opposite terms, axial and diagonal links, and incomplete and complete faces, with one additional coefficient on $K_c-K_0$. The fitted incomplete-face opposite coefficients are $-0.207$ and $-0.215$, close to $\tanh(K_0)=-0.222$. These coefficients are fit after the response basis has been specified.

The device map accounts for most of the likelihood gain on eight new $24\times24$ devices. The direct model scores $27.679$ millinats per site above uniform. Omitting the map gives $22.937$ and cycling it to the next device gives $17.960$. The analytic response on the same neural backbone reaches $27.673$. Fitting reduces the position-specific pair gap from $74.19$ to $16.51$ pp but raises the rectangle gap from $8.04$ to $12.22$ pp. The likelihood and rectangle tests thus rank these models differently.

\begin{figure}[t]
\centering
\includegraphics[width=.93\textwidth]{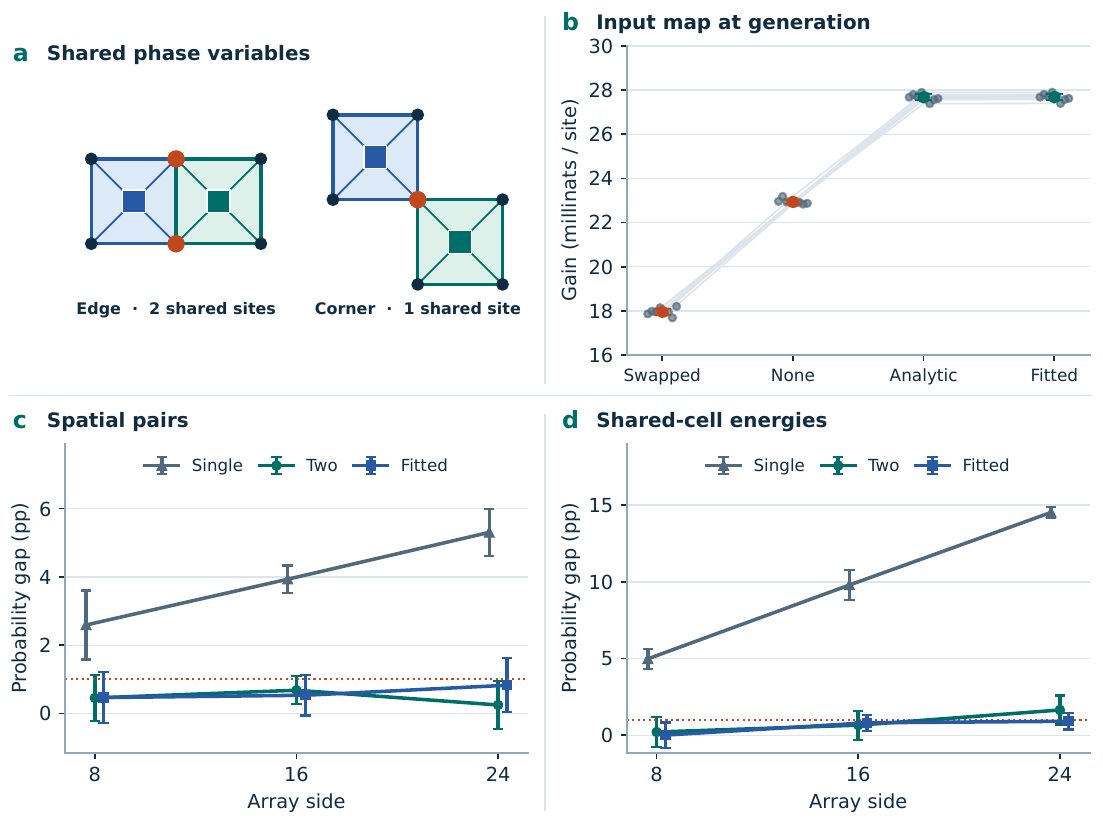}
\caption{\label{extended:fig:contacts}Device information and shared angles. (a) Orange vertices are integrated once in the joint calculation. (b) Direct generation with the next device's map, no map, the analytic response and the learned response on eight new $24\times24$ devices. Lines connect results for the same device. (c,d) Independent cohort after four local sweeps. Single uses fitted isolated-cell responses. Two uses the unscaled edge and corner corrections. Fitted re-estimates all seven coefficients. Curves show spatial pair and connected energy tests. Positions are offset for clarity. Intervals are pointwise 95\% across devices.}
\end{figure}

\subsection{Integrating neighboring cells}
A single phase belongs to several cells. For two touching cells $c,d$, define a joint conditional average over the union of their sites, counting each compatible angular assignment once. Their connected log weight is
\begin{align}
 B_{cd}(s)&=\log\langle W_c W_d\rangle_s\nonumber\\
 &\quad-\log\langle W_c\rangle_s-\log\langle W_d\rangle_s .
 \label{extended:eq:connected}
\end{align}
It vanishes for disjoint cells. We first average over private angles, then multiply the two functions of the shared angles and average over their 36 edge or 6 corner assignments. This is an inclusion--exclusion expansion of a log weight, related to cluster approaches~\cite{cvm}. It is exact for a pair. Stopping at two cells omits larger connected groups and retains all powers of the local errors.

Let $\Delta$ subtract the ideal action-map result at the same signs. With $\Phi_0$ a learned ideal log potential, set
\begin{align}
 \Phi_g(s)&=\Phi_0(s)+\sum_c\Delta\log\langle W_c\rangle_s
                 +\sum_{c\sim d}\Delta B_{cd}(s).
 \label{extended:eq:refine}
\end{align}
Each unordered touching pair is counted once. The subtractions avoid counting the ideal interactions twice. The two partial sums of $\Delta B$ over edges and corners form our contact-energy test. This is a diagnostic of dimensionless effective weights.

We apply four random-order single-site heat-bath sweeps for $\Phi_g$ to the direct neural samples. The law after four sweeps need not equal the stationary law proportional to $e^{\Phi_g}$. Only the direct normalized generators receive joint log scores. For the local model we can nevertheless score the conditional probability of a sign given the others~\cite{besag}.

With all other terms fixed, adding corners to the edge correction reduces conditional loss by $48\pm10$ millionths of a nat per site on new $24\times24$ devices. Adding edges to corners saves $203\pm8$. The position-specific pair gap falls from $5.31$ pp with the earlier fitted single-cell response to $0.25$ pp with the unscaled two-cell potential. The corresponding contact-energy gaps are $14.52$ and $1.64$ pp (Fig.~\ref{extended:fig:contacts}). Jointly refitting the isolated and two contact responses yields edge and corner multipliers of $0.836$ and $0.943$.

In a separate replication on eight further devices, the pair gap decreases from $6.07$ to $0.14$ pp, a paired improvement of $5.94\pm0.61$ pp. The rectangle gap remains $3.36\pm0.62$ pp, compared with $3.38\pm0.66$ on independent ideal controls. At twelve sweeps the disordered gap is $3.25\pm0.59$ pp. The common residual motivates changing the ideal reference while freezing the device response.

\section{Interactions learned from the reference array}
\subsection{Range and sample size}
Let $p_{i,j}$ be the elementary plaquette signs. Multiplying the plaquettes in an $h\times w$ rectangle leaves just its four corner signs. Interior signs occur four times and other boundary signs twice. Let $R_{hw}$ sum this product over translations and distinct transposed orientations. A potential defined on $3\times3$ plaquette patches can include $R_{13}$ directly. It cannot include a direct $R_{14}$ term, although it can induce a nonzero expectation through shorter interactions.

The original ideal reference sums the same scalar neural function over translated $3\times3$ plaquette patches. It uses ten hidden units, square symmetry averaging and a linear skip on smaller patches. This defines a correlator product on overlapping local regions~\cite{cps}. Its square-root weight admits a projected entangled-pair representation by copying shared indices. We evaluate local ratios, avoiding a global contraction for the updates.

We add $\sum_{h,w}\theta_{hw}R_{hw}$ to the original reference. The short refit uses $(1,1),(1,2),(1,3),(2,2)$. The extended refit adds $(1,4)$. Both fit all added coefficients by maximizing the sum of site conditional log probabilities on the same 65\,536 ideal size-16 fields. Coefficients are shared between transposed shapes. The extended coefficients in the order above, multiplied by $10^3$, are $-0.84,-1.62,-2.42,+1.48,+0.74$. The largest correction acts within the original support.

\begin{figure}[t]
\centering
\includegraphics[width=.94\textwidth,height=.78\textheight,keepaspectratio]{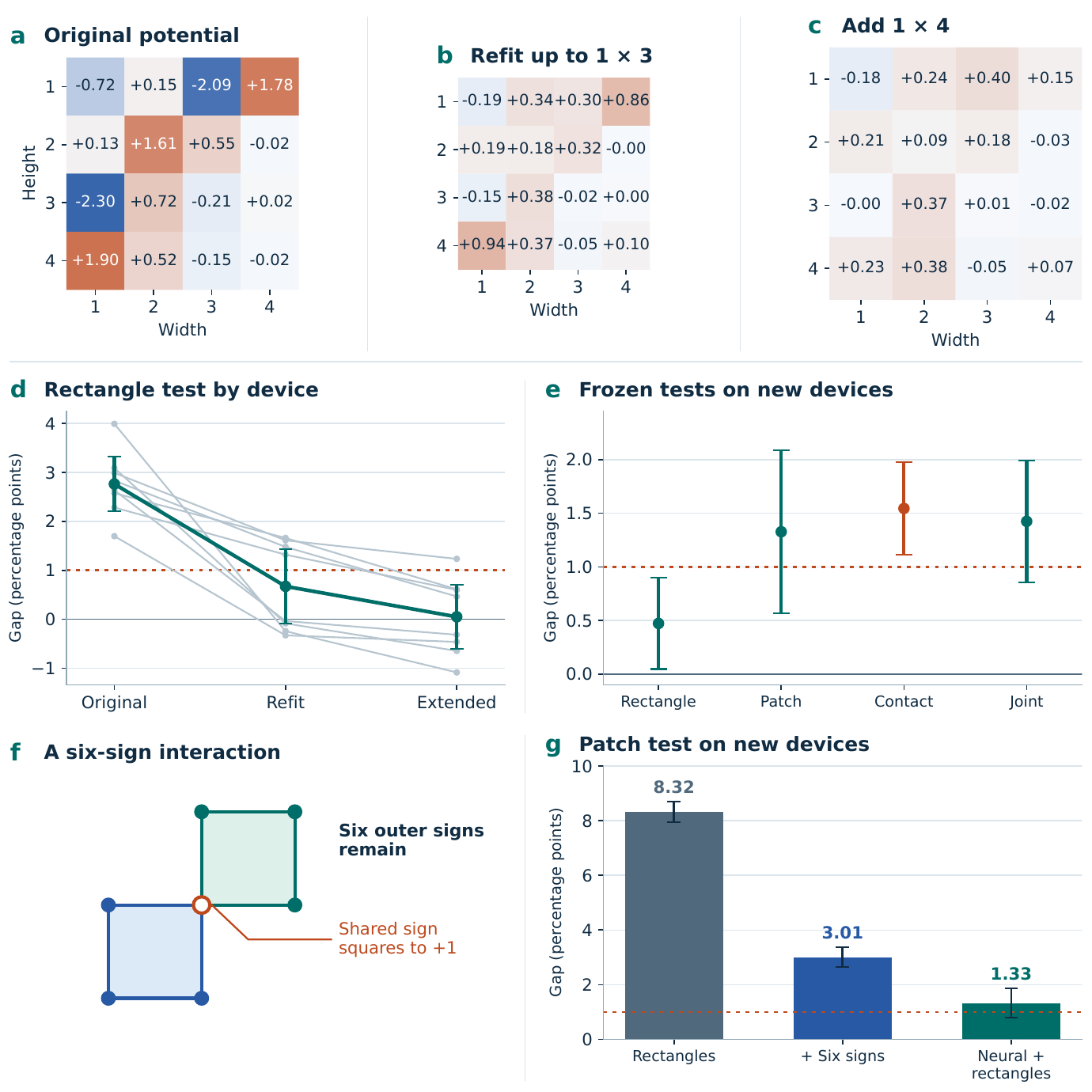}
\caption{\label{extended:fig:reference}Separating range from the information in the reference potential. (a--c) Target minus generated mean corner products times $10^3$ at 5\% disorder. (d) Rectangle event gaps on eight $24\times24$ devices and their mean. (e) Frozen tests on eight additional devices with simultaneous intervals for the extended model. (f) Diagonal plaquettes share a site, leaving six different signs in their product. (g) Patch test for a rectangle-only potential, its six-sign extension, and the extended neural reference. The sign generator and device corrections are common to all three. Intervals in (d) and (g) are pointwise 95\%.}
\end{figure}

On eight previously unused disordered $24\times24$ devices the rectangle gap falls from $2.76\pm0.56$ to $0.67\pm0.76$ pp for the short refit and $0.05\pm0.66$ pp for the extension. The paired reduction from the extra term is $0.62\pm0.28$ pp. The original ideal model used an 8192-field budget. Its comparison with either refit includes additional calibration data. Only the two refits isolate the incremental benefit of the last term.

\subsection{Independent device tests with frozen classifiers}
A classifier fitted separately to each device can miss a systematic discrepancy when the feature space is large. We pooled the first eight size-24 devices to train linear tests, froze the thresholds and directions and evaluated them on all samples from eight additional devices. The patch features are the frequencies of all 512 configurations of a $3\times3$ plaquette patch. The combined test joins these frequencies with sixteen rectangle averages and two contact energies. Each generator has its own trained tests.

\begin{table}[t]
\caption{\label{extended:tab:transfer}Frozen event gaps (pp) on the final eight $24\times24$ devices. The last column gives simultaneous 95\% intervals for the extended model over the four rows.}
\centering
\begin{tabular}{lrrrr}
\hline\hline
Test&Original&Short&Extended&Interval\\\hline
Rectangle&3.72&0.77&0.47&$[0.05,0.90]$\\
Patch&3.56&1.21&1.33&$[0.57,2.09]$\\
Contact&1.33&1.44&1.54&$[1.11,1.98]$\\
Combined&4.05&1.69&1.42&$[0.85,2.00]$\\
\hline\hline
\end{tabular}
\end{table}

On the transfer devices the extended model reduces the rectangle gap by a further $0.30\pm0.40$ pp relative to the short model (Table~\ref{extended:tab:transfer}). The contact-energy gap is $1.545$ pp. Its lower endpoint, adjusted for the four frozen tests, exceeds one point. Assuming accurate equilibrium simulation, the contact event therefore gives evidence against a mean joint distance below $0.01$ in this device ensemble. It identifies a discrepancy in the weighting of shared-cell energies while leaving its origin open.

\subsection{A six-sign interaction exposed by the network}
The five rectangle terms capture only part of the ideal neural potential. We refit their coefficients from scratch while retaining the neural initialization and disorder terms. The frozen rectangle gap is $1.64$ pp, yet the patch gap reaches $8.32$ pp. We use the fitted potential to identify which additional interaction the patch test detects.

For a patch $p\in\{-1,1\}^9$ the scalar output $f_\mathrm{loc}$ has a unique Walsh expansion with coefficients
\begin{equation}
 \widehat f_A=2^{-9}\sum_p f_\mathrm{loc}(p)\prod_{j\in A}p_j .
\end{equation}
After we combine translated copies on the periodic array, the largest coefficient outside the rectangle terms is $+0.00634$ per orientation. It couples diagonally touching plaquettes. Their common corner cancels, leaving six signs [Fig.~\ref{extended:fig:reference}(f)]. This effective interaction describes the fitted sign distribution and carries no implication of six-terminal electronic transport.

In an exploratory comparison we add this one interaction to the rectangle-only potential and refit all six coefficients. The new term has coefficient $+0.00580$. The patch gap falls to $3.01$ pp, a paired reduction of $5.32\pm0.65$ pp. The extended neural model reaches $1.33$ pp. The six-sign term recovers a substantial part of the local pattern information, with a residual $1.68\pm0.53$ pp between the latter two models. This comparison was selected after inspection of the rectangle-only result.

\section{Predicting vortex activity from signs}
\label{extended:sec:return}
We evaluate the activity table of Sec.~\ref{extended:sec:sign} on angular trajectories, independently of the choice of sign diagnostics used to revise the generator. Replaying the angular seeds recovers all 16 sign banks bit for bit. For the extended model, let $\bar f$ denote the mean prediction over faces and $\bar D$ the observed active fraction. Their mean difference separates exactly as
\begin{align}
 \langle\bar f\rangle_Q-\langle\bar D\rangle_{P_g}
 &=\big(\langle\bar f\rangle_Q-\langle\bar f\rangle_{P_g^s}\big)
 \nonumber\\
 &\quad+\big(\langle\bar f\rangle_{P_g^s}
                    -\langle\bar D\rangle_{P_g}\big).
\end{align}
The first term tests the generator. The second tests transfer of the ideal size-16 calibration to the actual signs.

On the final eight disordered devices, the measured active fraction is $19.163\%$. The readout on target signs gives $19.168\%$ and on generated signs $19.170\%$. The total bias is $+0.0067\pm0.0547$ pp. Antipodal ties occur on $28.23\%$ of faces under the stated discrete convention. On eight ideal controls the observed and generated rates are $19.172\%$ and $19.166\%$, respectively.

Under disorder, the table reduces the Brier score on individual faces from $0.15491$ for the constant training rate to $0.14440$, a relative gain of $6.78\%$. The constant already predicts an overall activity of $19.165\%$, and the generated fields compress the spread between devices [Fig.~\ref{extended:fig:defects}(c)]. The gain comes from conditioning activity on the local signs. Equation~\eqref{extended:eq:reflection} sets a separate limit on predicting its direction in the ideal array.

\section{Accuracy of the full distribution across sizes}
\subsection{Frozen energies learned from samples}
We sum each of the 24 neural log weights fitted to $131{,}072$ six-site configurations over the faces of larger open eight-angle arrays. Without further fitting, the number of runs below $1\%$ TV falls from 24 on $2\times3$ to 13 on $2\times4$ and zero on both $3\times3$ and $2\times5$. The median errors are $0.788\%$, $0.974\%$, $1.149\%$ and $1.138\%$, respectively. The population fit still passes all four tests. Architectural capacity alone therefore cannot explain the loss at nine sites.

\begin{figure}[t]
\centering
\includegraphics[width=.97\textwidth]{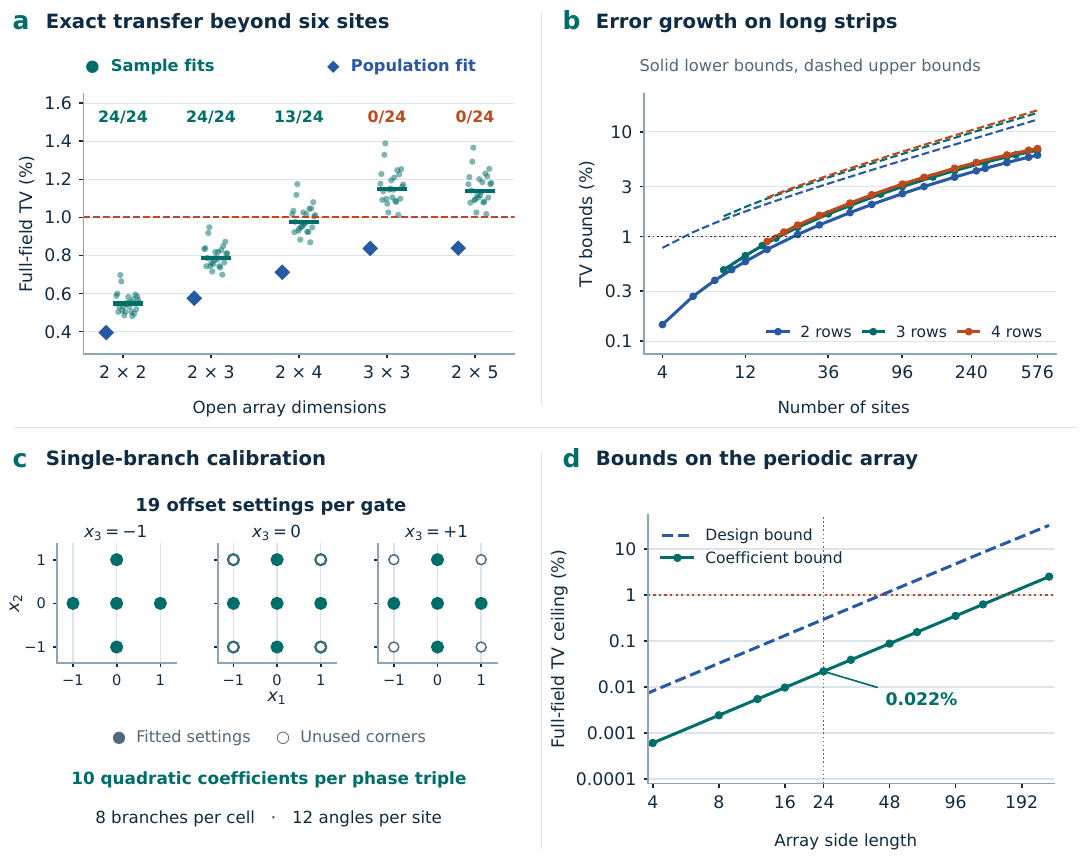}
\caption{\label{extended:fig:scaling}Transfer of two local energy models. (a) Each dot gives exact full-law TV for a frozen sample fit. Labels count successes. Bars mark medians and diamonds the population fit. (b) Median lower and upper bounds across sample fits. Each series ends at 576 sites on an open strip. (c) A separate calibration fits single-branch energies as functions of three normalized phase errors. Each setting supplies a complete twelve-angle table. (d) Uniform upper bounds for the periodic equilibrium law with known device parameters. The design bound uses the spectral remainder and the calibration geometry. The coefficient bound also uses the fitted weights. Neither includes sampling error.}
\end{figure}

For true law $P$, fitted law $Q$, $R=Q/P$, $m_j=E_P[(R-1)^j]$ and $\rho=E_P\sqrt R$, we obtain
\begin{equation}
 \max\left\{1-\rho,\frac{m_2^{3/2}}{2\sqrt{m_4}}\right\}
 \leq {\rm TV}(P,Q)\leq \sqrt{1-\rho^2}.
\end{equation}
The moment term is zero for identical laws. Interpolating the first and fourth absolute moments gives $m_2^3\le (2{\rm TV})^2m_4$. The other bounds follow from $\min(P,Q)\le\sqrt{PQ}$ and applying Cauchy--Schwarz to the sum and difference of square roots.

For unnormalized log weights $G,F$, contract $Z_t=\sum_\theta\exp[(1-t)G+tF]$. Then $E_PR^t=Z_tZ_0^{t-1}/Z_1^t$. Column transfer gives these sums for $t=0,1/2,1,2,3,4$ (Appendix~\ref{extended:app:scale}). On $2\times288$, $3\times192$ and $4\times144$ strips, the smallest lower bounds among the 24 fits are $5.55\%$, $6.17\%$ and $6.41\%$ (Fig.~\ref{extended:fig:scaling}). Even the population fit has a lower bound above $4.7\%$ on each. These lower bounds concern full phases on strips. They do not transfer automatically to square arrays or projected signs.

\subsection{Calibration from microscopic energies}
We calibrate one energy approximation for reuse across the periodic twelve-angle array, assuming known electronic tables, branch gains and offsets. The calibration uses 19 simulated displacement settings per gate. Each supplies $12^3$ energies. Divide the three phase errors by $a=0.001\sqrt3$ rad to obtain $x$. For each relative clock triple, fit the ten monomials through degree two in $x$ by least squares. Nominal $\pi$ offsets permute the clock indices. Known gains multiply each branch energy. The same $2\times10\times12^3$ coefficients apply to every device and size.

For the specified bounded disorder a uniform estimate gives a TV ceiling of $0.296\%$ on the $24\times24$ lattice. Using the fitted coefficients tightens the numerical ceiling to $0.022\%$ (Appendix~\ref{extended:app:scale}). Either upper bound passes to the sign marginal by deterministic projection. The polynomial surrogate has privileged access to microscopic energies. This calculation controls the normalized distribution. We next examine finite runs using this calibration.

\section{Sampling the calibrated phase field}
We test whether local phase updates remove the contact discrepancy in Table~\ref{extended:tab:transfer}. After the extended generator's four sign sweeps, we draw one of the six compatible angles independently and uniformly at each site. The control draws uniformly from all twelve angles. Each subsequent phase sweep visits parity classes in order $(0,0),(0,1),(1,0),(1,1)$. At each site the twelve weights are exponentials of minus the sum of incident calibrated actions. These conditional updates preserve the calibrated Gibbs law.

\begin{figure}[t]
\centering
\includegraphics[width=.97\textwidth]{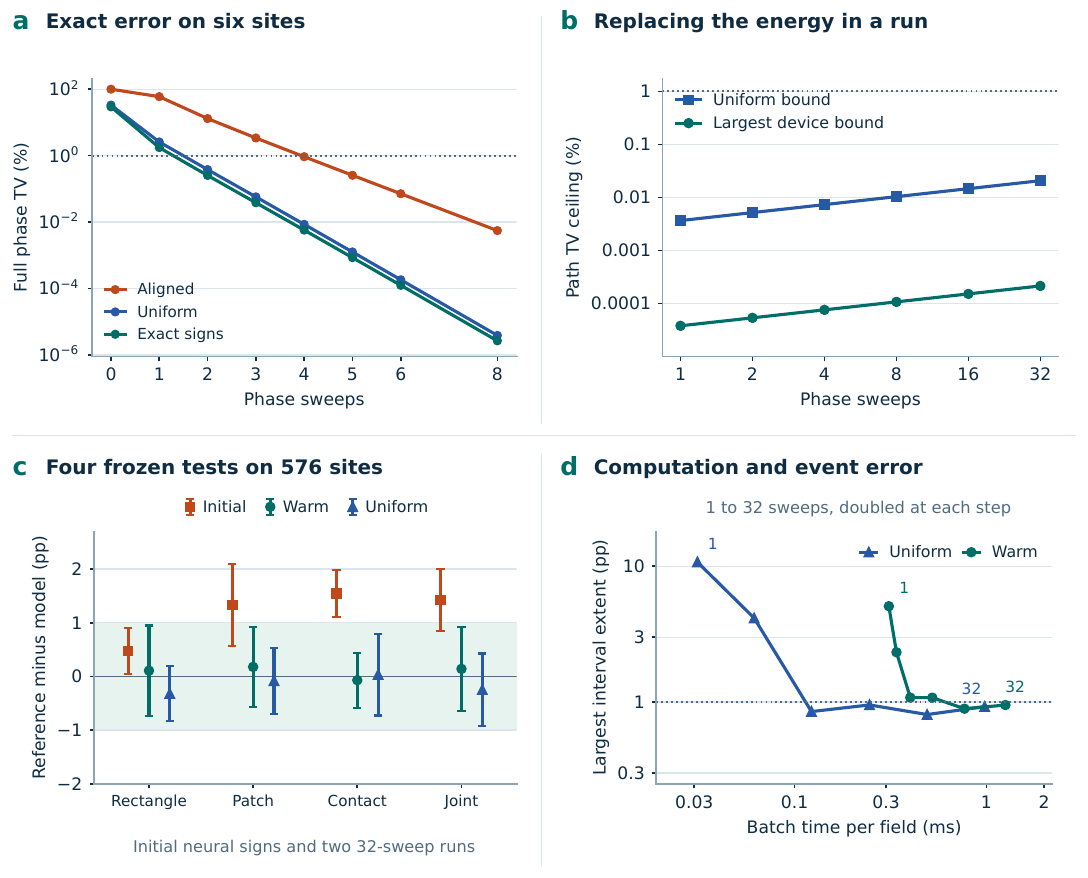}
\caption{\label{extended:fig:sampling}Sampling a calibrated junction array. (a) Full phase error on an open two-cell array by exact propagation. Exact signs are lifted uniformly within each half-circle. (b) Bounds on the change of the trajectory law from substituting the calibrated energy on 576 sites. The tighter curve uses the largest bound among eight simulated devices. (c) Reference minus generated event probabilities in percentage points (pp). Intervals use a 95\% family level within each group of four tests. Shading marks the one-point tolerance. Warm and uniform runs use 32 sweeps. (d) Largest absolute interval endpoint against median batch time per field. Labels give sweep counts. Dotted lines mark one percent or one point, as appropriate.}
\end{figure}

\subsection{Exact propagation on a six-site patch}
On an open $2\times3$ patch using the first two horizontal cells of device 40, we propagate all $12^6$ probabilities. We replace each site conditional by its calibrated value while preserving the marginal on all other sites. Relative to the directly normalized electronic law [Fig.~\ref{extended:fig:sampling}(a)], uniform initialization gives TV of $33.34\%$, $2.58\%$ and $0.379\%$ at zero, one and two sweeps. From all angles zero, TV first falls below one percent at sweep four ($0.926\%$). Even exact signs lifted within their half-circles begin at $29.38\%$ phase TV. One sweep reduces this to $1.74\%$ while introducing $0.708\%$ sign TV. Improving the phase law can temporarily degrade a marginal.

On the larger array we isolate calibration error over an entire run. Let $K$ and $\widehat K$ be direct and calibrated sweeps with identical schedules. Let $D_i$ sum the ranges of dimensionless energy residuals over faces incident on site $i$. Given a common history, the calibrated conditional is the direct conditional $p$ tilted by $e^{-r}$, with $\max r-\min r\le D_i$. Thus
\begin{equation}
 \KL(p\Vert\widehat p)=\avg{r}_p+\log\avg{e^{-r}}_p\le D_i^2/8 .
\end{equation}
Indeed the second derivative of $\log\avg{e^{-tr}}_p$ is a tilted variance bounded by $D_i^2/4$. Integrating twice from zero to one gives the inequality. For a common initial law $\mu$, the chain rule over all draws and Pinsker's inequality give
\begin{align}
 \mathrm{TV}(\mu K^s,\mu\widehat K^s)
 &\le \mathrm{TV}(\text{direct path},\text{calibrated path})\nonumber\\
 &\le \tfrac14\sqrt{s\sum_i D_i^2}\le 2b\sqrt{Ns}.
\end{align}
Here $N$ counts sites and each face residual is bounded by $b$ up to a constant, so $D_i\le 8b$. At $N=576$ and $s=32$, the numerical estimate $b=7.619\times10^{-7}$ from Appendix~\ref{extended:app:scale} gives $0.0207\%$. Actual ranges on the eight devices give at most $0.000214\%$ [Fig.~\ref{extended:fig:sampling}(b)]. In a separate check with common random numbers and uniform starts, one of $8\times2048$ paired final fields differed. A particular coupling can disagree more frequently than the TV distance. The equilibrium error also depends on $\mathrm{TV}(\mu K^s,P)$ for the direct Gibbs target $P$.

\subsection{A test at fixed sweep count}
We reuse the eight simulated devices and reference samples of Table~\ref{extended:tab:transfer}. We freeze the four extended-model events and generate 16\,384 fields per device per initialization. The primary endpoint specified before these runs is the neural initialization after 32 phase sweeps. For each event we take the mean reference minus generated probability across devices and add and subtract $t_{7,1-0.025/4}$ times its device standard error. All four intervals must lie inside $[-1,1]$ pp. These nominal Bonferroni intervals for device means inherit any systematic error of the reference chains.

The gaps in pp are $0.107$ (rectangle), $0.177$ (patch), $-0.071$ (contact) and $0.140$ (combined). The largest absolute endpoint is $0.949$ pp, down from $2.090$ pp initially [Fig.~\ref{extended:fig:sampling}(c)]. The contact interval moves from $[1.113,1.977]$ to $[-0.582,0.440]$ pp.

Uniform initialization also passes at sweep 32 ($0.924$ pp). With three device workers, median batch times are $1.256$ ms per field from neural initialization and $0.979$ ms from uniform angles, including initialization and random draws and excluding energy setup and scoring. Uniform initialization already gives $0.849$ pp at four sweeps [Fig.~\ref{extended:fig:sampling}(d)]. This earlier crossing is descriptive because the intervals lack adjustment across sweep counts. The uniform start is faster in this test. The four events leave full-field convergence on 576 sites unresolved.

\section{Scale checks and generator controls}\label{sm:scale}

As a sensitivity check we repeated the six size--temperature combinations in main Fig.~4(c) using eight new chains at each setting. We discarded 9216 passes, retained 1024 draws per chain at spacing 16 and evaluated the order from the histogram of the 17 directions. In order of increasing temperature, these runs give $(84.7\pm0.2)\%$, $(44.6\pm0.3)\%$ and $(25.0\pm0.4)\%$. The bars in main Fig.~4 use only the original ensembles. Both calculations use the same update rules and share any systematic bias in those rules.

Figure~\ref{extended:fig:benchstarts} records the starts and budgets behind main Fig.~5. The aligned and random initial states give useful limits on the amount of order a local sweep must remove or create. All four initializations are scored using the same four observables. The distribution in panel (d) gives a separate test of how often a sample falls below the cutoff.

\begin{figure}[t]
\centering
\includegraphics[width=.98\textwidth,height=.765\textheight,keepaspectratio]{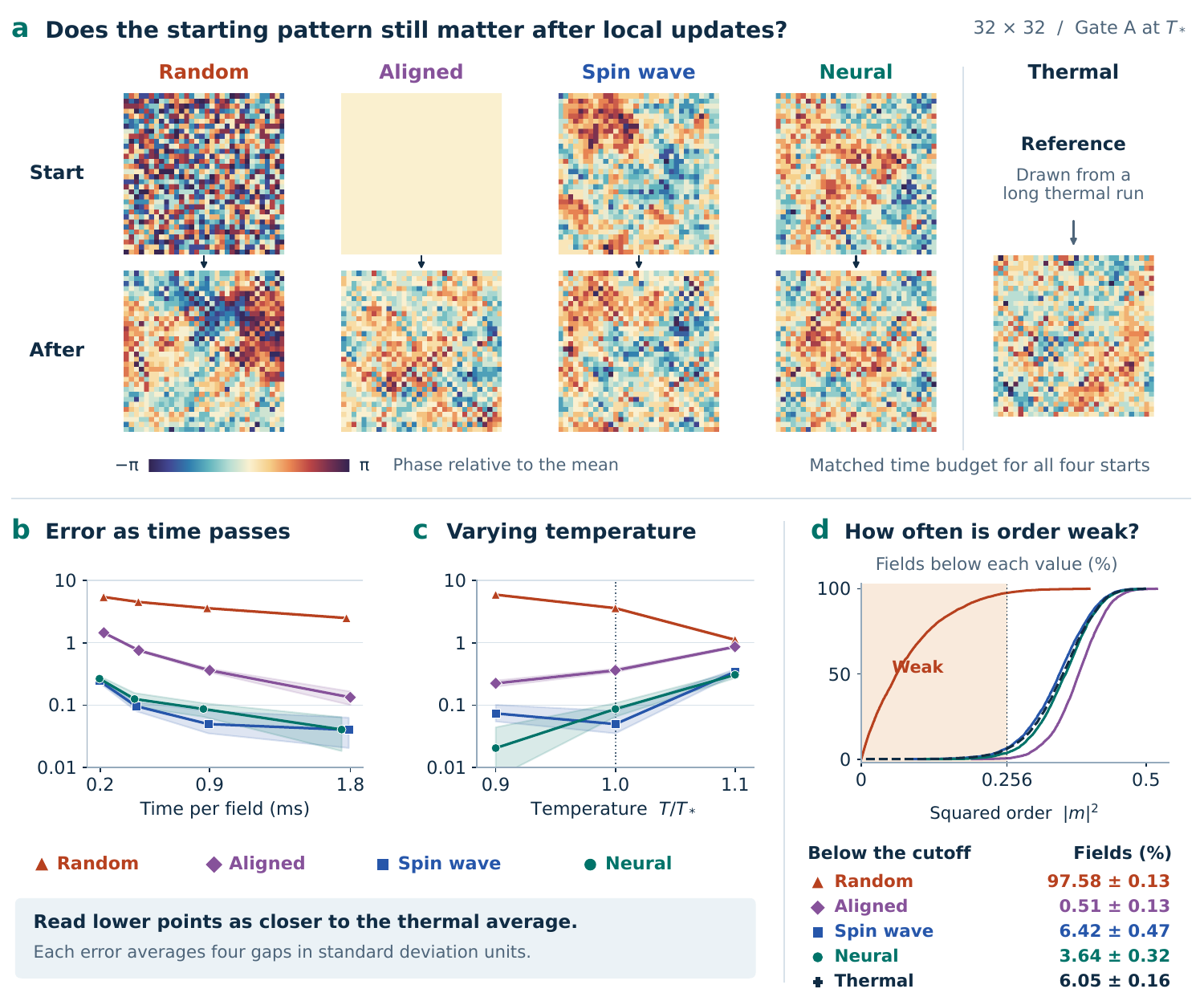}
\caption{\label{extended:fig:benchstarts}Comparing starting fields at gate A. (a) The first field of each initial batch, before and after the budget equivalent to sixteen local sweeps, alongside a thermal draw at $T_*$. The aligned start has one color because every phase is equal. (b) Mean standardized bias against measured time per draw at $T_*$. (c) Temperature dependence at the same budget. Bands give pointwise 95\% intervals. (d) Cumulative distribution of squared order at $T_*$ with the weak-order event shaded. The table reports its frequency and one standard error across batches or chains. The thermal curve is dashed.}
\end{figure}

The scale mixture fits the empirical cumulative distribution of $|m|^2$ before sweeps at side 16. We minimize a sum of squared differences on 1001 evenly spaced points in $[0,1]$ using 8192 draws per scale, nonnegative weights summing to one and unit second moment. The candidate scales are $0.5,0.75,1,1.25,1.5,2,3$. The best single grid scale is one.

Figure~\ref{extended:fig:benchcontrols} separates two interventions. The top row tests changes in long wavelengths using the reference bank of main Fig.~6. The bottom row tests fixed vortex and wave insertion rates on fresh samples at both gates before the independent interpolation in main Fig.~7. The two rows distinguish improvement in the weak-order rate from improvement in the joint probability.

\begin{figure}[t]
\centering
\includegraphics[width=.98\textwidth,height=.765\textheight,keepaspectratio]{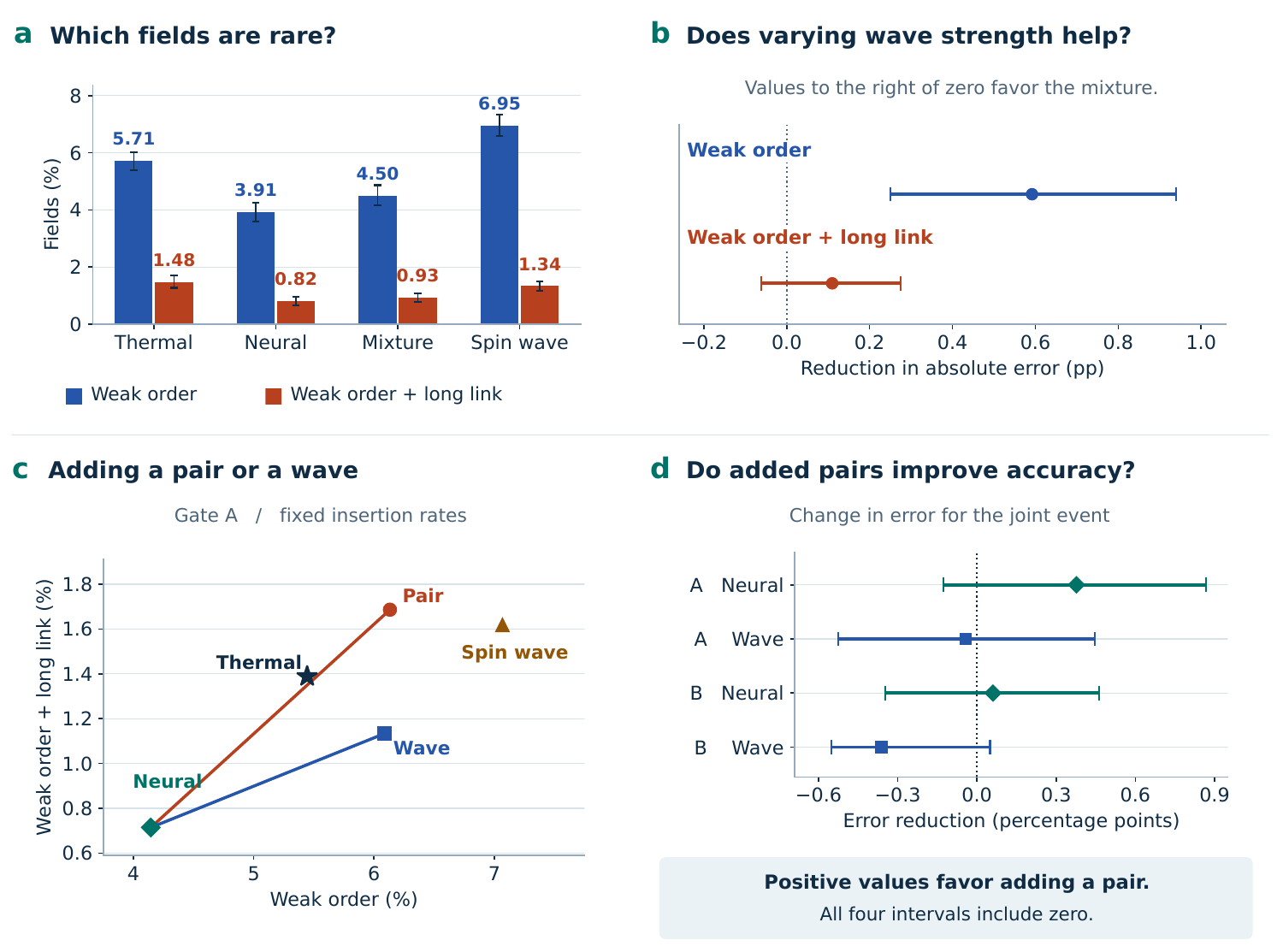}
\caption{\label{extended:fig:benchcontrols}Generator controls on $32\times32$ arrays. (a) Rates at gate A after fifteen sweeps with pointwise 95\% intervals. The mixture varies the amplitude of long waves. (b) Absolute error reduction relative to the unmodified neural start. (c) Gate A probabilities for the two fixed-rate insertions. Lines connect them to the neural start. (d) Error reduction on the joint event for the pair recipe relative to each labeled control. Intervals in (b,d) are simultaneous within the respective test families. Units are percentage points (pp).}
\end{figure}

\section{Constraints on the generated sign law}\label{sm:signscope}
A constraint can improve classification and impair generation for the same reason. It removes possible changes in the field law. Equal winding probabilities restrict the likelihood directions in the designed classification family and reduce the number of labels needed. Line-flip symmetry holds exactly for the ideal sign array. Imposing it on a disordered device excludes correlations measured in that device. A generator supplied with the device map can recover those correlations.

The fitted generator also reveals which physical calculations carry the useful information. An isolated cell predicts most of the direct likelihood gain from the device map. Integrating out the phase shared by neighboring cells improves the pair statistics without an additional fitted coefficient. The learned potential then identifies a six-sign interaction that recovers much of the missing patch signal. The remaining contact discrepancy motivates a test of connected groups of three or more cells alongside checks of the reference potential, sampling duration and calibration.

Equation~\eqref{extended:eq:sep} constrains interactions among observed phases. The electronic calculation supplies several four-phase harmonics in a common normal region. Hidden pairwise links in the auxiliary circuit can generate similar observations. Distinguishing these implementations requires internal controls or an independent cost comparison. Exact normalization also gives the small strip a resource unavailable in our large-array training.

The compact decoder, tensor contraction and sign readout together connect the field distribution to measurements on a junction array. The learning and sampling take place in software. Device tests require calibrated energies and offsets, phase readout and independent equilibration checks. The finite-volume results constrain the observable signatures of the model. A shift of the Berezinskii--Kosterlitz--Thouless transition~\cite{kt,arrays,networks,ueda} requires a separate scaling analysis. Appendix~\ref{supplement:app:levels} reports the finite-cylinder spectra and their sensitivity to truncation.

\section{Inferring a change in the phase distribution}\label{sm:joint}
Consider two sources of phase configurations with identical probabilities of a vortex-free field and identical horizontal winding probabilities conditional on that field being vortex-free. The phase difference across any one side or diagonal also has the same distribution under both sources. A detector that records a single bond therefore has no information about which source produced the configuration.

Two bonds on the same face can distinguish the sources through their joint distribution. The marginal equalities also restrict the possible changes in the action. The winding constraint narrows the set further. We use these restrictions to identify local correlations that distinguish the sources without supplying a winding label to the classifier.

In neural network field theory (NNFT), a network and a probability measure on its parameters define a field law~\cite{halverson,neurons,actions}. Ferko and collaborators introduced discrete topological labels and treated the Berezinskii--Kosterlitz--Thouless (BKT) physics of compact bosons~\cite{ferko,compact}. Our representation retains vortex charges and global periods explicitly. This lets us calculate which changes of the parameter distribution leave a specified topological measurement invariant.

In multiterminal Josephson junctions (MTJJs), several superconducting phases couple through a common electronic region. Experiments resolve a multiterminal Josephson response and electrostatic control of conduction paths~\cite{mt,graziano}. The electronic spectrum makes the accuracy of a pair approximation sensitive to gate setting~\cite{transport}. We fit a local energy to calculated junction data, perturb selected Fourier weights and measure winding. The resulting distributions supply labeled fields for classification. We separately compare the original microscopic gates to determine which effects arise without imposing the designed changes.

The small training torus permits an independent calculation of the response to every allowed perturbation. Tensor contraction gives the local scores available to the classifier, and the microscopic action supplies the optimal likelihood ranking. We test these scores on larger arrays, change the angular grid, introduce readout noise and deliberately break the winding constraint. The last test identifies the signal lost when the learner assumes an equality that the data violate.

\begin{figure}[t]
\centering
\includegraphics[width=.97\textwidth]{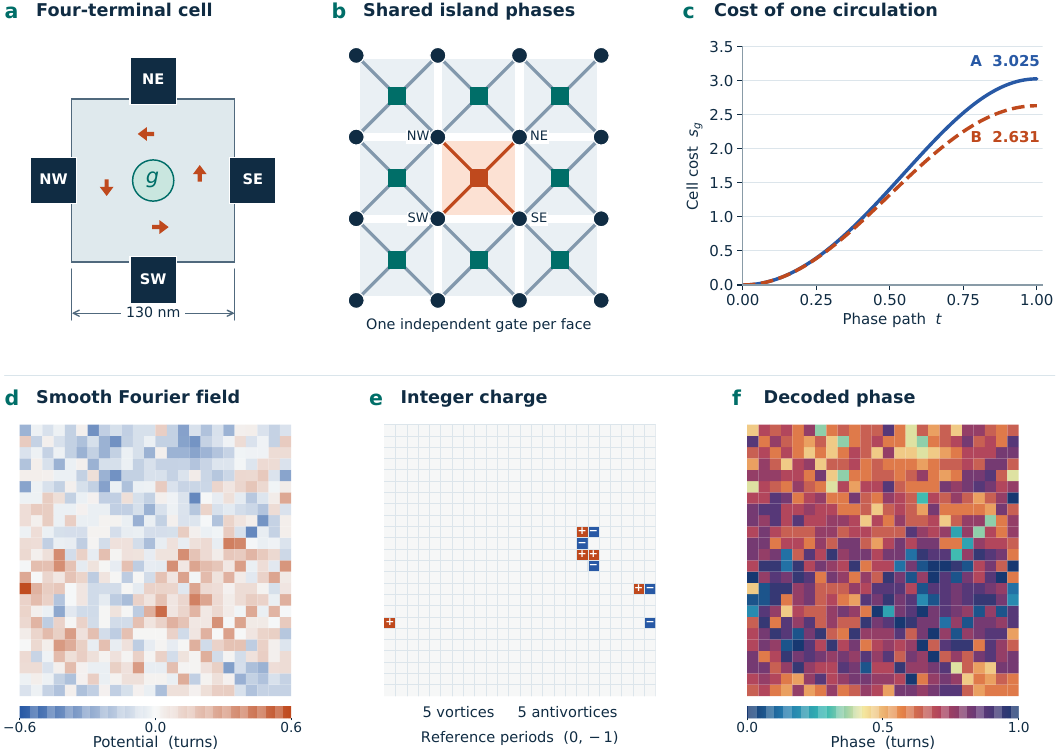}
\caption{\label{supplement:fig:field}From one normal region to a compact field. (a) Junction schematic. Labels refer to the corners of the array cell. Arrows give terminal phases at the end of the circulation path. (b) Adjacent junctions share island phases (circles). The highlighted junction is the one in (a). (c) Electronic energy cost along $\vd\phi=(0,2,1,-1)\pi t/2$. The gates agree through quadratic order and separate at finite twist. (d)--(f) Smooth potential, plaquette charges and reconstructed phase for the same stored $24\times24$ example at A, $q=17$ and $k_BT=1.0125\,\ue$. The charge panel uses the lower left site to index each face. This example illustrates the network coordinates.}
\end{figure}

\subsection{Relation to earlier work}

\emph{Fields and network parameters.}
Finite neural representations raise questions of support, independence and which field-theory properties survive at finite width~\cite{width}. Jejjala and Robinson sample a periodic lattice $\phi^4$ theory using random weights for fixed spatial patterns~\cite{phi}. Duboeuf and Ruehle instead use Schwinger--Dyson identities to constrain parameter ensembles without requiring an invertible representation~\cite{schwinger}. Our finite construction uses an explicit inverse. It allows us to compute the same probability in two ways, either as a sum over allowed network parameters or as a trace over physical rows. The inference task then probes which parts of that measure are visible after discarding most of a configuration.

\emph{Spatial winding and electronic spectra.}
In Eq.~\eqref{eq:loopdegree} a fixed spatial path in a single configuration maps into the phase circle. In the electronic problem of Ref.~\cite{riwar}, independent terminal phases parametrize a family of Andreev spectra of one junction. A Weyl point of that family and a vortex in an array involve different domains and observables. Quartet transport in biased junctions and spectroscopic probes of coherent multipair processes concern electronic correlations~\cite{cohen,quartet}. Quantized multiterminal circuits address the dynamics of superconducting degrees of freedom~\cite{circuit,odd}, and trapped fermions can frustrate a network~\cite{frustrate}. A four-site harmonic in the effective action alone establishes neither a band invariant nor a microscopic transport mechanism.

\emph{What is learned.}
Classifying many-body configurations can reveal order~\cite{melko}. Work on the XY model has examined how spin and vortex representations affect detection of a BKT transition~\cite{beach,learnxy}. Correlator networks expose contributions from different orders of correlations~\cite{correlator}, and generative classifiers can exploit known configuration laws~\cite{generative}. We hold temperature fixed and deliberately remove the information in two sector statistics. The labels specify competing actions, which connects the task to inverse statistical mechanics and likelihood-ratio estimation~\cite{inverse,ratio,sbi}. Both the energy fit and the classifier are trained in software. An in situ learning protocol would additionally need a physical weight-update rule, as in equilibrium propagation or supervised learning in physical networks~\cite{eqprop,machine}.

\emph{Finite arrays and criticality.}
Vortex unbinding in two dimensions~\cite{kt} motivates the study of superconducting arrays~\cite{arrays,networks}. Tensor renormalization has been applied to the XY model and generalizations with competing harmonics or frustration~\cite{yu,general,ffxy}. Resolving a BKT point requires close attention to scaling corrections, for example through level spectroscopy~\cite{ueda}. Discretizing a compact angle introduces an additional scale~\cite{clock}. Here the small tori determine exact finite-volume probabilities. On wider cylinders we use an independent spectral diagnostic with an explicit truncation check. Distinguishing the underlying laws and locating a thermodynamic transition require different evidence.

\section{The junction model and the neural field}\label{sm:cell}
\subsection{Two gates at matched harmonic response}
Each cell $c$ of a periodic square lattice takes four phases $\vd\phi_c$ in the order southwest, northeast, southeast, northwest [Figs.~\ref{supplement:fig:field}(a) and \ref{supplement:fig:field}(b)]. With thermal energy $u=k_BT$, the electronic free energy $\mathcal F$ defines a dimensionless local action
\begin{align}
 s_g(\vd\phi;u)&=\frac{\mathcal F_g(\vd\phi;u)-\mathcal F_g(\vd 0;u)}{u},\\
 P_{\vd g}(\vd\theta)&=Z_{\vd g}^{-1}
 \exp\!\left[-\sum_c s_{g_c}(\vd\phi_c;u)\right].
 \label{supplement:eq:physical}
\end{align}
The field takes values $\theta_r=2\pi n_r/q$ with $n_r\in\{0,\ldots,q-1\}$. The shared phases mediate all intercell coupling. We neglect charging dynamics, magnetic screening, gate cross talk, and electronic paths traversing distinct normal regions.

The electronic input uses a finite-temperature Green function calculation of the type discussed in Ref.~\cite{transport}. A clean square normal region of side $130$ nm has four $40$ nm contacts on a $5$ nm mesh. The barrier, chemical potential, and lead gap are $200$, $20$, and $0.18$ meV, respectively. The gate variable $g$ is an onsite energy shift in the normal region. A voltage conversion would require a device-specific lever arm.

At $u_0=1.225\,\ue$, we use two settings $g_A=-6.499024631$ meV and $g_B=2.934197606$ meV. They were selected to match the aligned-phase Hessian of $s_g$. Gauge symmetry eliminates one direction. The square leaves a degenerate pair of smooth twists and a single alternating mode. Their respective unit vectors can be chosen as $(-1,1,1,-1)/2$, its rotation, and $(1,1,-1,-1)/2$. The corresponding distinct curvatures are $1.2985144$ and $0.1101127$ at both settings. The numerical values agree within $2\times10^{-7}$ in relative terms. These are bare cell curvatures. Thermal fluctuations can still change the response to a twist across the array.

The difference is visible away from aligned phases [Fig.~\ref{supplement:fig:field}(c)]. For $\vd\phi=(0,2,1,-1)\pi/2$, the cell costs $3.0250$ at A and $2.6307$ at B. This is one configuration carrying unit circulation. To obtain the probability of a defect we must sum over all compatible configurations of the other phases.

\subsection{Learning the cell energy}
We train a single hidden layer of cosine features with a linear readout. An integer frequency $\vd k$ satisfies $\sum_i k_i=0$ by gauge invariance. We pool its orbit $o$ under the square group and $\vd k\mapsto-\vd k$, using
\begin{equation}
 h_o(\vd\phi)=1-\frac{1}{|o|}\sum_{\vd k\in o}
 \cos(\vd k\cdot\vd\phi),\qquad
 \hat s_g=\frac{1}{u}\sum_o B_{g,o}(u)h_o .
 \label{supplement:eq:features}
\end{equation}
The cutoff $0<\|\vd k\|_1\le12$ gives 85 features. At each gate we fit the energy difference $u s_g$ by least squares at six thermal energies from $0.78$ to $1.38\,\ue$ in steps of $0.12\,\ue$. Each fit uses the same 512 nonzero symmetry representatives on a 25-angle grid. Cubic splines interpolate the readout coefficients in $u$. No array or sector measurements enter training.

\subsection{How the fitted energy defines the field law}
Equation~\eqref{supplement:eq:decode} separates the coordinates of a field from the weights that determine how often it occurs. For the odd clocks in the single-path inference test, all bond increments belong to $(-1/2,1/2)$. The examples in Fig.~\ref{supplement:fig:field}(d)--\ref{supplement:fig:field}(f) require integer coordinates in addition to the smooth Fourier modes.

Let $\hat S=\sum_c\hat s_{g_c}$, and let $F_j=\sum_c f_j(\vd\phi_c)$ be extensive features. A weight change $\vd x$ gives $S_{\vd x}=\hat S+\vd x\cdot\vd F$. With counting measure on the allowed $\eta$, the neural generating functional for observables $\vd O$ is
\begin{equation}
 \mathcal Z_{\vd x}[J]=
 \frac{\sum_\eta e^{-S_{\vd x}(\mathcal D\eta)+J\cdot\vd O(\mathcal D\eta)}}
      {\sum_\eta e^{-S_{\vd x}(\mathcal D\eta)}} .
 \label{supplement:eq:generating}
\end{equation}
This specifies a correlated distribution over random Fourier amplitudes and integer parameters. The decoder is an exact change of coordinates. Learning enters through the weight of each configuration. The representation itself gives no sampling speedup. Learned normalizing flows and neural cluster proposals address sampling efficiency~\cite{flows,wu}. Tensor-network proposals can also be combined with an acceptance step~\cite{tnsample}. Slow exploration of competing states or changes of topology require their own checks~\cite{hard,winding}. We use exact sampling on the training lattice and keep the estimates of rare winding probabilities independent of Monte Carlo mixing.

\subsection{Checking the equilibrium measure}
Let $V$ denote zero charge on every face and $W_x$ a nonzero horizontal period. Within $V$ all horizontal rows have the same period. The vertical period is unrestricted. Define
\begin{equation}
 p=P(V),\quad \od_x=\frac{P(V,W_x)}{P(V,\overline W_x)}.
 \label{supplement:eq:obs}
\end{equation}
Write $a=\log p$ and $b_x=\log\od_x$. Define $b_y$ analogously for vertical winding. 

On the $4\times4$ torus at $u_0$ and $q=7$, the microscopic values of $p$ at A and B are $0.648936$ and $0.534705$. The corresponding odds are $5.45332\times10^{-5}$ and $9.08433\times10^{-5}$. The learned A law gives $0.648934$ and $5.45336\times10^{-5}$. We can also test the whole law. If the range of $\hat s_g-s_g$ over the cell grid is $\epsilon$, then
\begin{equation}
 \|\hat P_g-P_g\|_{\rm TV}\le \tanh(N_c\epsilon/4)
 \label{supplement:eq:TV}
\end{equation}
for $N_c$ identical cells (Appendix~\ref{supplement:app:checks}). The largest evaluated bound for the two gates and $q=7,9,11$ is $1.624\times10^{-5}$ at $N_c=16$. This tests interpolation against the supplied electronic tables. Errors common to both calculations lie outside this test.

\section{Changes in the field law at fixed bond distributions}
\label{supplement:sec:design}
\begin{figure}[t]
\centering
\includegraphics[width=.98\textwidth]{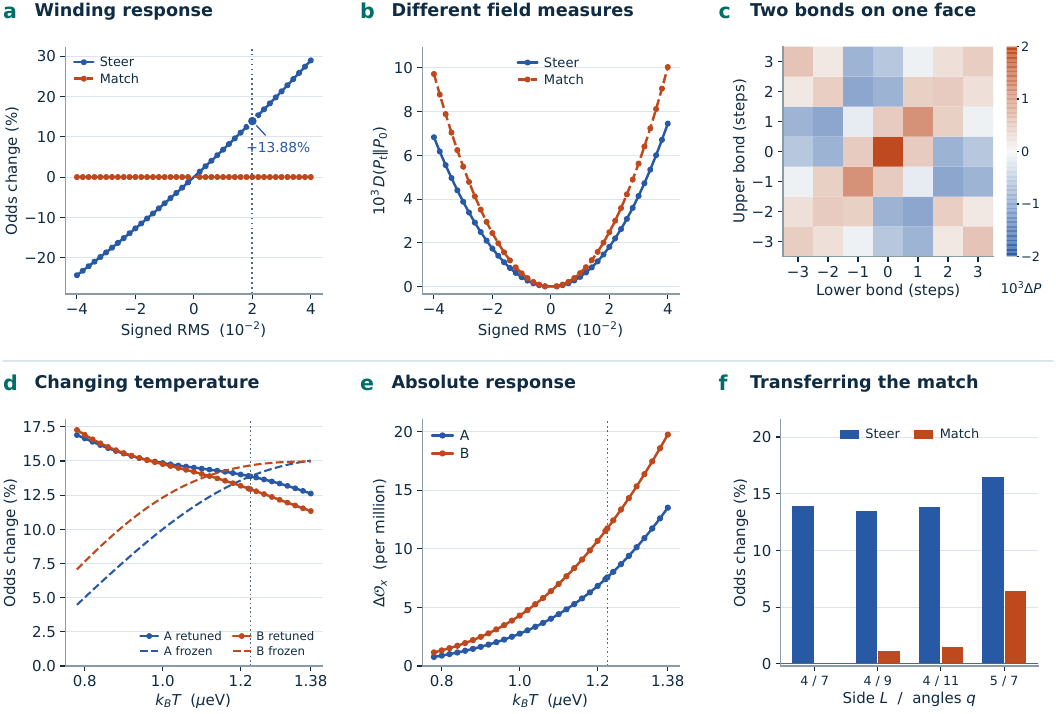}
\caption{\label{supplement:fig:match}Steering winding and hiding a change of law. (a) On the reference square both paths preserve every single-bond distribution, both curvatures and the vortex-free probability. The orange path also preserves winding. Each curve uses forty nonzero amplitudes. (b) Both paths move away from the original law. (c) Difference between the joint probabilities of the two horizontal bonds at opposite ends of the orange path, $t=\pm0.02$. Both bonds point right. Every row and column sums to zero within rounding error. (d) Solid curves recalibrate the positive steering step separately at each gate and temperature. Dashed curves reuse the step for A at $1.225\,\ue$ and can lose the match. (e) Absolute odds gain on recalibration. (f) The original positive steps applied at a different resolution or size.}
\end{figure}
\subsection{The cost of a change}

Take two subsets of the features in Eq.~\eqref{supplement:eq:features} with $\|\vd k\|_1\le6$. Six orbits have exactly two nonzero entries and six have four. Three-terminal features are left fixed. For the variable features use $f_j=\sqrt{|o_j|}\,h_{o_j}$. After centering, these are orthonormal under uniform independent clock phases for $q\ge7$. Indeed the orbit includes both signs, and no two distinct frequencies in the selected band are equal modulo $q$. Thus $\|\vd x\|_2$ is the centered root-mean-square (RMS) change in dimensionless cell action.

The aligned Hessian change is linear in $\vd x$. Let $H$ have columns given by the flattened matrices $\sum_{\vd k\in o_j}\vd k\vd k^{\mathsf T}/\sqrt{|o_j|}$. Its rank in each family is two. Requiring $H\vd x=0$ preserves all harmonic modes exactly. Differentiation of the finite sums gives
\begin{align}
 \vd g_a&=\nabla a=\avg{\vd F}-\avg{\vd F}_V,\nonumber\\
 \vd g_b&=\nabla b_x=\avg{\vd F}_{V,\overline W_x}
                   -\avg{\vd F}_{V,W_x}.
 \label{supplement:eq:grad}
\end{align}
\subsection{Single bonds and whole configurations}
Write $\vd F=(\vd F_P,\vd F_Q)$ for the two-site and four-site orbit sums. For now take $q=7$. Global phase invariance, reversal and the square symmetries imply that all one-bond marginals are determined by the two even distributions for a side and a diagonal. Each distribution has three independent cosine coefficients. Since the array is homogeneous, specifying
$\vd m_P=\avg{\vd F_P}/N_c$ fixes all six coefficients. It fixes the two-site law at every such pair of sites. It leaves open how two bonds fluctuate together, and says nothing about more distant pairs.

There is a useful obstruction. Suppose that two positive laws $P_{\vd x},P_{\vd y}$ differ only by the homogeneous pair weights in this dictionary. Then
\begin{align}
 &\KL(P_{\vd x}\Vert P_{\vd y})+\KL(P_{\vd y}\Vert P_{\vd x})\nonumber\\
 &\quad=(\vd x_P-\vd y_P)\cdot
 (\avg{\vd F_P}_{\vd y}-\avg{\vd F_P}_{\vd x}).
 \label{supplement:eq:paironly}
\end{align}
This follows by adding the two log ratios and averaging under their respective laws. If the bond marginals agree, both divergences vanish. Thus a pure pair update cannot change the distribution under this constraint. This argument allows a common many-body background. It requires the changed pair interactions to lie in the family whose moments are fixed.

\subsection{Perturbations that preserve or change winding}
Let $C=\Cov(\vd F,\vd F)/N_c$ at the reference law. We use $C_{P:}$ for its pair rows and $H_2$ for the two independent curvature rows of $H$. Differentiation gives $\partial\vd m_P/\partial\vd x=-C_{P:}$. The two constraint Jacobians are
\begin{equation}
 J_0=\begin{pmatrix}H_2\\-C_{P:}\\\vd g_a^{\mathsf T}\end{pmatrix},
 \qquad J_1=\begin{pmatrix}J_0\\\vd g_b^{\mathsf T}\end{pmatrix}.
 \label{supplement:eq:constraints}
\end{equation}
At A, $u_0$ and $L=4$, their ranks are nine and ten. The smallest singular values after row normalization are $0.0316$ and $0.0277$. An independent insertion of observables in the full row transfer matrix gives the same ranks (Appendix~\ref{supplement:app:validation}).

For steering, let $\vd e$ point along the projection of $\vd g_b$ onto $\ker J_0$. The maximum first-order change of $b_x$ per unit RMS is the length of that projection, $6.6511$. This bound follows from Cauchy--Schwarz in the chosen metric. For a change preserving winding, let $V_*$ be an orthonormal basis of $\ker J_1$ diagonalizing $V_*^{\mathsf T}CV_*$. The eigenvalues are $0.77223$ and $0.09305$. The larger selects the tangent along which the distribution changes most rapidly in relative entropy, since
\begin{equation}
 \KL(P_{\vd x}\Vert P_0)=
 \tfrac12N_c\,\vd x^{\mathsf T}C\vd x+O(\|\vd x\|^3).
\end{equation}

These are tangent statements. For either full-rank Jacobian $J$ and a unit vector $\vd e\in\ker J$, the implicit function theorem gives a smooth local path
$\vd x(s)=s\vd e+\vd r(s)$ with all the requested observables fixed. Indeed the derivative on the normal space $\operatorname{im}J^{\mathsf T}$ is invertible and $\vd r(0)=\vd r'(0)=0$. The signed norm $t=s\sqrt{1+\|\vd r(s)/s\|^2}$ has derivative one at zero. We solve for the normal correction and the prescribed norm simultaneously. Each finite point is checked against the nonlinear constraints. No claim of a global optimum at finite $t$ is needed.

\subsection{Joint bond statistics resolve the remaining differences}
At $t=0.02$ the steering path raises the winding odds from $5.45336\times10^{-5}$ to $6.21015\times10^{-5}$. This is a $13.88\%$ change, or about $7.57$ extra windings per million vortex-free configurations. At $t=-0.02$ the change is $-12.73\%$. Over 32 temperatures at each gate the recalibrated positive step gives $11.34$ to $17.27\%$ [Fig.~\ref{supplement:fig:match}]. Reusing a single change has a different effect. The constraints depend on temperature through the Gibbs law.

For the leading direction of $\ker J_1$, denote the laws at $t=\pm0.02$ by $P_\pm$. They agree on $\vd m_P$, $p$, $\od_x$ and the local Hessian, yet $\KL(P_+\Vert P_-)=0.009899$ nat per array. The total variation distance between the joint distributions of two parallel bonds on one face is $0.01413$. The corresponding value for all relative phases on one face is $0.01658$. These are local probabilities in the interacting array. Overlapping faces cannot be counted as independent observations.

For $q=9,11$ we extend the pair dictionary through harmonic $(q-1)/2$, retaining all pair marginals and the same six four-site coordinates. The two nullities remain three and two. The recalibrated steering step gives $12.99\%$ and $13.27\%$. On a $5\times5$ torus at $q=7$ it gives $15.29\%$. By contrast, the previously winding-matched positive displacement, left unchanged, shifts the odds there by $6.42\%$. The equality of the training observables is a property of a particular distribution and volume.

\section{Learning from the allowed changes in the action}
\label{supplement:sec:learn}
\subsection{From physical constraints to two scores}
For classes with equal prior probabilities, the log likelihood ratio on one snapshot is
\begin{equation}
 \ell=\vd d\cdot\vd F+\log(Z_-/Z_+),\quad
 \vd d=\vd x_- -\vd x_+ .
 \label{supplement:eq:oracle}
\end{equation}
If the two laws have the same single-bond marginals, a classifier given a single specified bond cannot distinguish them on the calibration square. There is a separate result for a linear logistic score of the six extensive pair features. At zero weights and zero intercept its population gradient vanishes because the pair means agree. Convexity then makes the constant score a population optimum. This does not preclude a nonlinear use of the joint distribution of several bonds. Indeed the set of all labeled phase differences on a connected lattice would determine the field up to a global rotation.

A constraint on the mean also constrains the exact likelihood direction. Along the chord between the laws let
$\bar C=\int_0^1 C(\vd x_++s\vd d)\,ds$. The fundamental theorem of calculus gives
\begin{align}
 0&=-\bar C_{PP}\vd d_P-\bar C_{PQ}\vd d_Q,\nonumber\\
 \vd d\cdot\vd F&=\vd d_Q^{\mathsf T}
 \left(\vd F_Q-\bar C_{QP}\bar C_{PP}^{-1}\vd F_P\right).
 \label{supplement:eq:chord}
\end{align}
Invertibility here follows from independence of the pair sums modulo constants and the positive support of each finite Gibbs law. Under the uniform measure distinct pair harmonics on distinct bonds are orthogonal. The term in parentheses subtracts the part of the four-site signal predicted by the pair features in the integrated covariance. This identity is exact, but its matrix depends on the unknown alternatives. For a practical six-weight baseline we estimate the covariance from the pooled training configurations, using no class labels in the projection.

More generally, integrate every row of $J_1$ along the same chord. The resulting matrix annihilates $\vd d$ if the endpoints agree on all constraints. A single reference plane can replace that unknown null space locally. For the smooth opposite displacements of Sec.~\ref{supplement:sec:design} with initial direction $\vd e=V_*\vd h$,
\begin{align}
 \vd d&=-2tV_*\vd h+O(t^3),\nonumber\\
 \ell-\avg\ell_0&=-2t\vd h^{\mathsf T}\vd T+O(t^3),\\
 \vd T&=V_*^{\mathsf T}(\vd F-\avg{\vd F}_0).
 \label{supplement:eq:two}
\end{align}
The even orders cancel. The remainder is for fixed finite volume. The covariance of $\vd T$ is positive definite, so a single linear statistic cannot span all the leading log ratios. The two components are sufficient to first order in this sense. Each is a sum of a fixed local combination of all twelve features, which one can evaluate directly as a cell lookup.

This is an application of likelihood score compression~\cite{score}. It is related to projection of nuisance sensitivities~\cite{nuisance}. Here the constraints are equalities between equilibrium observables of the candidate models. They specify the allowed directions of the action. The reference law and the list of equalities supply information beyond the labels. We test whether that information reduces the cost in labeled examples. It does not eliminate the calculation of the response matrix.

\begin{figure}[t]
\centering
\includegraphics[width=.98\textwidth]{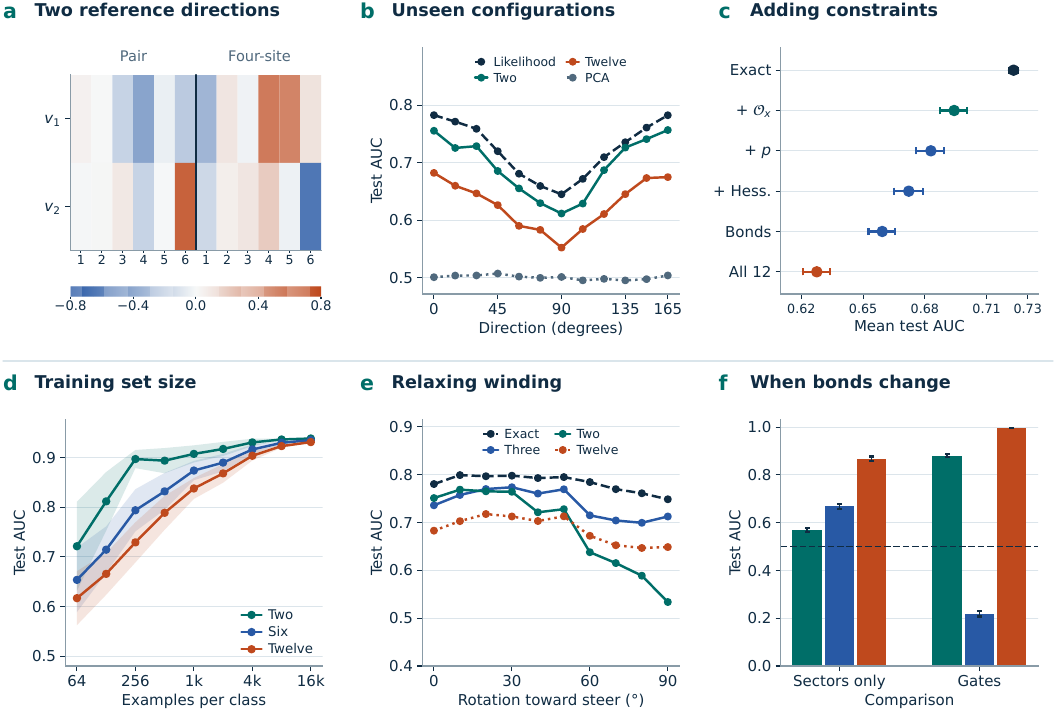}
\caption{\label{supplement:fig:compress}A common pair of scores for a family of changes. (a) Columns give the coefficients of each orbit in the two reference directions, ordered within each family as in the numerical data. (b) Each direction defines a separate binary problem. Points average 16 fits with 1024 training draws per class and twelve independent pairs of test chains at $L=32$. Principal component analysis (PCA) uses the leading two principal components. (c) Adding one set of constraints at a time. Bars show 95\% resampling intervals. (d) For the first direction at $L=64$, bands show 95\% intervals over 32 training sets with the test samples fixed. (e) Deliberately rotating toward a winding-changing direction. The three-score fit allows the odds to vary. (f) A sector-only comparison and an electronic gate comparison at $L=32$. Colors correspond to (d). The horizontal line denotes chance.}
\end{figure}
\subsection{Twelve perturbation directions}
We choose $\vd h=(\cos\alpha,\sin\alpha)$ in the reference plane at twelve angles from $0^\circ$ to $165^\circ$ in steps of $15^\circ$, with $t=\pm0.02$ for each angle. Projecting the finite contrasts $\vd d$ onto this common plane leaves a maximum relative Euclidean residual below $0.14\%$. We fit a separate classifier for each direction.

For each direction we draw 16 independent training sets, each of 1024 configurations per class, using the exact $4\times4$ transfer matrix. Logistic readouts are frozen and tested on $32\times32$ squares using twelve independent pairs of reflection chains. The reference plane is set before the draws and never estimated from test data. We measure the area under the receiver operating characteristic curve (AUC), the probability that a randomly chosen positive example outranks a negative one, with half credit for ties~\cite{roc}. The intercept in Eq.~\eqref{supplement:eq:oracle} is irrelevant for ranking within one condition. We do not infer posterior calibration at the new volume.

The two-score fit improves on the full fit at every tested direction [Fig.~\ref{supplement:fig:compress}(b)]. Averaging the twelve directions equally gives $0.6943$ versus $0.6275$. A paired resampling interval for the gain is $[0.0610,0.0726]$ at 95\% confidence, conditional on this set of tasks. The exact likelihood scores $0.7231$. The two leading principal components give $0.5010$. Large variance is a poor guide to discriminating changes designed to preserve bond distributions.

\subsection{The gain from each physical constraint}
Adding the winding constraint last raises the mean AUC by $0.0113$, with paired interval $[0.0089,0.0140]$. To isolate this gain, we start with twelve slopes and successively fix the six pair means, the two curvatures, $p$ and $\od_x$ [Fig.~\ref{supplement:fig:compress}(c)]. The successive fits retain six, four, three and two slopes. The independently contracted response matrix gives mean AUCs of $0.6593$, $0.6722$, $0.6830$ and $0.6943$. Estimating the six residual features from training data in Eq.~\eqref{supplement:eq:chord} gives $0.6585$. Replacing the plane at A by the plane at B changes the final AUC to $0.6924$.

General variance reduction accounts for little of this gain in the exploratory controls. The best of six isotropic penalties on the standardized twelve features gives $0.6275$. A linear discriminant with the exact reference covariance and sampled class means reaches $0.6280$. Using the two lowest-variance principal components gives $0.5807$.

The first direction, chosen by the larger restricted Fisher eigenvalue, gives a learning curve on a $64\times64$ holdout [Fig.~\ref{supplement:fig:compress}(d)]. At 1024 examples per class the two-, six- and twelve-weight fits give $0.908$, $0.874$ and $0.838$. At $16\,384$ the corresponding values are $0.939$, $0.935$ and $0.931$. This is an advantage at limited sample size in the designed family. The unrestricted score can represent the exact ratio.

\subsection{Cost of imposing an incorrect winding constraint}
The advantage reverses when winding carries the class signal. We rotate the leading direction toward the steering direction within $\ker J_0$ and enforce only the nine constraints in $J_0$ at finite amplitude. The three-score fit retains this direction. The two-score fit assumes equal winding [Fig.~\ref{supplement:fig:compress}(e)]. At $90^\circ$ the log odds differ by $0.2662$. The AUC falls to $0.534$ for two scores, compared with $0.712$ for three and $0.648$ for twelve.

Two additional tests allow bond marginals to change [Fig.~\ref{supplement:fig:compress}(f)]. In the first, a pair update and a four-site update agree on the two sectors, using unequal RMS changes. In the second the classes are the unmodified gates A and B. With $32\,768$ training examples per class, the two-score and unrestricted AUCs are $0.568$ and $0.868$ in the first test and $0.880$ and $0.997$ in the second. Appendices~\ref{supplement:app:old} and \ref{supplement:app:oldlearn} give the separate constructions. No single ordering of feature families survives these changes of task.

\section{Resolution, temperature and readout}
\begin{figure}[t]
\centering
\includegraphics[width=.98\textwidth]{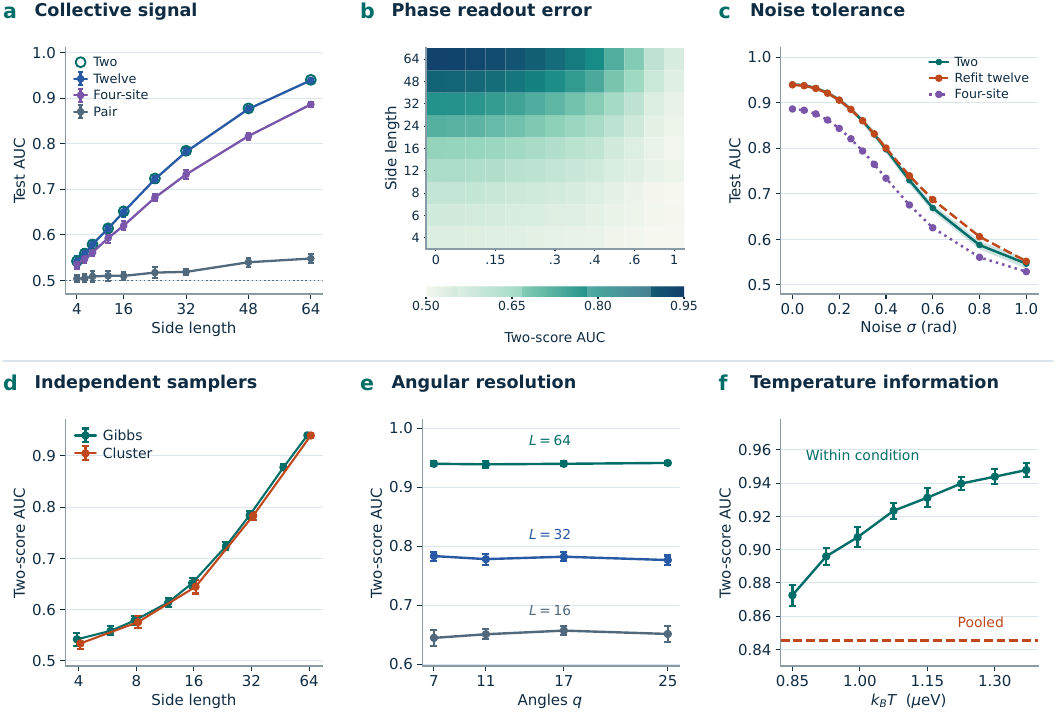}
\caption{\label{supplement:fig:transfer}Transfer of a ranking learned at $L=4$ for the first direction. (a) The two-score and twelve-weight curves nearly coincide. (b) AUC of the fixed two-score fit as the size and the phase noise change. Each column represents one tested standard deviation in radians. (c) At $L=64$, the twelve-weight fit is retrained at each noise level. The other two fits use clean training data. (d) Independent samplers at $q=7$. (e) Frozen seven-angle displacements and scores evaluated at other angular resolutions. (f) At $q=17$ and $L=64$, ranking configurations within each temperature is easier than ranking across the pooled mixture. Error bars and shading show 95\% intervals across independent chain pairs at fixed fits.}
\end{figure}
For the leading direction, we fit once to $65\,536$ clean draws per class at $q=7$, $L=4$, $u=u_0$. On a further $32\,768$ independent draws per class, the pair, four-site, joint and exact rankings give AUCs $0.5002$, $0.5327$, $0.5379$ and $0.5383$. Weak local evidence accumulates over a larger field. At $L=64$ a heat-bath calculation gives $0.9400\pm0.0033$ for the two-score fit, $0.9391\pm0.0034$ for the full fit and $0.9401$ for the likelihood [Fig.~\ref{supplement:fig:transfer}(a)]. The equality of single-bond marginals was imposed only on the training square.

For a simple model of phase readout we add independent Gaussian errors of variance $\sigma^2$ to the sites before taking differences. A site's error is shared by its neighboring cells. The conditional mean of a harmonic is attenuated by $\exp(-\sigma^2\|\vd k\|_2^2/2)$. Thus equality of single-bond marginals survives this noise on the reference square. Relative attenuation across harmonics can change a whole-field ranking. At $L=64$, AUC for the two fixed scores falls to $0.860$, $0.669$ and $0.547$ at $\sigma=0.3,0.6,1.0$ radians. The clean likelihood evaluated on noisy phases is no longer the exact observed likelihood.

The independent cluster sampler gives $0.9398\pm0.0044$ at $q=7$ and $0.9412\pm0.0036$ at $q=25$. We keep the action displacement fixed in dimensionless units and evaluate the same trigonometric functions on the new grids. At $q=17$ the two-score AUC ranges from $0.873$ to $0.948$ over eight temperatures. Pooling equal numbers from all eight gives $0.845$. Temperature offsets in the score then enter the comparison. These are tests of a fixed ranking, with no assertion of a matching bond distribution away from the training condition.

\section{Correlations in the microscopic junction model}
\label{supplement:sec:physical}
\begin{figure}[t]
\centering
\includegraphics[width=.98\textwidth]{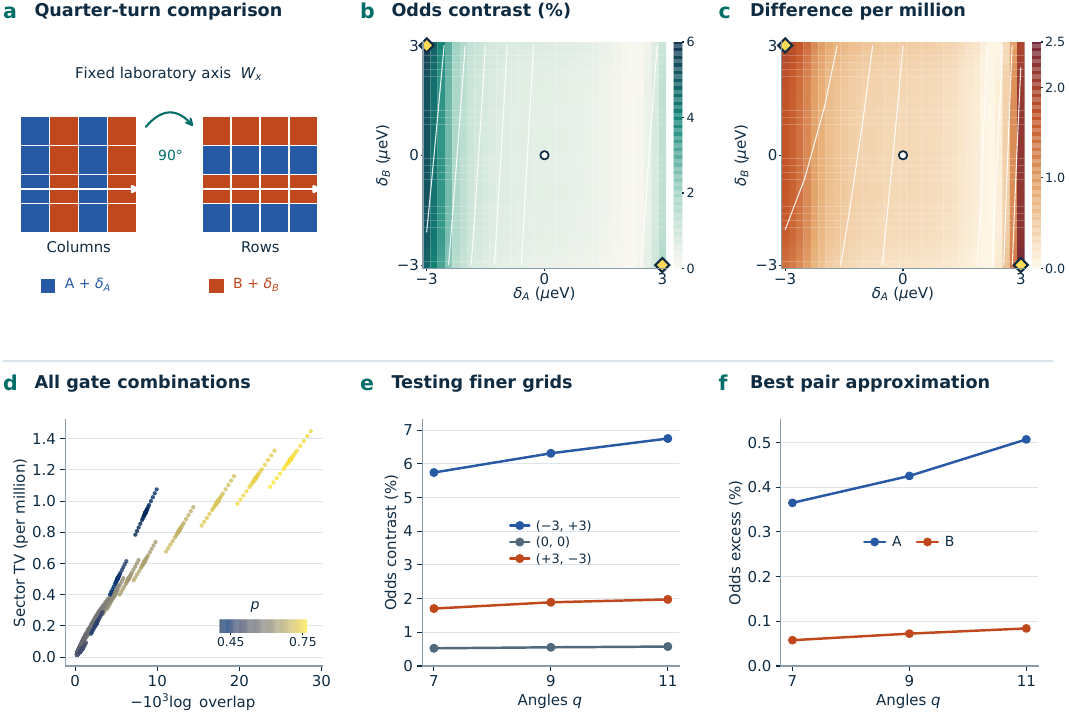}
\caption{\label{supplement:fig:device}Physical controls and the pair approximation. (a) A quarter turn of the gate pattern preserves all rotation-invariant observables. We keep the horizontal winding measurement fixed. (b) Relative change of horizontal odds from rows to columns in the $33\times33$ scan of onsite shifts. (c) Absolute change of the probability of winding conditional on no vortices, per million such configurations. Diamonds mark opposite corners, the open circle marks the original gates. (d) Total variation (TV) of the three sector outcomes versus the negative log of the full distribution overlap. Each point is one gate pair. (e) The two corners and the center at finer resolution. (f) Uniform unmodified arrays. Excess winding odds of the closest homogeneous pair law over the microscopic odds at each gate.}
\end{figure}
The electronic energy tables give a direct test of the unmodified junction. Rotating the gate pattern tests the directional dependence of winding. Fitting a pair interaction at each gate measures how much of the equilibrium law that interaction reproduces.

\subsection{Rotating the gate pattern}
On a square torus alternate two uniform columns with gates $g_A+\delta_A$ and $g_B+\delta_B$. Compare this pattern with the rotated array of alternating rows. Relabeling sites gives $Z_{\rm col}=Z_{\rm row}$, equal $p$ and equal spatially averaged bare curvatures. It exchanges the two winding axes. This construction does not require the distribution at each labeled bond to stay fixed.

Define the overlap $\mathcal B=\sum_{\theta}\sqrt{P_{\rm col}P_{\rm row}}$. For dimensionless actions $S_c,S_r$,
\begin{equation}
 \mathcal B=Z[(S_c+S_r)/2]/Z[S_c].
\end{equation}
The TV distance of the three outcomes $V^c$, $V\cap W_x$, $V\cap\overline W_x$ is just $p|\Delta P(W_x\mid V)|$. Thus both measures are computable by row contraction with no rare-event sampling.

The original pattern gives a $0.525\%$ odds contrast. Among 1089 pairs on the grid $[-3,3]^2$ in $\ue$, the largest contrast is $5.741\%$ at $(-3,+3)$, on the boundary [Fig.~\ref{supplement:fig:device}]. Here $p=0.74521$, $\mathcal B=0.97170$ and the sector TV is $1.45\times10^{-6}$. In contrast, the full TV is at least $1-\mathcal B=0.02830$ because the smaller of two probabilities is bounded above by their geometric mean. The opposite corner maximizes the \emph{absolute} conditional probability change, $2.49\times10^{-6}$. These different objectives select different settings. At the first corner the odds contrasts are $6.31\%$ and $6.75\%$ at $q=9,11$. No search outside the stated gate interval is implied.

\subsection{The closest pair interaction at each gate}
At each gate separately we minimize $\KL(P_{\rm el}\Vert P_{\rm pair})$ over the homogeneous edge and diagonal harmonics up to $(q-1)/2$. This is the reverse information projection onto an exponential family~\cite{reverse,expo}. The gradient with respect to the pair coefficients is the difference of the corresponding extensive means, and the Hessian is the pair covariance. A stationary point matches every single-bond marginal. At that point the divergence also equals the entropy of the pair law minus the electronic entropy. The two evaluations agree within $10^{-12}$ nat on the calibration lattice. The background changes when we remove all higher-order terms. Hence Eq.~\eqref{supplement:eq:paironly} does not force these laws to be identical.

The divergences at seven angles are $2.82\times10^{-5}$ and $1.19\times10^{-6}$ nat per $4\times4$ array at A and B. The fitted pair laws overestimate winding odds by $0.365\%$ and $0.0577\%$. At eleven angles these excesses become $0.507\%$ and $0.0840\%$. Learning a many-site representation and establishing that a particular device needs it to a specified precision are different questions.

\begin{table}[b]
\caption{\label{supplement:tab:physical}Optimal ranking of an unmodified electronic snapshot above a sample from its closest pair law. The $q=7$ pair coefficients are fitted once at $L=4$. Intervals use 16 independent pairs of chains.}
\begin{ruledtabular}
\begin{tabular}{ccc}
Side $L$ & Gate A & Gate B\\
\hline
4 & $0.4964\pm0.0093$ & $0.4987\pm0.0098$\\
8 & $0.4994\pm0.0083$ & $0.4977\pm0.0106$\\
16 & $0.5043\pm0.0088$ & $0.5056\pm0.0098$\\
32 & $0.5152\pm0.0102$ & $0.4934\pm0.0106$\\
64 & $0.5391\pm0.0093$ & $0.5028\pm0.0105$\\
128 & $0.5620\pm0.0076$ & $0.5083\pm0.0084$\\
\end{tabular}
\end{ruledtabular}
\end{table}
Even with the exact log ratio, the microscopic and best pair laws at each gate remain difficult to distinguish on the larger arrays (Table~\ref{supplement:tab:physical}). At $L=128$, AUC is $0.5620$ at A and $0.5083$ at B. At A the signal can be localized further. Resolve the Fourier coefficients of the cell log ratio on the seven-angle grid by the number of participating sites. For each of the three- and four-site contributions, subtract its linear prediction from the six pair features using the fitted pair covariance on the reference square. At $L=128$ the adjusted three-site score alone gives $0.5620$, the adjusted four-site score $0.4939$ and the unadjusted three-site score $0.5050$. These are rankings with fixed signs, without training on the large array. The displayed intervals apply separately to each score, without a correction for comparing multiple scores. The decomposition refers to discrete Fourier support and cannot identify a microscopic transport process.

\begin{figure}[t]
\centering
\includegraphics[width=.98\textwidth]{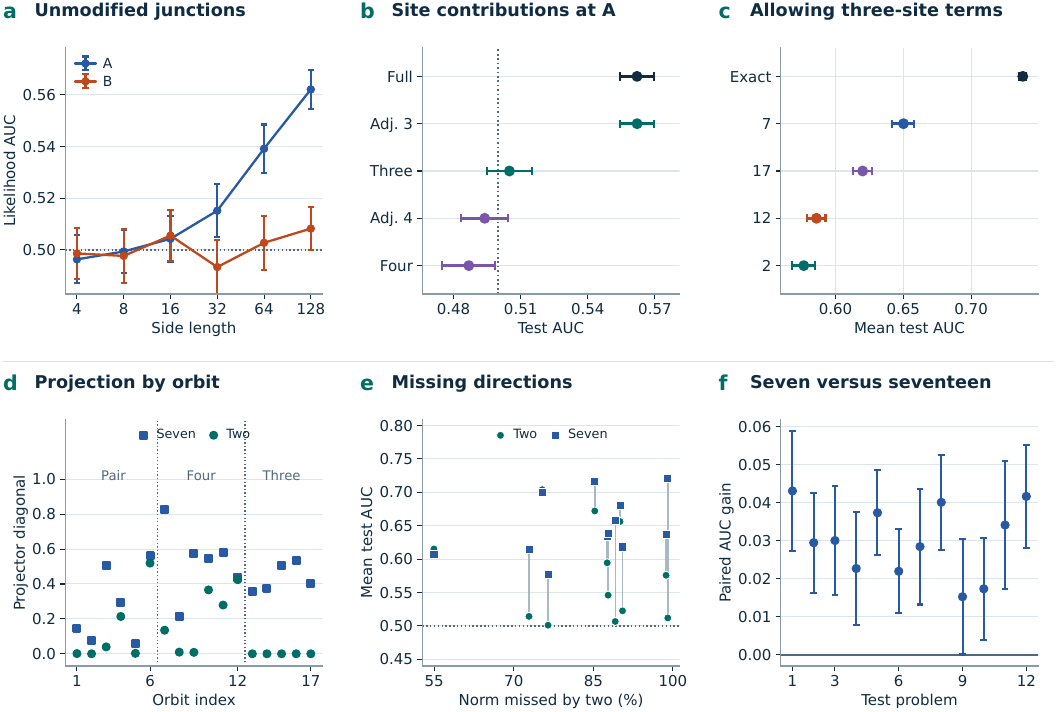}
\caption{\label{supplement:fig:support}Testing the restriction on the interaction family. (a) Ideal discrimination of the unmodified electronic model from its fitted pair law. (b) Contributions from three and four sites at A, $L=128$, before and after subtracting their linear predictions from pair features. Panels (a) and (b) show 95\% intervals over chain pairs. (c) A separate experiment permits three-site weights to change. Numbers on the vertical axis count fitted slopes. All but the original two- and twelve-weight readouts now use all seventeen channels. Intervals in (c) use paired resampling over fits and test chains. (d) Diagonal entries of each orthogonal projector. (e) Paired results for the twelve added problems versus the fraction of the coefficient norm outside the original plane. (f) Seven-weight gain over the full model with 95\% intervals across fits for each fixed test set.}
\end{figure}

\subsection{Three-site couplings enlarge the allowed space}
The result at gate A motivates a test of the dictionary itself [Fig.~\ref{supplement:fig:support}]. At the unmodified electronic A reference, add the five three-site orbits with $\|\vd k\|_1\le 6$ to the original twelve controls. The ten constraints are unchanged. The new Jacobian has rank ten, so the dimension of the allowed plane increases from two to seven. The same Taylor argument gives seven leading scores. In general, for $D$ independent weights and $r$ independent smooth equalities the corresponding dimension is $D-r$ at a regular point with full feature covariance.

We project twelve independently drawn standard Gaussian vectors onto this enlarged null space and normalize them. We again solve for paired changes at $t=\pm0.02$ and repeat the $L=4$ to $32$ experiment with new data and the same sample counts. The original plane misses between $55\%$ and $99\%$ of the Euclidean norm of these finite contrasts, whereas the new plane misses at most $0.11\%$. Full unreduced traces of all 24 perturbed laws give maximum constraint error below $2.6\times10^{-14}$. The original two-score fit gives mean AUC $0.577$. Using the seven new scores gives $0.650$, versus $0.620$ using all seventeen slopes. The paired gain over the full fit is $0.0301$ with interval $[0.0264,0.0338]$. The likelihood reaches $0.738$. Thus the useful dimension depends on which couplings are allowed to vary. The dimension alone does not determine the accuracy achieved at fixed sample size.

\section{Scope of the physical constraints}\label{sm:scope}
Topology enters classification in two ways. A difference in sector frequencies identifies the source directly. Equality of those frequencies instead restricts which local correlations can change. In the latter case a global winding response fixes a direction in the space of local scores. Adding that constraint reduces the number of fitted slopes from three to two and raises mean AUC by $0.011$. Once winding varies, the third slope recovers much of the missing signal.

The compact decoder represents smooth fluctuations, vortices and global periods in one parameter ensemble. The microscopic energy fixes its probability law. Tensor contraction then converts a restriction on that law into a prediction for the coefficients of a local classifier. The gain in label efficiency applies to the family used to derive the restriction. It provides a quantitative test of the physical prior, independent of any claim about hardware speed or network size.

A device test begins with a calibrated cell energy and a measurement of joint phase differences. Resolving the predicted signal requires estimates of phase noise, disorder, gate coupling and the accessible winding sectors. The predicted directional contrast of stripes assumes periodic geometry. Fixing both bare curvatures on every cell can eliminate all first-order gate freedom, even when fixing their spatial means retains three independent sector responses (Appendix~\ref{supplement:app:gates}). The distinction sets a practical limit on which perturbations a gate can realize.

The winding odds characterize a specified finite torus. Appendix~\ref{supplement:app:levels} tests the same changes in the action through spectra on finite cylinders. Inferring a shift of the ordering transition from those spectra requires simultaneous control of truncation errors and scaling with cylinder width.

\subsection{Simulation data and reproducibility}
All snapshots are simulated. The microscopic models use junction energies precomputed with finite-temperature Green functions and interpolated by Fourier series. The ancillary files include summaries and a controller for targeted generation. They omit the underlying training banks and tensor contractions.

\clearpage
\appendix
\renewcommand{\theequation}{S\Alph{section}\arabic{equation}}
\section{Sampling, data splits and uncertainty}
\label{extended:app:methods}
For angular targets we use an exact single-site heat bath on the discrete grid, visiting four sublattices in randomized order. Each set of sixteen test chains cycles through aligned, random, winding and staggered starts. The burn-in is 384 sweeps and the spacing is eight. The architecture comparison uses 512 retained fields per chain. Subsequent tests use 1024. Equilibration is a simulation assumption. Spacing does not make successive configurations independent. We separate detector fitting and evaluation by whole chains. Generated fields use independent draws or starts, with common random numbers for paired model comparisons.

\begin{table}[!hb]
\caption{\label{extended:tab:split}Simulation cohorts and their use. Indices label disorder realizations within a size. Different sizes have different maps. The ideal replicates have independent thermal streams and identical physical parameters. Some later cohorts reuse devices from earlier exploratory studies. Independence here refers to the indicated fits and tests.}
\centering
\begin{tabular}{llp{.58\textwidth}}
\hline\hline
Device indices&Side length&Role in the sequence of experiments\\\hline
0--7&8, 16, 24&Per-device architecture and symmetry tests. Only size 16 supplies the shared sign generator and reference fits.\\
8--15&8, 16, 24&Device map tests with no target data used to fit the shared generator.\\
16--23&8, 16, 24&Primary comparison of single-cell and two-cell local potentials.\\
24--31&24&Replication and sweep-length control, followed by inspection of rectangle shapes.\\
32--39&16, 24&Primary ideal-potential comparison. Disordered size 24 also trains the frozen tests. Ideal size 24 supplies the angular control.\\
40--47&24&Disordered transfer of frozen tests and angular readout evaluation.\\
\hline\hline
\end{tabular}
\end{table}

The common hierarchy uses 768 fitting fields and 256 validation fields per disordered source device. The conditional half log odds take the form $z^\mathsf{T}b+a^\mathsf{T}\tanh(W^\mathsf{T}z)$ with fifteen triplet channels and no bias. Four channels distinguish orientations and eleven aggregate available triplets by shape. Unavailable inputs are zero. A linear initialization is followed by up to 120 Adam updates and selection every 15 steps. The physical map enters the finest refinement. The ideal local neural function uses a separate 8192-field source bank, with 6144 for fitting and 2048 for validation. Each rectangle refit uses the first sixteen 512-field chains from each of eight ideal banks.

The local architecture comparison allocates 6144 fields for fitting and 2048 for validation per device. Its six causal inputs are three earlier plaquettes (north, west, northwest) and three products used in closing the periodic array. An unavailable input is set to zero. For a field $s$ the reported log gain per site in millinats is
\begin{equation}
 10^3 L^{-2}\left[\log Q(s)+L^2\log 2\right],
\end{equation}
averaged over test fields. The plaquette and boundary factors are normalized separately. The fair origin sign cancels in this comparison.
 
The local models use 160 Adam steps with learning rate 0.025 reduced fivefold at step 120. The global attention and MPS fits use 192 updates with 64 fields per step. We select checkpoints by validation loss. The multilayer predictor has 18 hidden units. A shared convolutional kernel averages two transposed orientations. The local Born predictor uses real rank-three tensor-train amplitudes with a normalized binary output. The small local Transformer attends within the extracted context. Full attention uses two heads over all earlier signs, with relative positions, a feedforward term and a linear skip~\cite{att}. The global MPS normalizes the squared amplitude over complete plaquette strings. The same device-specific mixture of boundary bond models, weighted using validation likelihoods, is included in all reported joint scores. The five-feature closure control uses a single plaquette, axial and diagonal neighbor pairs, a $2\times2$ product and axial distance-two pairs.

The plaquette test uses nine spatial averages and sixteen first- and last-line averages of selected products. The pair detector keeps each location separate at six displacements. Rectangle sides run from one to four, capped below half the period for $L=8$. The connected-energy features are defined in Eq.~\eqref{extended:eq:connected}. Except for the frozen tests, we train each event on the first halves of both sample sets, then evaluate it on the second halves. Changing the detector protocol changes the measured gap. The primary and frozen results estimate different events.

\section{Checks on projection and sampling}
To verify Eq.~\eqref{extended:eq:connected}, direct sums over all $12^6$ and $12^7$ absolute angular assignments were compared with the partial contractions for edge and corner contacts, respectively. The maximum centered log-weight difference across four contact orientations at a periodic boundary was below $1.6\times10^{-12}$. For the extended reference we checked one-site log ratios against explicit translated corner products. Reversing the sign of the $1\times4$ term failed this test. The design gradient agreed with a centered finite difference within $6\times10^{-11}$ in the sampled check.

The angular calibration uses one independent size-16 set with the same burn-in and retention protocol as the size-24 readout banks. The pattern index is the four-bit word in counterclockwise order from the southwest corner. For each pattern the table stores the observed active fraction. For a physical face the Brier loss is $(D_c-f(s_c))^2$. We average over all faces and frames within a replicate before estimating uncertainty across replicates. In a separate algebraic check, enumeration of every assignment on one twelve-angle cell verified sign preservation and reversal of the tie-free charge. The ideal cell table agreed with its phase-reversed image exactly at stored precision.

\section{Uncertainty}\label{extended:app:errors}
Except where specified, uncertainties are two-sided Student $t$ half-widths with seven degrees of freedom across eight device or ideal-chain replicates. Paired differences use the same device in both arms. Table~\ref{extended:tab:transfer} uses $t_{7,1-0.05/8}$ for the four extended-model events. Intervals condition on training, Table~\ref{extended:tab:split}'s cohort assignments, and the simulation model. They do not cover all exploratory choices or systematic error in the microscopic tables. The angular readout and the six-sign analysis are follow-up tests on the same final devices.

\section{Matched two-cell comparisons}
All energies are shared across the two faces. We use program A for fitting and the known site shift to define the B partner. The target is the eight-path electronic table. For local log weights $f$, sum $\exp f$ separately at each fixed right and left edge difference $d$, fixing the bottom left angle to zero. Denote the sums by $R_d,L_d$. The partition sum with one global angle fixed is $\sum_d R_dL_d$. Differentiating its logarithm gives the sum of the two expected face histograms. We checked both against enumeration. Full TV always includes all configurations, with the global angle restored uniformly.

We minimize forward KL or its empirical cross entropy. The edge model has four first-harmonic coefficients per face. The even model uses all distinct positive even cosine harmonics through $q/2$ on all six pairs. The single cosine uses the sum of one diagonal's phases minus the other diagonal's. The three-cosine model uses all three partitions. For hidden islands we fit $0\le j\le3$ with cell weight
\begin{equation}
 \prod_{b:\,|b|\ {\rm even}}
 \sum_{\alpha}\exp\left[j\sum_{r=0}^3
 \cos(\theta_r-\alpha+\pi b_r)\right],
\end{equation}
where $b_0=0$ and each auxiliary angle runs over the same clock. The fitted eight-angle strength is $1.73245$. A direct sum over each isolated star checks the product construction.

The network maps six pair cosines through sixteen biased tanh units and a linear output (128 parameters). We average its log weight over the four even shifts above. We add $5\times10^{-5}$ times the squared parameter norm to mean strip loss. L-BFGS uses a fixed Gaussian initialization of standard deviation 0.3 and up to 280 iterations. This budget can bind. The replication varies the initialization and permits 1200 iterations. The calibrated model fits one multiplier of the supplied MTJJ log weight, a deliberately informative control. Each of 24 independent streams supplies nested prefixes at seven budgets from 128 to 524288, increasing fourfold. Models share samples but differ in prior information and optimization cost. At 8192 samples, median fit times were 0.65 ms for edge XY, 2.02 ms for hidden stars and 32.47 ms for the network with single-threaded BLAS. These include histogram construction and exclude sampling and evaluation. The readout channel moves one uniformly chosen site by one clock step of either sign with probability $\epsilon$. We evaluate equal-prior accuracy as $(1+{\rm TV})/2$ after applying this channel to both programs. The open strip tests local circulation and has no noncontractible winding cycle.

\section{Transfer calculations}\label{extended:app:scale}
Represent a column of height $h$ by $h-1$ phases relative to its first site. Each transfer entry sums the product of face weights over the eight relative origin shifts. Contract with ones at both ends. For small arrays, alternatively fix a global phase and use whole-line half-turns to restrict other bottom and left boundary angles to their lower halves. Enumeration without this reduction reproduced four $3\times3$ TV values within $10^{-13}$. An independent 64-state transfer on $2\times288$ reproduced moment lower bounds within $10^{-8}$.

Let $D$ be the range of the dimensionless action error. The likelihood ratio has mean one and lies in $[l,u]$ with $u/l=e^D$. The secant bound on $(R-1)_+$ gives $\mathrm{TV}\le(1-l)(u-1)/(u-l)$. Maximizing at $l=e^{-D/2}$ yields $\tanh(D/4)$, with zero understood by continuity. A per-cell absolute error $b$ up to constants gives TV at most $\tanh(L^2 b/2)$.

Write $c_{gm}$ for normalized Fourier coefficients of the supplied 24-angle table at gate $g$, with indices $-12,\ldots,11$ per coordinate. We take the real part after translation. For $|x_j|\le1$ the integral Taylor remainder of the complex exponential bounds the error of the quadratic Taylor polynomial by
\begin{equation}
 r_g=\tfrac16\sum_m |c_{gm}|(a\|m\|_1)^3.
\end{equation}
Direct transforms give $r_H<1.3160\times10^{-7}$ and $r_L<2.4330\times10^{-8}$.

The design consists of $\{-1,0,1\}^3$ excluding the eight corners. The sum of absolute entries of the monomial matrix pseudoinverse is $99/7$, checked by integer multiplication. Least squares reproduces quadratics. Applying the prediction operator to the residual and adding the original remainder bounds branch error by $(1+99/7)r_g$. For branch tolerances $\epsilon_g$ the four paths of each type give
\begin{equation}
 b=4(1+0.05\sqrt3)(\epsilon_H+\epsilon_L).
\end{equation}
For the tighter bound take $\epsilon_g$ equal to $r_g$ plus the largest, over clock triples, sum of absolute discrepancies between fitted and Taylor coefficients. The sums are below $1.417\times10^{-8}$ and $5.211\times10^{-9}$ for $H,L$. Spectral quantities use floating-point evaluation.

On eight previous and sixteen new simulated devices the summed local residual ranges gave TV ceilings below $0.00024\%$. Discarding quadratic terms gave ceilings up to $0.314\%$. All bounds are conditional on the specified electronic and disorder model.

\section{Loop degree, vortex charge and uniqueness of the decoder}\label{supplement:app:map}
\subsection{From the lattice to a circle map}
Let $G$ be the nearest-neighbor graph of the periodic array, with each edge realized as a unit interval. A vertex assignment alone gives no continuous path between successive phases. We extend $z_i=\exp(2\pi i a_i)$ to an oriented edge $e=(i,j)$ by
\begin{equation}
 f_e(\lambda)=\exp[2\pi i(a_i+\lambda\beta_{ij})],\qquad
 0\le\lambda\le1,\qquad
 \beta_{ij}=a_j-a_i-m_{ij},\quad m_{ij}\in\mathbb Z .
\end{equation}
On a forward edge $m_{ij}=\lfloor a_j-a_i+1/2\rfloor$. Set $m_{ji}=-m_{ij}$ on its reverse. This gives the shorter arc uniquely away from antipodal endpoints and makes the reversed interpolation trace the same arc backwards. For a closed walk $C$, glue these paths in order. Starting at any lift of its first phase in $\mathbb R$, the endpoint of the lift differs from the starting point by
\begin{equation}
 W(C)=\sum_{e\in C}\beta_e=-\sum_{e\in C}m_e .
\end{equation}
This is the degree of the circle map obtained by traversing $C$. Changing a representative $a_i$ by an integer changes the adjacent $m_e$ by a discrete gradient and leaves the sum invariant. A common rotation leaves every bond unchanged. In a continuous deformation of the vertex phases avoiding antipodal neighbors on $C$, the shorter arcs vary continuously. Their sum is an integer and therefore constant. This homotopy statement concerns the interpolated $S^1$ field. It does not assert a nontrivial fundamental group for a finite set of clock values. A discrete update can change $W$ by crossing the branch cut between successive configurations.

For the oriented boundary of a region $R$ made of lattice faces, interior bonds cancel in pairs. In particular,
\begin{equation}
 W(\partial R)=\sum_{c\subset R}v_c,\qquad v_c=W(\partial c).
\end{equation}
A nonzero $v_c$ obstructs a continuous extension over the filled face with values in $S^1$. For example, the four successive angles $0,\pi/2,\pi,3\pi/2$ give four positive quarter turns and $v_c=1$. Traversing the same loop backwards gives $-1$. At an antipodal edge, changing the chosen half turn by one turn changes the assigned degree. This is the reason for excluding ties in the orientation experiment.

On the torus, a closed cycle decomposes into integer multiples of the two reference cycles plus a sum of oriented face boundaries. Neutrality makes the result independent of adding the whole torus to that sum. In the vortex-free sector the face maps extend across the cells, and the two periods specify the homotopy class of the resulting map $T^2\to S^1$. In a charged configuration we retain the reference paths. Translating a loop across a strip changes its winding by the signed charge of the strip with the corresponding boundary orientation.

\subsection{Inverting the compact coordinates}

Let $X=e^{ik_x}-1$, $Y=e^{ik_y}-1$ for allowed lattice momenta, and $N=|X|^2+|Y|^2$. For $N>0$ the decomposition used in Eq.~\eqref{supplement:eq:decode} is
\begin{align}
 \widehat\psi&=(X^*\widehat\beta_x+Y^*\widehat\beta_y)/N,\nonumber\\
 (\widehat A_x,\widehat A_y)&=(-Y^*,X^*)\widehat v/N .
\end{align}
The two vectors $(X,Y)$ and $(-Y^*,X^*)$ are orthogonal and span the nonzero mode. The constant part of $\psi$ is fixed to zero. Add constants to the two components of $A$ so their reference loop sums equal $w_x,w_y$. Each constant is unique because a loop contains $L$ bonds. The zero mode of $v$ vanishes by neutrality.

Conversely take a clock origin, Hermitian Fourier amplitudes, neutral integer charges, and integer periods. Keep only tuples for which $D\psi+A$ is principal and the decoded sites lie on the grid. Any closed path has integral circulation, being a combination of plaquette loops and the two reference cycles. Thus the integrated field has the specified bonds after wrapping. Recovering the curl, periods, Fourier amplitudes, and origin returns precisely the original tuple. The restricted counting measure consequently has unit multiplicity. For even $q$ the oriented tie convention fixes a decoder coordinate even on an ambiguous face. The circulation readout omits such faces.

\section{Contractions and numerical checks}\label{supplement:app:checks}
For consecutive rows $\vd n,\vd m$ define a row transfer matrix $M_y$ by multiplying $\exp(-s_c)$ over the four cells between them. Then $Z=\mathrm{tr}\prod_y M_y$. Setting a row-pair weight to zero whenever one face has nonzero curl enforces $V$. Restricting the row indices to a period $j$ gives $Z_j$. The zero-charge constraint conserves that period, and $Z_{-1}=Z_1$ by phase reversal. Hence
\begin{equation}
 p=(Z_0+2Z_1)/Z,\qquad \od_x=2Z_1/Z_0 .
\end{equation}
Inserting a local observable into one row gives its conditional mean. Rotation gives the other winding direction. The trace includes all configurations, including the overall clock origin. A discrete Fourier transform in the common clock shift reduces $q^4$ row states to $q$ blocks of dimension $q^3$. This is an exact tensor network contraction without bond truncation.

At $q=7$ we also formed the unreduced $2401\times2401$ transfer matrices for both matched neural changes, the microscopic target, and the uniform odds fit. For these uniform, reflection-symmetric weights $\mathrm{tr}\,M^4=\|M^2\|_F^2$. The maximum relative discrepancy in $Z,p,\od_x$ against the block calculation was below $3\times10^{-14}$. For the five-row check we independently formed all row pairs, evaluated $\mathrm{tr}(M^4M)$ with the appropriate restrictions, and inserted the difference in row action for the full divergence. The largest absolute discrepancy in the two log probabilities, two log odds and divergence from the spectral results was below $10^{-13}$.

For longer strips we use $\mathrm{tr}(M^H)=\sum_i\lambda_i^H$, scaling each spectrum by its largest eigenvalue before exponentiation. Let $K$ be $M$ for $P_4$ multiplied elementwise by the difference $s_2-s_4$ on one face of a pair of rows. Its expectation is $\mathrm{tr}(KM^{H-1})/\mathrm{tr}(M^H)$. Multiplication by $4H$ gives the mean action difference for Eq.~\eqref{supplement:eq:loss} with $Q_*=P_4$ and candidate $P_2$. We also checked the trace against matrix powers at $H=4,6,10,18$ for $q=7$. The numerical tolerances concern fixed tables.

For Eq.~\eqref{supplement:eq:TV}, the likelihood ratio $L=\hat P_g/P_g$ has unit mean under $P_g$ and lies between $m$ and $M$, where $M/m\le e^{N_c\epsilon}$. Bounding $(L-1)_+$ by its secant gives $\mathrm{TV}\le(M-1)(1-m)/(M-m)$ for $M>m$. At fixed ratio the maximum occurs at $mM=1$, giving the stated bound. A constant ratio gives zero error.

For the microscopic array tables we sum the aligned-subtracted electronic kernel over 8192 positive fermionic Matsubara frequencies $\omega_n=(2n+1)\pi u$ in energy units. A ten-node Chebyshev interpolation in $\log_2\omega$ on each octave accelerates the sum. The separate curvature check uses the full Nambu calculation at 256, 1024 and 2048 frequencies. At the largest cutoff the smooth curvature is $1.298514420$ at A and $1.298514437$ at B. Agreement between the gates is a design condition within this model. It gives no bound on fabrication variability.

The training design uses a uniform sample without replacement from the nonzero symmetry representatives, with the retained indices included in the package. The design has rank 85. The relative least-squares cutoff is $10^{-12}$ and the splines use the not-a-knot convention. For the gate derivatives we used centered electronic offsets of $\pm0.025\,\ue$. The four-corner coefficients of $T_c$ at A and B are approximately $-6.18\times10^{-6}$ and $-3.07\times10^{-7}\,\ue^{-1}$ on the seven-angle grid. At A the Fisher fraction varies by less than $10^{-4}$ in absolute terms when the difference step is varied from $0.01$ to $0.05\,\ue$. For finite compensation we interpolated the cell tables in the gate offset, solved for the two mean curvatures and $a,b_y$ along the four constraint gradients, and checked both endpoints with fresh electronic tables.

\section{Validation of the constrained problem}
\label{supplement:app:validation}
\subsection{Response by direct row insertions}
The reference calculation block diagonalizes a row transfer with respect to global clock translations. The Fourier blocks have dimension $q^{L-1}$. For the covariance in Eq.~\eqref{supplement:eq:constraints} we differentiate the mean feature per cell by centered differences, using a coefficient step of $3\times10^{-5}$. We check this without differentiating or reducing the rows.

For $L=4$, use $M$ on all $7^4$ rows, and let $X_i$ be the centered sum of feature $i$ on a single row transition. Write $D_i=M\circ X_i$ for entrywise multiplication. The connected covariance per cell is
\begin{align}
 4Z C_{ij}={}&\operatorname{tr}[(M\circ X_i\circ X_j)M^3]\nonumber\\
 &+2\operatorname{tr}(D_i D_j M^2)
 +\operatorname{tr}(D_i M D_j M).
\end{align}
There are four equivalent starting rows. Reflection identifies the two neighboring insertions. Generating the square orbits from their representatives, we find maximum absolute differences $2.12\times10^{-7}$ for $C$ and $5.0\times10^{-14}$ for the two sector gradients. Retaining only the same-row insertion changes an entry of $C$ by $11.75$. For both signs of the two paths in Fig.~\ref{supplement:fig:match}, the independent calculation reproduces the constrained probabilities, all six labeled pair histograms and curvature at $t=\pm0.02$ to within $4\times10^{-14}$. For Eq.~\eqref{supplement:eq:chord}, five-point Gauss--Legendre integration along the leading chord gives relative coefficient error $2.1\times10^{-9}$ or less. Using $C(0)$ instead gives $3.56\times10^{-4}$.

On the $5\times5$ torus we use all row periods allowed by the principal differences. In particular, the probability of $|w_x|=2$ conditional on $V$ is $2.66\times10^{-12}$ in the reference model. The contraction includes this contribution explicitly. The baseline $p=0.580102$ and $\od_x=4.8520\times10^{-6}$ differ significantly from the smaller torus. Recalibrating the positive matched change leaves absolute errors below $10^{-13}$ in the log odds, log vortex-free probability, bond probabilities and curvatures.

\subsection{Fits and uncertainty}
The extensive observables are summed before standardization. For each training set and each readout, subtract the training mean and divide by the training standard deviation of each scalar predictor. Minimize mean logistic loss plus $10^{-5}\|\vd w\|^2/2$ with a free intercept. For the penalty comparison replace $10^{-5}$ by $10^{-3},10^{-2},10^{-1},1,10$. For the six residual scores we estimate the covariance once on both training classes combined, before standardization. The two-score plane comes from the reference contraction. PCA and the covariance-based discriminant use the independently reconstructed reference covariance. The first two principal components are the largest-variance directions.

The twelve directions are a deterministic test set in coefficient space. For each direction, fit and test randomness are crossed. The same twelve pairs of test chains are reused across all 16 fits for that direction. We separately resample the 16 training indices and twelve chain-pair indices with replacement inside each direction, with identical indices across methods. We average over the resulting Cartesian products and then over directions. The intervals use the $2.5$ and $97.5$ percentiles of $20\,000$ replicates. They describe a repeat of this design, without modeling a random choice of directions. A replicate never treats the 192 fit-by-chain entries as independent. For the size curve in Fig.~\ref{supplement:fig:compress}(d), 32 disjoint training sets have nested sample counts, with intervals across fits at each count and a fixed common test set. The control in Fig.~\ref{supplement:fig:compress}(e) uses ten angles, new training and test seeds, and the same replication counts as panel (b).

\subsection{Independent equilibrium samplers}
For the new comparisons we use two kernels. The first is a single-site conditional heat bath in four sublattices, formed from the product of the four incident face weights. We discard 4096 sweeps and keep one out of every 16 for 8192 more sweeps. There are 16 independent pairs of chains. Gaussian phase noise uses a common standard normal draw across the noise levels at each site in a snapshot. Noise-matched training uses the same underlying clean draws.

For a second kernel, fix a uniformly random clock reflection axis and assign a sign $\sigma_i$ to each site's orientation relative to that axis. Expand the log weight of each face as a Walsh polynomial in its four signs. Global reflection leaves only a constant, six products of two signs, and the product of all four. For each term with coefficient $K$ and sign product $\tau$, use
\begin{equation}
 e^{K\tau}=e^{-|K|}\left[1+
 (e^{2|K|}-1)\mathbf 1\{K\tau>0\}\right].
\end{equation}
An auxiliary edge is active with probability $1-e^{-2|K|}$ when the indicated condition holds. Join all sites in each active set, then flip each connected component with probability one half. Flipping all members of an even active set leaves its product invariant. The involution at fixed active edges gives a reversible move~\cite{edwards}. A four-site active edge permits skipping internal pair joins because they cannot change the connected components. For an isolated face at A, enumerating all seven-angle inputs and all activation sets gives a largest absolute detailed-balance error of $2.1\times10^{-17}$. Suppressing the four-site joins raises this error to $5.9\times10^{-7}$.

We discard 1024 reflection sweeps and retain every eighth configuration for 4096 sweeps. The starts cycle through aligned, independent, wound and alternating phases. We use twelve chain pairs for the transfer and direction tests and 16 for Table~\ref{supplement:tab:physical}. Within each chain pair the empirical AUC uses average ranks for ties after rounding to eight decimals. Fixed-fit intervals use the Student quantile across chain pairs. Neither these intervals nor split-chain diagnostics include model discrepancy. The largest conventional split-chain $\widehat R$ for the original twelve-feature score and comparison scores in the noise and resolution sweeps is below $1.003$. Agreement of both samplers checks ranking. We use contractions for the rare-event weights.

\subsection{Independent physical comparisons}
For a given stripe orientation the row matrices are products of the actual electronic face weights for the indicated gate assignments. The trace over four rows, with and without the no-vortex and period restrictions, gives the two odds and the sector probabilities. We also evaluate the trace using every clock row at the three displayed seven-angle gate pairs. The mean-action overlap uses the same calculation with the geometric mean of the two weights on each face.

In Table~\ref{supplement:tab:physical} the positive class is the unmodified junction. The cell contribution to the ideal ranking is $s_{\rm pair}-s_{\rm el}$. For its decomposition let $Y$ be the sum of all terms having a specified number of nonzero site indices in the discrete Fourier transform. In the finite clock group include the fourth index determined by zero total charge modulo $q$. Use the adjusted statistic
\begin{equation}
 Y-\Cov(Y,\vd F_P)\Cov(\vd F_P,\vd F_P)^{-1}\vd F_P
\end{equation}
with covariances evaluated in the best pair law. This test is model informed. The classification results do not assume that these coefficients could be inferred from a small set of laboratory samples.

\section{Controls when the bond constraints are lifted}
\label{supplement:app:old}
In this comparison only, we free all the bond marginals and vary one family of six coefficients at a time. The aim is to compare rates of control. It also supplies deliberately different alternatives for the test in Fig.~\ref{supplement:fig:compress}(f).
\begin{figure}[t]
\centering
\includegraphics[width=.97\textwidth]{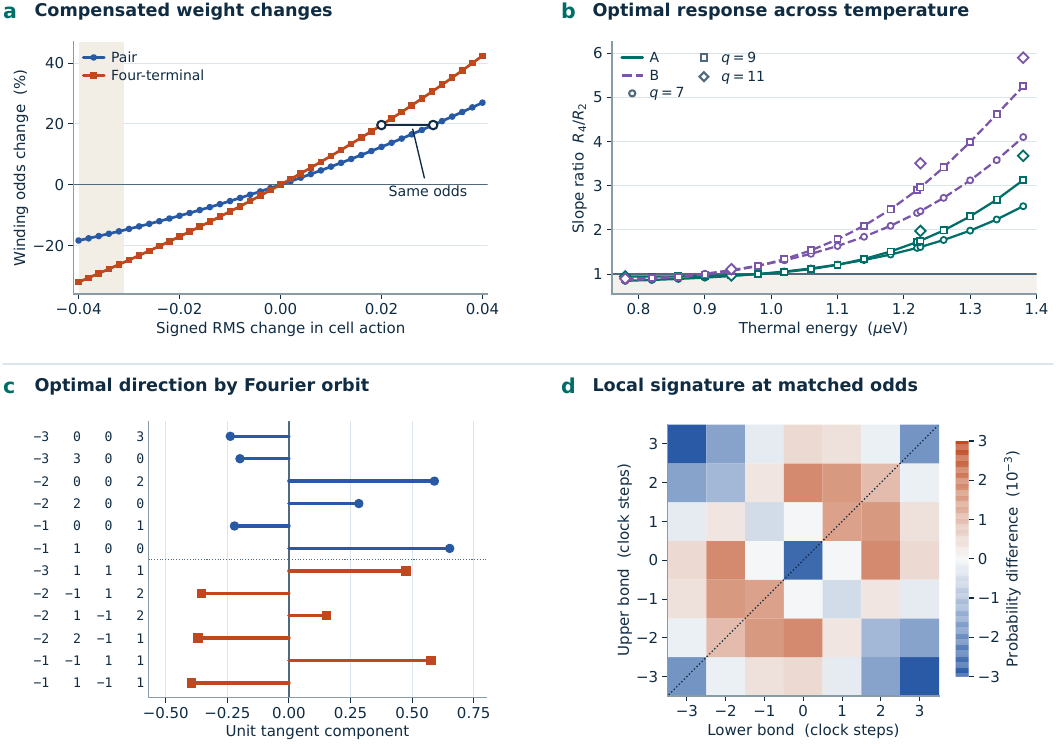}
\caption{\label{supplement:fig:sector}Controlling and distinguishing the learned fields. (a) The open circles mark equal odds at different RMS costs at A, $q=7$ and $u_0$. In the shaded range a four-terminal update lowers a clock configuration below the aligned one. (b) Reoptimized slope ratios for A and B at three resolutions. Diamonds denote separate $q=11$ calculations. (c) Components of the optimal unit direction at A, $u_0$ and $q=7$. Each row lists a representative frequency in terminal order. Blue and orange denote pair and four-terminal families. (d) Difference $P_4-P_2$ of joint probabilities for two horizontal bonds of one face at the matched points in (a). Both bonds point right. The diagonal marks equal twists.}
\end{figure}

\subsection{Compensation within one family}
These averages include smooth fluctuations in each sector. The optimal positive first-order change per unit RMS at fixed $a$ and Hessian is
\begin{equation}
 R=\|\Pi_{\mathcal N}\vd g_b\|_2,\qquad
 \mathcal N=\ker H\cap\vd g_a^\perp .
 \label{supplement:eq:proj}
\end{equation}
Here $\Pi$ is orthogonal projection. Cauchy--Schwarz gives the bound, attained by the normalized projected gradient $\vd e$. Let $\vd d$ be the normalized projection of $\vd g_a$ onto $\ker H$. We continue the displacement as
\begin{equation}
 \vd x(t)=t(\vd e\cos\alpha(t)+\vd d\sin\alpha(t)).
\end{equation}
Solving $[a(\vd x(t))-a(0)]/t=0$ by continuity at $t=0$ gives $\alpha(0)=0$. The angular derivative there is $\vd g_a\cdot\vd d\ne0$, so a compensating curve exists locally. Only its initial slope is optimized.

At A and $q=7$ the slopes are $5.664$ for pairs and $9.138$ for four terminals. At $t=0.02$ the increases in odds are $12.44\%$ and $19.65\%$, respectively [Fig.~\ref{supplement:fig:sector}(a)]. The latter moves $P(W_x\mid V)$ from $5.45306\times10^{-5}$ to $6.52468\times10^{-5}$. Thus the relative gain corresponds to about eleven additional winding configurations per million vortex-free draws. Across 41 amplitudes per family from $-0.04$ to $0.04$, the residual in $a$ stays below $10^{-12}$.

The ordering depends on thermal energy. Reoptimizing at each $u$ tests the local bound [Fig.~\ref{supplement:fig:sector}(b)]. Figure~\ref{supplement:fig:sector}(c) resolves the optimal changes into individual Fourier orbits. The pair slope is larger at the cold end. At $u_0$, the four-terminal to pair slope ratios at $q=7,9,11$ are $1.61,1.76,1.98$ at A and $2.42,2.96,3.51$ at B. The dependence on $q$ is appreciable. At A, equality of the slopes shifts from between $0.94$ and $0.98\,\ue$ to between $0.98$ and $1.02\,\ue$ on changing $q$ from 7 to 9.

\subsection{What two sector measurements determine}
The pair family has directions $\vd e,\vd d$ in which the Jacobian determinant of $(a,b_x)$ at A is $-46.85$ at the origin. The inverse function theorem therefore guarantees that sufficiently small changes of these two observables from the four-terminal family can also be realized by pair updates preserving curvature. On the four-site circumference the only possible periods are $0,\pm1$. Phase reversal gives equal probabilities for the two signs. Consequently the match includes each signed horizontal period within $V$.

There is a simple obstruction to extending the match to the entire law. Let $P_4$ and $P_2$ be the two deformed laws, and let $\mathrm{sd}_0$ denote standard deviation over all lattice configurations with uniform weight. Then
\begin{equation}
 \mathrm{sd}_0\!\left(\log\frac{P_4}{P_2}\right)
       \ \ge\ \sqrt{N_c}\,\|\vd x_4\|_2 .
 \label{supplement:eq:obstruction}
\end{equation}
The common action cancels, as do constants upon centering. A character with nonzero frequencies on all four corners is orthogonal to any function of two sites. On this torus distinct faces have distinct supports, so their four-site characters are mutually orthogonal across faces. Adding the squared norms proves Eq.~\eqref{supplement:eq:obstruction}. It even allows arbitrary pair functions in the competing update. This bound uses uniform weighting and makes no numerical assertion about the size of a Gibbs relative entropy.

For the four-terminal displacement of RMS $0.02000$, we found a pair displacement of RMS $0.030244$ with agreement in $a,b_x$ to $10^{-12}$. Both have $p=0.64893447$. The lower bound in Eq.~\eqref{supplement:eq:obstruction} is $0.08$, and direct contraction gives $\KL(P_4\Vert P_2)=0.02355$ nat per array. An observable that separates the laws is
\begin{equation}
 C_4=\avg{\cos(\phi_{\rm SW}+\phi_{\rm NE}
              -\phi_{\rm SE}-\phi_{\rm NW})}.
\end{equation}
It is $0.090741$ under $P_4$ and $0.092607$ under $P_2$. Adding this local correlation to the sector readout would distinguish this pair of candidate actions. A more informative readout records the joint histogram of $\phi_{\rm SE}-\phi_{\rm SW}$ and $\phi_{\rm NE}-\phi_{\rm NW}$, reduced to principal clock steps. Their difference enters $C_4$. Contracting the two one-face marginals and summing over the unmeasured phase difference gives the map in Fig.~\ref{supplement:fig:sector}(d). Its total variation distance is $0.02406$ and its divergence is $0.002629$ nat, about $11.16\%$ of the full divergence. These are single-face statistics. Shared phases prevent us from treating neighboring faces as independent draws.

\subsection{A change of geometry breaks the match}
\begin{figure}[t]
\centering
\includegraphics[width=.97\textwidth]{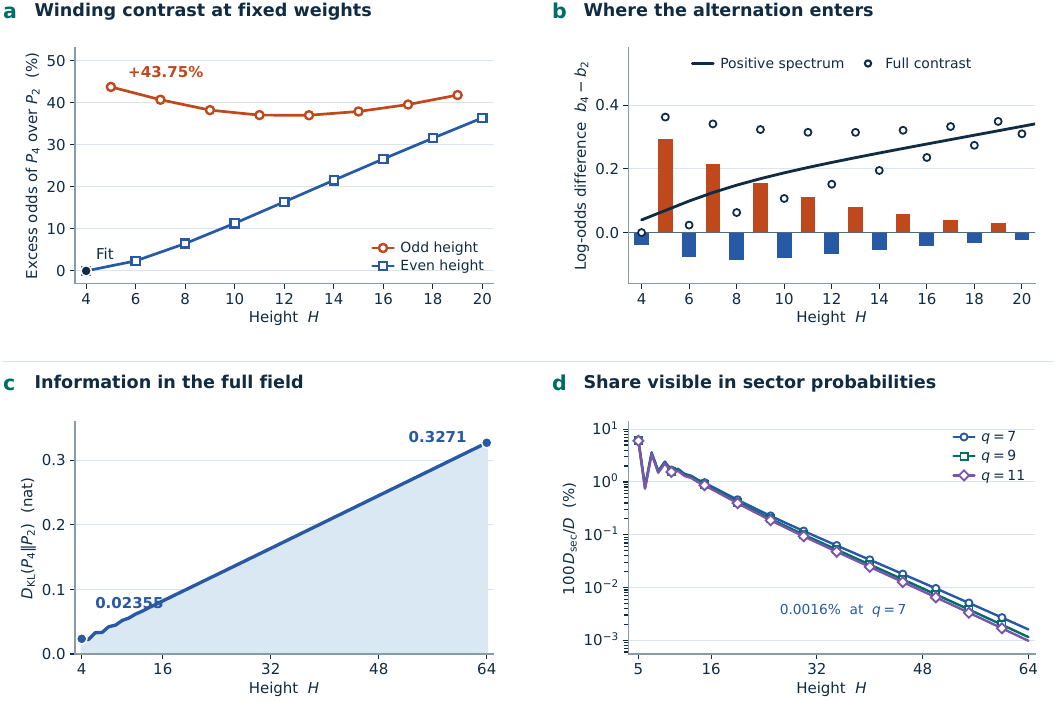}
\caption{\label{supplement:fig:strips}Testing the matched pair of laws on periodic $4\times H$ arrays. The horizontal winding loop always contains four bonds. (a) Relative excess of four-terminal over pair winding odds at $q=7$. The weights are calibrated only at $H=4$. (b) The line uses positive transfer eigenvalues. Bars give the additive correction to the log-odds contrast from including negative eigenvalues, and circles show the total. (c) Divergence of the full distributions at $q=7$. (d) Fraction of divergence seen by recording $V$ and then $W_x$ within $V$. The log axis starts at $H=5$ to exclude the zero at calibration. Panels (a),(b) resolve the first 17 heights. Panels (c),(d) extend the calculation to 64 rows.}
\end{figure}

Keep both displacements fixed in the dimensionless basis of Eq.~\eqref{supplement:eq:features}, with the orbit normalization used in Eq.~\eqref{supplement:eq:proj}. We vary the number of rows from 4 to 64, retaining the four-site circumference, periodic boundaries, and $u_0$. We repeat this calculation for $q=7,9,11$ without fitting again. These 183 finite tori test the dependence of the match on geometry and angular resolution.

At $q=7$ and $H=5$, $P_4(V)=0.635990$ while $P_2(V)=0.661086$. The odds are $1.43148\times10^{-6}$ and $9.95841\times10^{-7}$. The $43.75\%$ relative excess thus corresponds to fewer than half an additional event per million vortex-free samples. At $H=6$ it falls to $2.37\%$ and at $H=7$ it rises to $40.70\%$ [Fig.~\ref{supplement:fig:strips}(a)]. This parity dependence is reproducible in the spectral decomposition.

For each law and winding $j$, let $M_j$ be the row transfer matrix with $V$ imposed and period fixed to $j$. Reflection symmetry makes it real symmetric. With eigenvalues $\lambda_{j,k}$, define $L_{j,\pm}=\sum_{\pm\lambda_{j,k}>0}|\lambda_{j,k}|^H$. Then
\begin{equation}
 Z_j=L_{j,+}+(-1)^H L_{j,-},\qquad
 b_x=\log(2Z_1/Z_0).
\end{equation}
Writing $b_x^+=\log(2L_{1,+}/L_{0,+})$ separates a positive-spectrum reference from the correction due to negative eigenvalues. At $H=5$, the difference of $b_x^+$ between the two laws is $0.0694$. The correction adds $0.2935$ to give $0.3629$ [Fig.~\ref{supplement:fig:strips}(b)]. Keeping only positive eigenvalues is a diagnostic decomposition of the trace.

The sector readout captures a shrinking share of the discrepancy on long strips. Let $D_{\rm sec}$ be the divergence of the probabilities of $V^c$, $V\cap\overline W_x$, and $V\cap W_x$. At $q=7$ its share of the full divergence peaks at $6.22\%$ for $H=5$ among the sampled heights. By $H=64$ the full divergence reaches $0.3271$ nat, yet the share falls to $0.00160\%$ [Figs.~\ref{supplement:fig:strips}(c) and \ref{supplement:fig:strips}(d)]. At $q=9,11$ the maxima are $6.10\%$ and $6.03\%$, again at five rows. Vortex-free configurations become rare as the strip grows, and the readout groups all remaining fields into a single outcome. The circumference stays fixed throughout this comparison.

\section{Additional inference tests without fixed bonds}
\label{supplement:app:oldlearn}
\subsection{A controlled test with a known optimal ranking}

A correct ordering assigns the higher score to the snapshot from the second law. Two experiments use the same training and testing procedure. In the first, the negative and positive classes are the sector-matched $P_2$ and $P_4$, respectively. The second experiment uses the two uniform electronic settings A and B. Both use $u_0$. The first comparison concerns changes imposed on the neural action. The second compares distributions available in the electronic model.

For the sector-matched laws the configuration-dependent part of Eq.~\eqref{supplement:eq:oracle} is $(\vd x_2-\vd x_4)\cdot\vd F$. A linear readout of all twelve pooled features can therefore attain the optimal ranking in principle. For A and B we compute the reference from the full electronic tables. There is no assumption that the twelve coordinates suffice for the latter problem.

We fit logistic readouts to six pair features, six four-terminal features, and their union. Separate one-dimensional fits use the number of vortex pairs or the sum of the cosines entering $C_4$. The likelihood ranking uses no fitted parameters. The metric is the area under the receiver operating characteristic curve (AUC), the probability of a correct ordering with half credit for a tie~\cite{roc}. AUC is insensitive to the constant in Eq.~\eqref{supplement:eq:oracle}. Thus the same rule can be tested across volumes without fitting the normalizing constants. It does not test calibration of posterior probabilities at a new volume.

\begin{figure}[t]
\centering
\includegraphics[width=.96\textwidth]{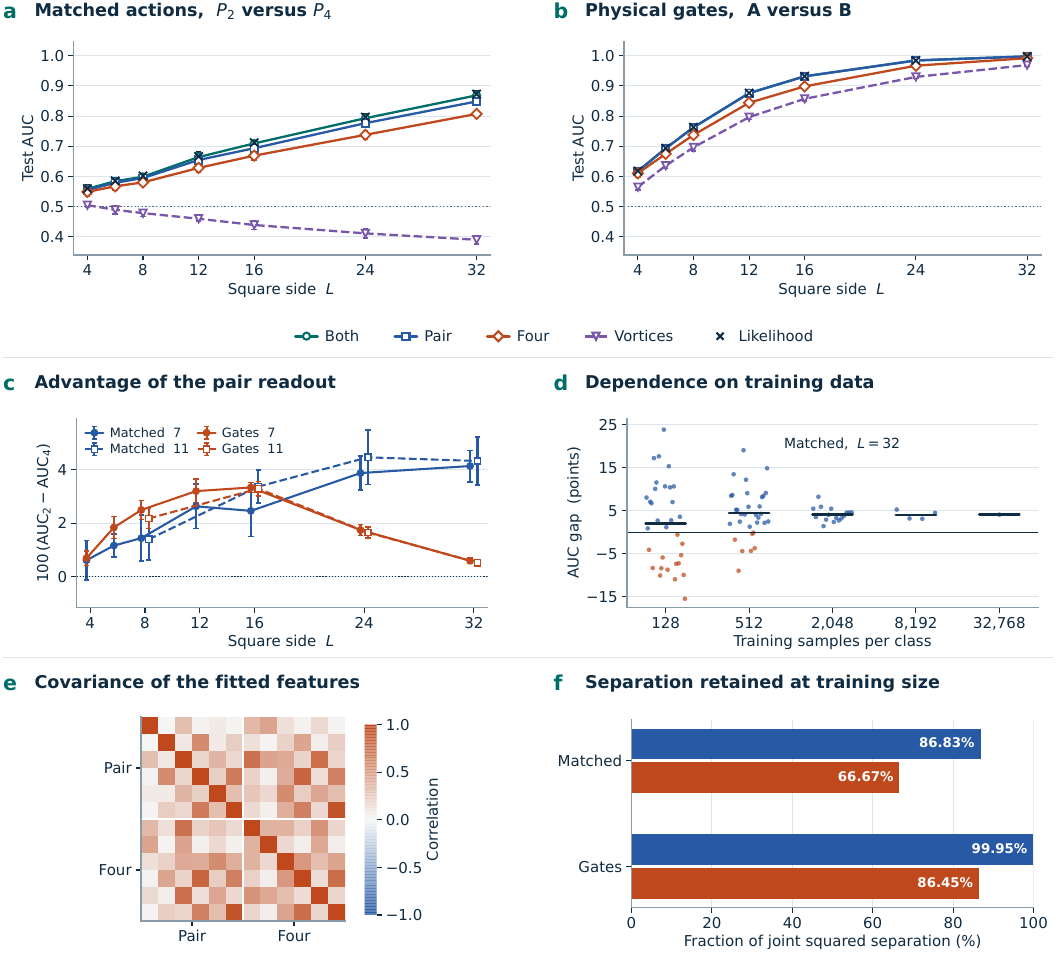}
\caption{\label{supplement:fig:learning}Inferring the source of an equilibrium configuration. (a),(b) Models trained on $4\times4$ samples are evaluated without refitting on $L\times L$ squares at $q=7$. Crosses show the likelihood ranking. (c) Pair minus four-terminal AUC in percentage points. Numbers in the legend give $q$. Bars in (a)--(c) are pointwise 95\% intervals over 12 independent pairs of chains at fixed learned weights. (d) Separate training subsets, evaluated on the same $32\times32$ test data. Black segments give means. (e) Correlation matrix from the pooled within-class covariance of the matched laws on the training torus. Features follow Fig.~\ref{supplement:fig:sector}(c). (f) Squared linear separation retained relative to the twelve-feature optimum. Blue denotes pair features and orange four-terminal features.}
\end{figure}

\subsection{Transfer to larger arrays}

Exact $4\times4$ contractions provide independent training examples at $q=7$. The fit uses class labels alone, with no winding labels, gate derivatives or action values. We freeze the weights and feature definitions and test on independent simulations at $L=4,6,8,12,16,24,32$ for $q=7$ and $L=8,16,24,32$ for $q=11$ (Appendix~\ref{supplement:app:sample}).

For the matched laws the three-class sector measurement has AUC $1/2$ on the training square, up to the matching tolerance. The joint readout attains $0.5597$ on independent test draws there, compared with $0.5612$ for the exact likelihood. On $32\times32$ squares, the joint score reaches $0.8684$ and the likelihood reaches $0.8726$ [Fig.~\ref{supplement:fig:learning}(a)]. A larger snapshot contains many more local observations. This increase in AUC does not imply that the per-cell discrepancy grows.

The pair readout reaches $0.8482$, compared with $0.8070$ for the four-terminal readout. The paired AUC difference is $0.0413\pm0.0059$ at $q=7$ and $0.0431\pm0.0089$ at $q=11$, with pointwise 95\% half-widths [Fig.~\ref{supplement:fig:learning}(c)]. The single-cosine fit reaches only $0.564$ at $q=7$. The vortex-count ranking falls to $0.391$. Its direction was learned on the small square and kept fixed, even when the ordering of this statistic reversed. A score below chance can still contain information.

For the electronic gates, the pair and joint scores give $0.99734$ and $0.99732$ at $L=32$, $q=7$ [Fig.~\ref{supplement:fig:learning}(b)]. The high AUC leaves little room for improvement. At $L=12$, before this saturation, the respective values are $0.8757$ and $0.8757$. The added four-terminal features help most in the deliberately matched comparison. Accurate discrimination of the two gate settings alone would be weak evidence for identifying the interaction that generated the field.

The ranking of equal-size readouts also depends on training data. At 128 examples per class, independent fits give both signs of the pair advantage on the matched task. At 2048 examples per class all 16 disjoint fits give a positive gap, ranging from $0.0144$ to $0.0827$ on the same test set [Fig.~\ref{supplement:fig:learning}(d)]. These are conditional comparisons, with no claim of a universal sample threshold.

\subsection{Control and readout favor different directions}

The control problem in Eq.~\eqref{supplement:eq:proj} projects a derivative of a rare-event log odds under two constraints. A linear discriminator exploits differences in typical fluctuations. For feature set $I$, let $\vd m_I$ be the difference between the two mean feature vectors and let $C_I$ be the arithmetic mean of the two within-class covariances. For a linear readout $\vd v$ the largest squared difference of means in units of within-class variance is
\begin{equation}
 J_I=\max_{\vd v\ne0}
 \frac{(\vd v^{\mathsf T}\vd m_I)^2}{\vd v^{\mathsf T}C_I\vd v}
 =\vd m_I^{\mathsf T}C_I^{-1}\vd m_I.
 \label{supplement:eq:sep}
\end{equation}
Cauchy--Schwarz in whitened coordinates gives equality for $\vd v\propto C_I^{-1}\vd m_I$. All matrices in this calculation are positive definite. Equation~\eqref{supplement:eq:sep} describes population moments independently of logistic fitting. It makes no Gaussian approximation or identification of $J_I$ with AUC.

The orthogonality of Fourier modes under uniform phases does not imply independence under the Gibbs measure. For the matched comparison, interpolate the action by $S_\tau=S_2+\tau(S_4-S_2)$. Differentiating its finite partition sum gives the exponential-family response~\cite{expo}
\begin{equation}
 \vd m=\int_0^1\Cov_\tau(\vd F,\vd F)
                  (\vd x_2-\vd x_4)\,d\tau .
\end{equation}
Thus each block can respond to both changes through cross correlations [Fig.~\ref{supplement:fig:learning}(e)]. The two displacements also have different amplitudes because they were matched on observables. A readout comparison for this specific alternative cannot establish a general ordering of architectures.

On the $4\times4$ square the matched problem gives $J_{\rm all}=0.04739$. The pair and four-terminal blocks retain $86.83\%$ and $66.67\%$ of it, respectively. For the electronic comparison the corresponding fractions are $99.95\%$ and $86.45\%$ [Fig.~\ref{supplement:fig:learning}(f)]. These fractions overlap because the two blocks can carry common information. The result explains how the pair block can be a sensitive detector while the four-terminal block is a more efficient control at equal RMS.

\section{Implementing a target with physical gates}
\subsection{Full fields and sector probabilities}
We now switch to electronic cell tables. Denote by $\delta_4$ the previously selected four-terminal change at $t=0.02$, and define the target $Q_*$ by adding $\delta_4$ to \emph{microscopic} A on every cell. This keeps neural interpolation error out of the physical comparison. At $q=7$, $Q_*$ has $p_*=0.64893592$ and $\od_*=6.525058\times10^{-5}$. For a gate program $\vd g$ the exact forward loss is
\begin{equation}
 D=\KL(Q_*\Vert P_{\vd g})=
 \log\frac{Z_{\vd g}}{Z_*}+\avg{S_{\vd g}-S_*}_* .
 \label{supplement:eq:loss}
\end{equation}
All logarithms are natural. A measurement of $V$ and, when $V$ occurs, $W_x$, gives a class $C$ with probabilities
\begin{equation}
 \vd r=\left(1-p,\ \frac{p}{1+\od_x},\
                       \frac{p\od_x}{1+\od_x}\right).
\end{equation}
Factoring each probability into its class weight and conditional distribution yields
\begin{align}
 D&=D_{\rm sec}+D_{\rm within},\nonumber\\
 D_{\rm sec}&=\KL(\vd r_*\Vert\vd r_{\vd g}),\nonumber\\
 D_{\rm within}&=\sum_c r_{*,c}
 \KL\!\left(Q_*(\cdot\mid C=c)\Vert P_{\vd g}(\cdot\mid C=c)\right).
 \label{supplement:eq:chain}
\end{align}
The index $c$ here runs over the three classes. The second term measures the discrepancy invisible to the sector readout.

\begin{figure}[t]
\centering
\includegraphics[width=.97\textwidth]{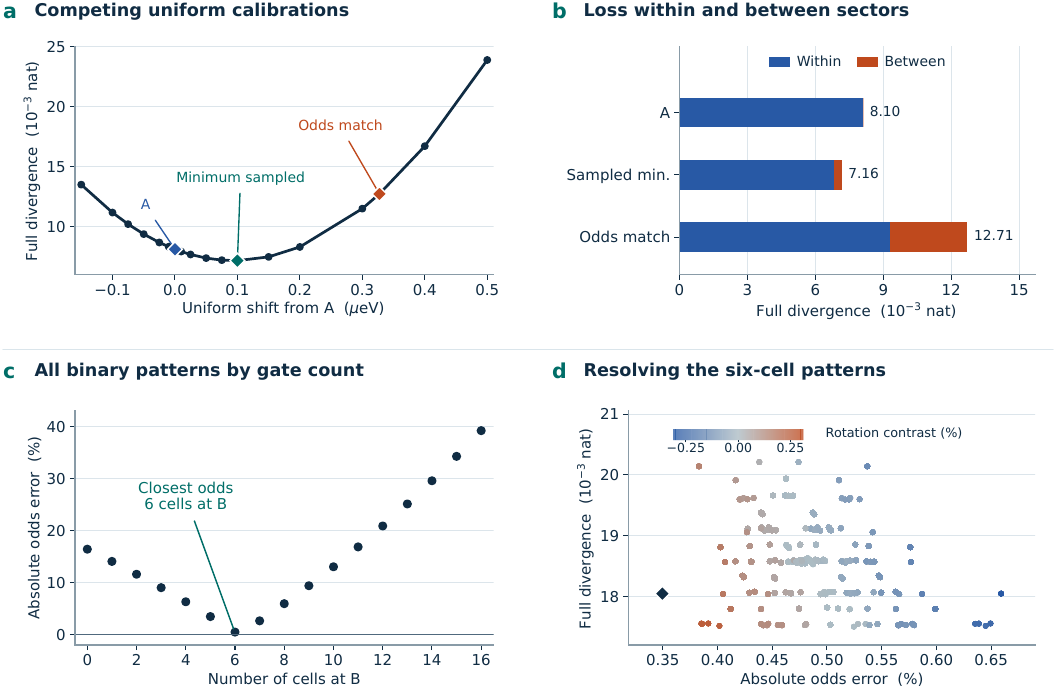}
\caption{\label{supplement:fig:info}Physical gate programs against the deformed microscopic target $Q_*$ at $q=7$. (a) The neighborhood of A includes different minima for the sampled full loss and the winding error. (b) Partition of the full loss by Eq.~\eqref{supplement:eq:chain}. The orange segment at A lies below the plotting resolution. (c) Mean absolute relative winding-odds error and minimum-to-maximum range at each B count. The spread is small on this scale. (d) All 8008 assignments with six B cells, including symmetry-related overlaps. Color gives $100[\od_x(g)/\od_x(g_{\rm rot})-1]$ for a quarter turn. The diamond marks a closest odds match.}
\end{figure}

At unshifted A, $D=0.008103$ nat, of which just $6.43\times10^{-7}$ nat is visible in the three probabilities. A large fractional change in a rare event can carry very little probability mass. Among 33 uniform offsets between $-3$ and $3\,\ue$ around A, the best sampled full loss is $0.007157$ nat at $+0.100\,\ue$. Here $D_{\rm sec}$ rises to $0.000318$ nat [Figs.~\ref{supplement:fig:info}(a) and \ref{supplement:fig:info}(b)]. The improvement occurs within classes.

Tuning instead to the $19.65\%$ winding enhancement requires $+0.327356\,\ue$. The log odds agree with the target within $10^{-7}$, but $p$ falls to $0.608795$. Smooth and alternating curvatures fall by $3.18\%$ and $1.80\%$. The full loss grows to $0.012715$ nat, a $57\%$ increase over A. The same gate offset increases the odds by $20.63\%$ and $21.51\%$ at $q=9$ and 11. These are transfer tests of the fixed setting.

For a binary program with $n_B$ cells at B the mean in Eq.~\eqref{supplement:eq:loss} simplifies by translation invariance of $Q_*$. Writing $s_*=s_A+\delta_4$, it equals
\begin{equation}
 (16-n_B)\avg{s_A-s_*}_*+n_B\avg{s_B-s_*}_*,
 \label{supplement:eq:binary}
\end{equation}
where each average uses a single cell. The arrangement enters $D$ only through the partition function. We evaluated both losses for all $2^{16}$ assignments [Figs.~\ref{supplement:fig:info}(c) and \ref{supplement:fig:info}(d)]. Uniform A uniquely minimizes both, with the next full loss at $0.008602$ nat. A closest match of the odds uses six B cells, giving $\od_x=6.50224\times10^{-5}$ and $p=0.608594$. Although the remaining relative odds error is only $0.35\%$, its full loss of $0.018046$ nat exceeds twice that at A. Among the 8008 six-B patterns, the relative odds error spans $0.350$--$0.659\%$ and the full loss spans $0.01750$--$0.02021$ nat. This search concerns the specified binary set. It leaves the global optimum over continuous gates open.

\subsection{The fraction accessible near a uniform gate}
The mismatch has a local geometric interpretation. Let $T_c=\partial_{g_c}s_{g_c}$ and $\Delta=\sum_c\delta_4$. The score of a gate in the probability model is $-T_c+\avg{T_c}$. Its Fisher matrix is $\Cov(T_c,T_d)$~\cite{fisher}. For an infinitesimal target change $\lambda\Delta$ and gate offsets $\vd z$, the second-order part of the divergence is
\begin{equation}
 D^{(2)}=\tfrac12\Var\!\left(\lambda\Delta-\vd z\cdot\vd T\right)
 \label{supplement:eq:fisher}
\end{equation}
under the undeformed law. This follows by expanding both log partition functions to second order.

The covariance is positive definite for the tabulated gate derivatives. Each $T_c$ contains a nonzero Fourier component at $(1,1,-1,-1)$ on its own face, absent from every other $T_d$. No nonzero linear combination is constant, and the finite Gibbs law has full support. At a uniform gate, translation leaves Eq.~\eqref{supplement:eq:fisher} invariant. Averaging $\vd z$ over translations cannot increase the convex loss, so the unique minimizing offset is uniform. The fraction of the target variance explained by \emph{all} gates to this order is therefore
\begin{equation}
 \rho^2=\frac{\Cov(\Delta,\sum_c T_c)^2}
 {\Var(\Delta)\Var(\sum_c T_c)} .
\end{equation}
At $q=7$ this fraction is $11.88\%$ at A and $4.38\%$ at B, applying the same $\Delta$ to each baseline. At $q=11$ it is $11.92\%$ and $4.39\%$. These percentages describe a tangent projection in the equilibrium measure. They cannot be read as a fraction of configurations that the device reproduces.

\section{Independent control of three observables}
\label{supplement:app:gates}
\begin{figure}[t]
\centering
\includegraphics[width=.97\textwidth]{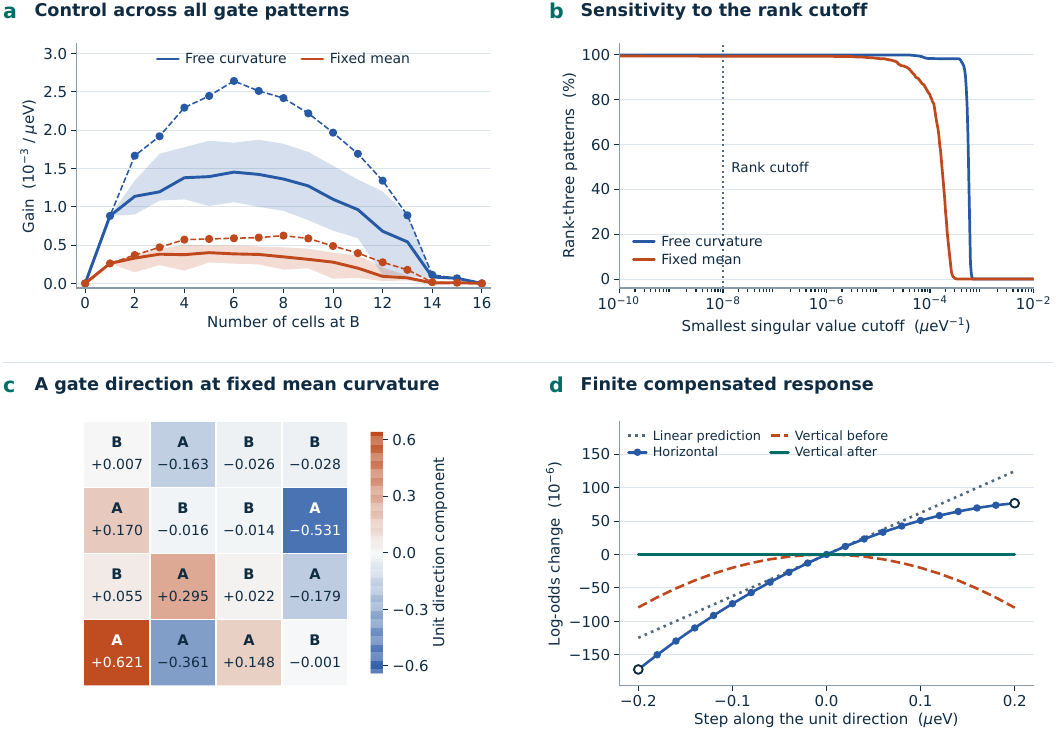}
\caption{\label{supplement:fig:gate}Independent gate control at seven angles. (a) Horizontal gain at fixed $a,b_y$ under two curvature constraints. Solid lines give medians, bands the 10th to 90th percentiles, and dashed lines the maxima over all placements at a fixed B count. (b) Fraction retaining rank three as the absolute singular-value threshold varies. (c) One maximizing pattern under fixed mean curvature. Each entry gives the gate and signed unit direction component. (d) Compensation along that direction at 21 amplitudes. Open circles are the electronic endpoint checks of the horizontal response.}
\end{figure}

There is a useful form of control even with purely discrete settings. Rotating a gate pattern through $90^\circ$ preserves $p$ by relabeling sites and exchanges the two winding odds. The largest horizontal contrast between rotated binary patterns occurs for stripes. At $q=7$, rotation increases $\od_x$ by $0.525\%$ at common $p=0.594612$. The absolute change of $P(W_x\mid V)$ is $3.62\times10^{-7}$. At $q=9$ and 11 the relative contrasts are $0.555\%$ and $0.577\%$.

For finer control, treat each binary assignment as the origin of 16 continuous gate offsets. Form the $3\times16$ Jacobian $J$ of $(a,b_x,b_y)$ using Eq.~\eqref{supplement:eq:grad} with individual $T_c$ in place of the extensive features. Translation makes all columns identical at a uniform setting. A patterned baseline can lift this restriction.

Let $\vd h_A'$ and $\vd h_B'$ be the two-component derivatives of the smooth and alternating curvatures. Their determinant is approximately $2.38\times10^{-4}\,\ue^{-2}$. The first-order condition for preserving the spatial mean of both curvatures is
\begin{equation}
 \vd h_A'\sum_{c\in A}z_c+\vd h_B'\sum_{c\in B}z_c=0 .
\end{equation}
It reduces to zero total offset within each occupied branch. We impose it by subtracting the branch mean of each Jacobian row. Preserving every cell curvature separately forces every offset to vanish.

\begin{table}[b]
\caption{\label{supplement:tab:ranks}Number of binary starting patterns at each numerical rank of the continuous response of $(a,b_x,b_y)$. The absolute singular-value threshold is $10^{-8}\,\ue^{-1}$.}
\begin{ruledtabular}
\begin{tabular}{lrrrr}
Curvature constraint & Rank 0 & Rank 1 & Rank 2 & Rank 3\\
\hline
None&0&2&54&65\,480\\
Both spatial means&40&80&280&65\,136\\
Every cell&65\,536&0&0&0\\
\end{tabular}
\end{ruledtabular}
\end{table}

Table~\ref{supplement:tab:ranks} shows that $65\,136$ starting points retain rank three under the mean constraints. The count is $65\,088$ at a stricter threshold of $10^{-6}\,\ue^{-1}$ [Fig.~\ref{supplement:fig:gate}(b)]. Rank answers a local question about independent output directions. A separate calculation determines their size. Projecting the horizontal row onto the null space of the other two rows gives a maximum norm of $0.002641\,\ue^{-1}$ across patterns. Including the mean constraints reduces this to $0.0006233\,\ue^{-1}$ [Fig.~\ref{supplement:fig:gate}(a)].

We chose one of 64 tied patterns and continued its unit direction with four compensating offsets [Figs.~\ref{supplement:fig:gate}(c) and \ref{supplement:fig:gate}(d)]. At a signed step of $-0.20\,\ue$ the corrected vector has norm $0.20465\,\ue$ and largest component $0.13125\,\ue$. Direct electronic evaluation gives $\Delta b_x=-1.7203\times10^{-4}$, or about $-0.0172\%$ in odds. The changes in $a$ and $b_y$ are below $10^{-10}$ in magnitude, and those in both mean curvatures are below $7\times10^{-9}$. Individual curvatures change by up to $1.30\%$. Reusing these offsets on the 11-angle grid gives $\Delta b_x=-1.9738\times10^{-4}$ and a residual $\Delta b_y=-4.10\times10^{-6}$. Compensation depends on angular resolution.

\begin{figure}[t]
\centering
\includegraphics[width=.98\textwidth]{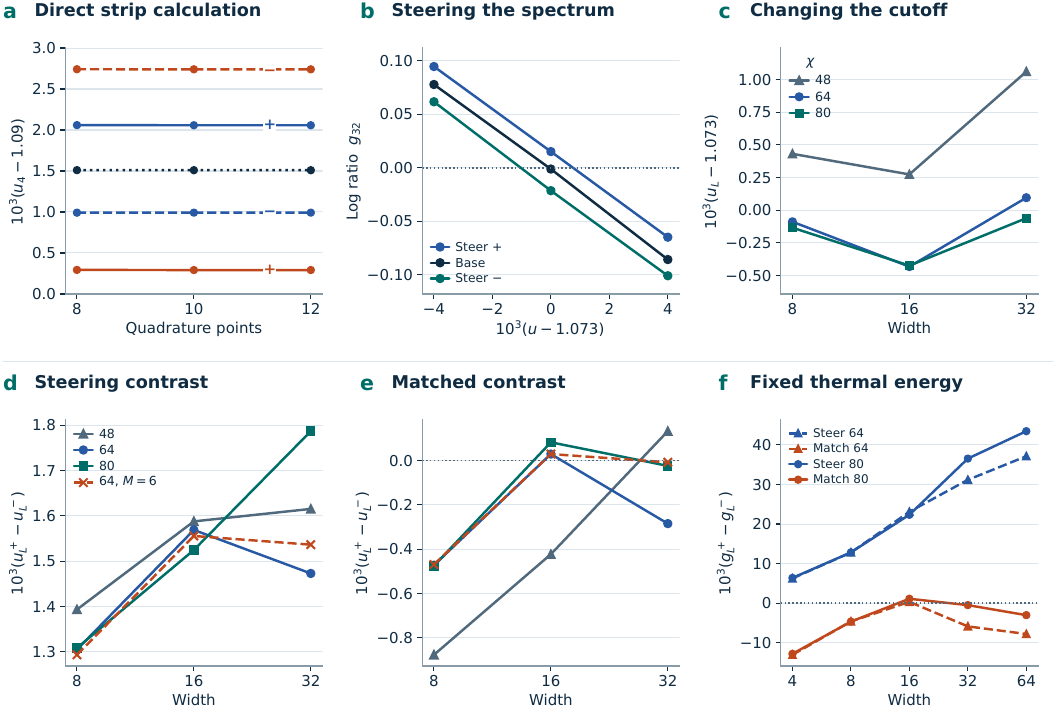}
\caption{\label{supplement:fig:levels}Finite-cylinder spectra. Thermal energies $u$ and crossings $u_L$ are expressed in $\ue$. (a) Independent width-four calculation on even grids. Blue and orange denote steering and matched changes, respectively. Solid and dashed curves give positive and negative amplitudes. The dotted line denotes the reference. (b) Raw log ratios near the width-32 crossing at retained dimension 80. (c) Unperturbed crossings versus width. (d),(e) Positive minus negative crossings at the same truncation. The legend numbers give the retained dimension. The current cutoff is eight unless indicated. (f) Direct log-ratio differences at fixed $u=1.073$ through width 64. These values require no interpolation.}
\end{figure}

\section{Sampling for the additional tests}\label{supplement:app:sample}
\subsection{Independent small-square training draws}
For a homogeneous system let $T$ be its unrestricted row matrix. Draw the first row $a$ with probability $(T^4)_{aa}/Z$. Given the previous row $b$, choose the next row $c$ with probability
\begin{equation}
  \frac{T_{bc}(T^k)_{ca}}{(T^{k+1})_{ba}},\qquad k=3,2,1.
\end{equation}
Here $b=a$ at the first step. Cancellation of the conditional denominators leaves the Gibbs weight of the closed four-row configuration divided by $Z$. Independent uniforms give 40\,960 independent draws per class, split into 32\,768 training and 8192 test examples. For every task the feature sums are standardized on its training set. We minimize mean logistic loss plus $5\times10^{-6}\|\vd w\|^2$ by BFGS, leaving the intercept unpenalized. For transfer we express the fitted linear score in the original coordinates. Smaller training sets use disjoint blocks within each sample size, with $32,32,16,4,1$ blocks in ascending order in Fig.~\ref{supplement:fig:learning}(d). Blocks across sample sizes can overlap.

For the population calculation we contract the unrestricted transfer matrix to obtain first moments. For each feature $F_j$ we perturb the local action by $\pm h f_j$ and use $-\partial_{x_j}\avg{F_i}=\Cov(F_i,F_j)$. We symmetrize the centered difference matrices and cancel the leading quadratic step error by combining $h=10^{-4}$ and $5\times10^{-5}$. The largest absolute entry change between steps is below $3.8\times10^{-5}$.

\subsection{Larger-square holdouts}
For each of the four laws and eleven $(q,L)$ choices, we simulate 12 independent chains. Each sweep visits four sublattices labeled by the parities of both coordinates. No two sites of the same sublattice lie on one face. At each site we sample one of $q$ angles with weight equal to the product of its four incident cell weights. Each conditional update preserves the joint law. Three chains each start aligned, random, uniformly twisted in clock steps, or alternating. After 1536 sweeps we retain one configuration every eight sweeps over 4096 further sweeps. Samples within a chain are correlated.

For each method we compute AUC separately for each of 12 independent positive and negative chain pairs, averaging ranks for ties. Scores are rounded to eight decimal places before ranking to suppress spurious differences from the order of floating-point summation. The reported interval is the mean plus or minus $t_{0.975,11}$ times the standard deviation across pairs divided by $\sqrt{12}$. Method comparisons use differences within the same pairs. This interval measures test sampling variability at fixed weights. It excludes training uncertainty, model error, and residual equilibration bias.

The largest conventional split-chain $\widehat R$ over both classes, tasks, sizes, and joint and likelihood scores is below $1.004$~\cite{gr,vehtari}. This diagnostic on the scores cannot ensure equilibration of individual rare sectors. At $L=4$ the chain and independent-sampling joint AUC values differ by less than $0.001$ on both tasks. All rare-sector probabilities reported for control are obtained by contraction.

\section{Response of the finite-cylinder spectrum}
\label{supplement:app:levels}
We extend the cosine functions from the seven-angle calibration to continuous phases and retain the signed four-site perturbations. As $u$ varies, we update the learned baseline with the original energy splines and hold the dimensionless perturbation fixed. The equalities imposed at calibration therefore need not persist at other temperatures.

Motivated by level spectroscopy~\cite{ueda}, we compare the leading eigenvalue in global charge two for periodic boundary conditions with the leading charge-zero eigenvalue after a $\pi$ twist around the cylinder. For width $L$ the blocked transfer advances $L/2$ rows. We use the diagnostic
\begin{equation}
 g_L=\log(\lambda_{2,0}/\lambda_{0,\pi}).
\end{equation}
The subscripts on $\lambda$ denote charge and twist, respectively. A zero is a finite-width crossing. The calculation uses no event mask for vortices.

We transform each Boltzmann factor on a 33-point grid per relative phase into a charge-conserving tensor. We split the face by charge sectors and block one direction at a time using higher-order tensor renormalization~\cite{hotrg}. A horizontal line crossing the seam carries $(-1)^k$ for integer current $k$. Two blocked tensors form one circumference. Diagonalization in a specified total vertical charge gives the leading eigenvalue. We vary the Fourier cutoff, initial split cap and retained bond dimension $\chi$. For the wider cylinders we report linear interpolation between adjacent evaluations of opposite sign.

At width four an independent calculation retains a whole row modulo global rotations. For even angular quadrature $Q$, summing the relative row shift $d$ with weight $\exp(4\pi i d/Q)$ selects charge two. Shifting the two arguments across the last face by $Q/2$ realizes the seam exactly. This even quadrature is confined to the spectral check. The odds calculations use odd grids. At $Q=12$ the unperturbed crossing is $1.091510\,\ue$. The positive and negative winding-matched changes give $1.090292$ and $1.092740\,\ue$. Omitting the seam leaves $g_4$ near $-1.1$ at these points. This comparison checks the twist convention and the existence of a spectral difference at short circumference.

At width 32 the positive minus negative crossing difference for the steering changes ranges from $1.47$ to $1.79$ in units of $10^{-3}\,\ue$ over four truncations [Fig.~\ref{supplement:fig:levels}]. For the two changes that matched winding on the calibration square, the corresponding range is $-0.285$ to $+0.133$ in the same units. The sign is unresolved. We use $(\chi,M,\chi_1)=(48,8,100),(64,6,80),(64,8,100),(80,8,100)$, where $M$ is the current cutoff and $\chi_1$ the initial split cap. For widths 8, 16 and 32 replacing adjacent linear interpolation by a quadratic through the nearest three points changes each crossing by less than $5.3\times 10^{-5}\,\ue$. This checks interpolation only. Tensor truncation contributes a separate uncertainty.

At width 64 and $u=1.073\,\ue$, the two steering changes give log-ratio differences $+0.03714$ and $+0.04348$ at $\chi=64,80$. For the winding-matched changes the differences are $-0.00782$ and $-0.00305$. These are shifts of a finite-width spectrum. A thermodynamic BKT estimate must separate the temperature dependence of the cell action from the tuning protocol and control the width and truncation limits.

\clearpage
\section{Acquisition schedules and driven controls}
\label{supplement:app:cost}
The frame count depends on temporal correlations and the grid of counts at which the training procedure is evaluated. In a separate coarse scan (Fig.~\ref{supplement:fig:grid}), the first passing counts per class are $1536$ and $6144$ for independent clock samples and $3072$ and $12288$ for continuous trajectories. These discrete ratios of four and the finer sustained-crossing estimate of $3.67$ in the main text describe different scans. Neither ratio is universal. The axis of the perturbation can be supplied to a one-dimensional fit in the first task. Its alignment with the optimal ranking changes when we rotate the perturbation.

\begin{figure}[!h]
\centering
\includegraphics[width=.98\textwidth,height=.61\textheight,keepaspectratio]{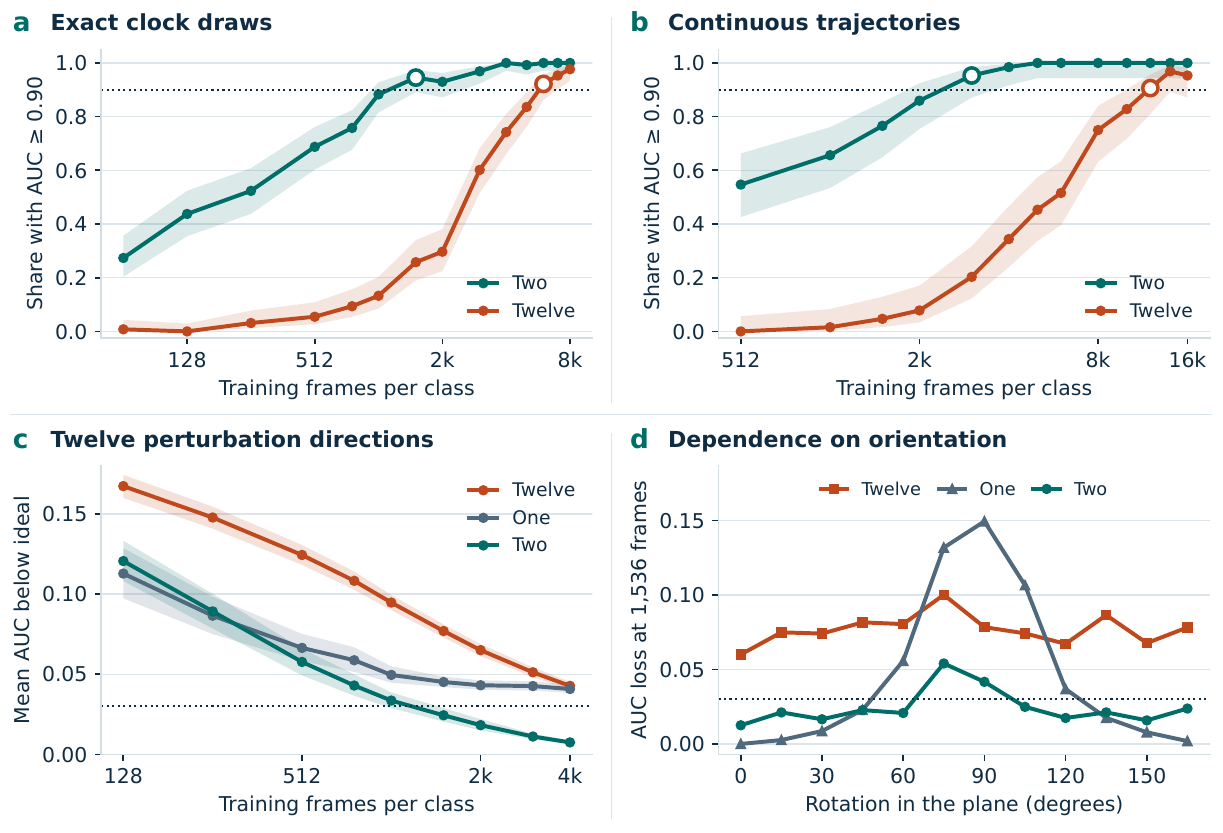}
\caption{\label{supplement:fig:grid}Training on clock and continuous fields. (a,b) Open centers mark grid crossings and shading shows pointwise Wilson intervals. (c,d) Rotating the perturbation through twelve directions on the two-dimensional plane changes the gap to the known likelihood on $32\times32$ arrays. Shading in (c) gives paired bootstrap intervals. The count unit k denotes 1024.}
\end{figure}

\clearpage
\subsection{Read cost and elapsed time}
For $m$ time units and $f$ recorded frames per class, assign $2(m e_{\rm idle}+f e_{\rm read})$ to acquisition. The first price is per elapsed unit and the second per read. After 128 units of relaxation the estimated net heat export of the 16-site sampler was $(-2.1\pm3.8)\times10^{-5}\,k_BT$ per unit time (one standard error). The bath supplies thermal noise while the shunts dissipate energy. Gross dissipation alone therefore gives an incorrect estimate of the external cost of equilibrium sampling.

On 128 fresh training pairs, unit spacing gave 127 passes for the two-score fit at 3072 frames per class and 120 passes for the full fit at 12288. Sampling every second unit gave 123 passes at 2048 and 119 at 8192, respectively. Spacing out measurements economizes on readout while increasing elapsed time (Fig.~\ref{supplement:fig:schedule}).

\begin{figure}[!h]
\centering
\includegraphics[width=.98\textwidth,height=.61\textheight,keepaspectratio]{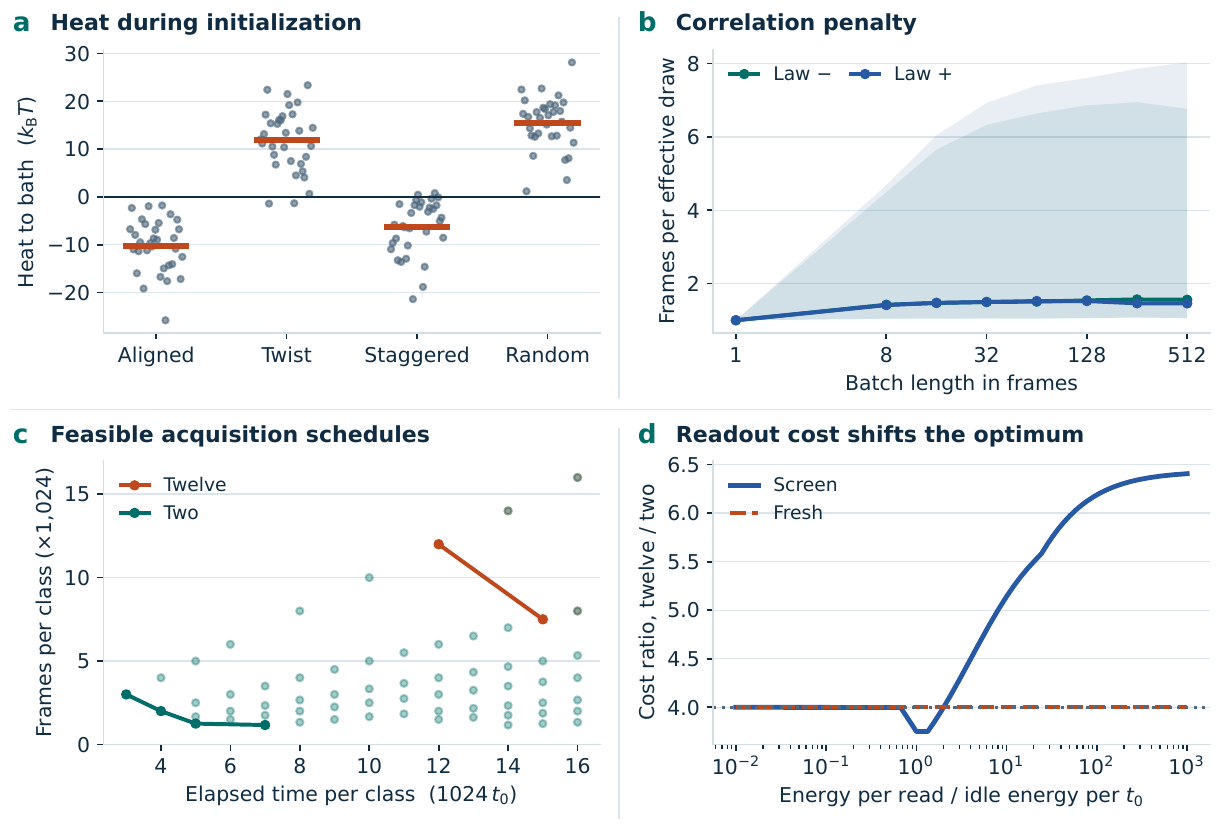}
\caption{\label{supplement:fig:schedule}Acquisition with a shunted sampler. (a) Warm-up heat by initial state, with a point per run. (b) Effective sampling cost for the likelihood score and the range over twelve features. (c,d) Schedules minimizing elapsed time, number of reads or their priced sum among passing settings. The comparison excludes warm-up, setup and fitting.}
\end{figure}

\clearpage
\subsection{A driven memory task}
We quantify memory under a drive by applying an independent random sign at each step. Two sites receive opposite drives for a duration $d$, followed by rest for $d$. The readout predicts whether the last two signs differ. We integrate work against unwrapped phase displacement for every bit. A quadratic readout on the full junction array reaches $75.42\%$ accuracy at mean work $2.701\,k_BT$ per bit. Two pair models reach similar values under the same drive (Fig.~\ref{supplement:fig:drive}). This comparison leaves the contribution of the four-terminal coupling unresolved.

\begin{figure}[!h]
\centering
\includegraphics[width=.98\textwidth,height=.61\textheight,keepaspectratio]{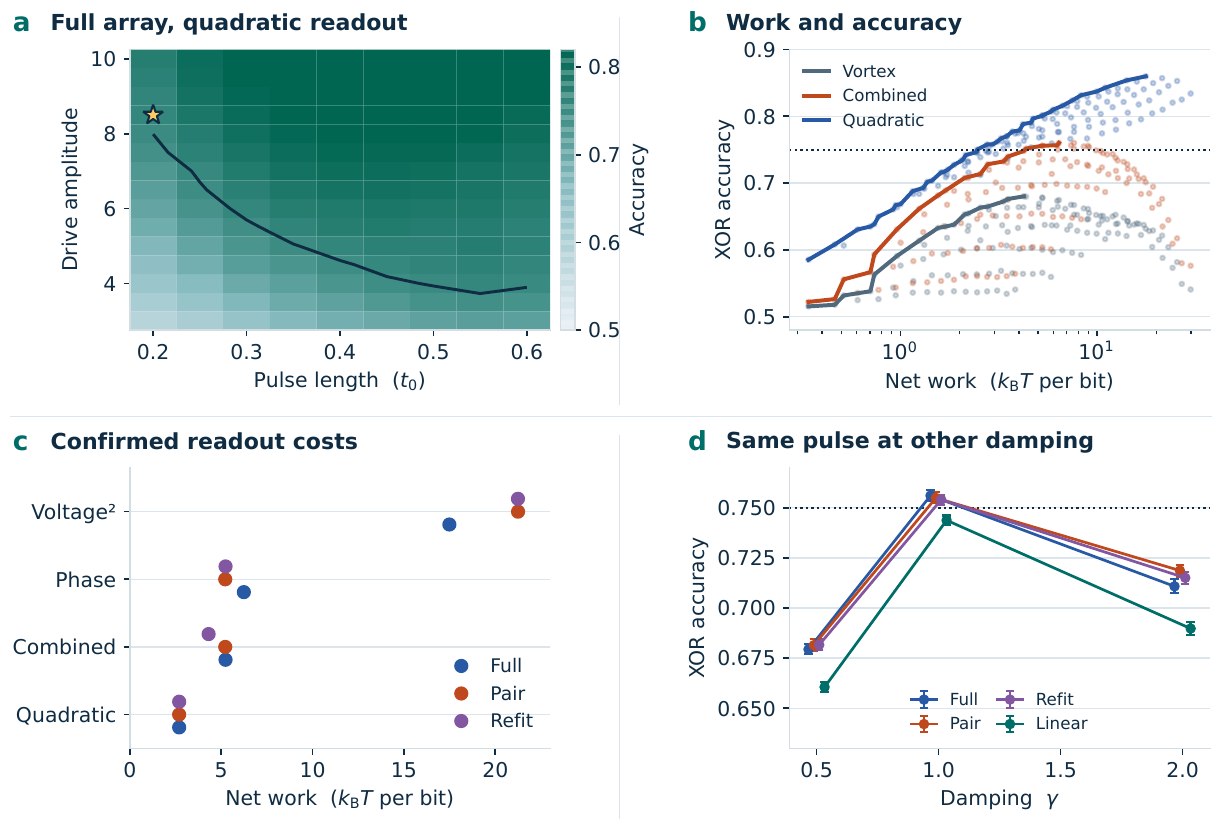}
\caption{\label{supplement:fig:drive}Predicting the exclusive OR of consecutive drive signs. (a) The star marks the selected drive. (b) Record accuracies as the work budget increases. (c) Settings whose lower confidence limit cleared 75\% on confirmation. (d) Damping sensitivity at fixed amplitude 8.5 and duration 0.20. Error bars show pointwise 95\% intervals over 24 fits.}
\end{figure}

\clearpage
\subsection{Memory from a linear shunt}
Even with the Josephson potential removed, the differential voltage retains a decaying sum of earlier drive signs. Adjacent opposite signs partially cancel. A threshold on voltage magnitude therefore uses a nonlinear decision at the receiver. For damping $\gamma$ and dimensionless amplitude $A$, integrating the linear response over the driven interval gives mean work
\begin{equation}
 \frac{\langle W\rangle}{k_BT}=\frac{2A^2}{\gamma^2}
 (\gamma d-1+e^{-\gamma d}).
\end{equation}
For short pulses this tends to $A^2d^2$ at leading order. The linear circuit reached $75.58\%$ at $2.40\,k_BT$ with a learned threshold (Fig.~\ref{supplement:fig:linear}). These operating points come from finite searches with different receivers.

\begin{figure}[!h]
\centering
\includegraphics[width=.98\textwidth,height=.61\textheight,keepaspectratio]{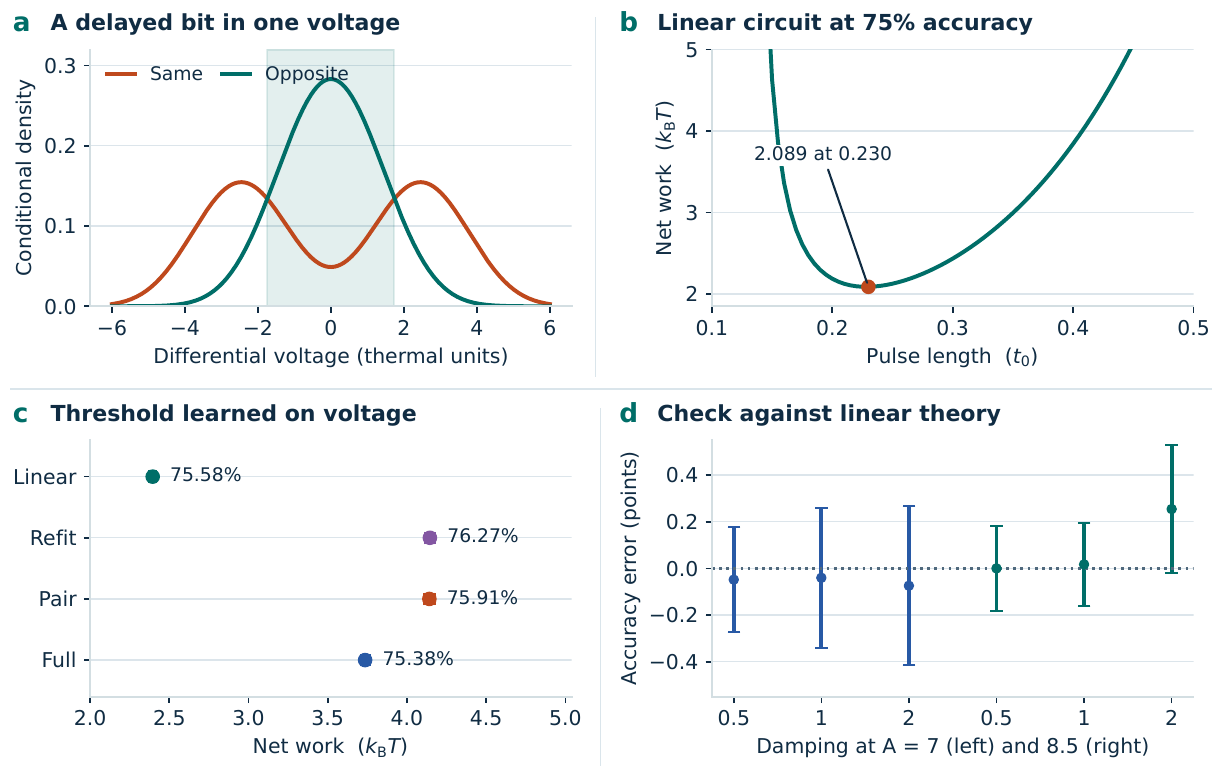}
\caption{\label{supplement:fig:linear}Linear circuit control. (a,b) Decision region for opposite signs and work at the selected setting. (c) Independent confirmations with a fitted threshold. (d) Accuracy relative to population regression on squared voltage, in percentage points. Bars show 95\% intervals over 24 fits.}
\end{figure}

\clearpage
\subsection{Translating work to an energy budget}
A cold load $Q$ at temperature $T$ requires at least $Q(300\,{\rm K}/T-1)$ of pumping work for rejection at 300 K. The right panel of Fig.~\ref{supplement:fig:costs} varies the multiplier of this reversible minimum and the room-temperature readout price. The left panel uses digital timing of the separate clock classification task. Frame generation after setup took $3.68\,\mu{\rm s}$ and feature extraction $0.46\,\mu{\rm s}$. The observed differences in fitting time and frame count save about $59.3$ ms per task before reference construction. These timing and cooling examples address different workloads. Neither supplies a measured system efficiency for an MTJJ device.

\begin{figure}[!h]
\centering
\includegraphics[width=.98\textwidth,height=.61\textheight,keepaspectratio]{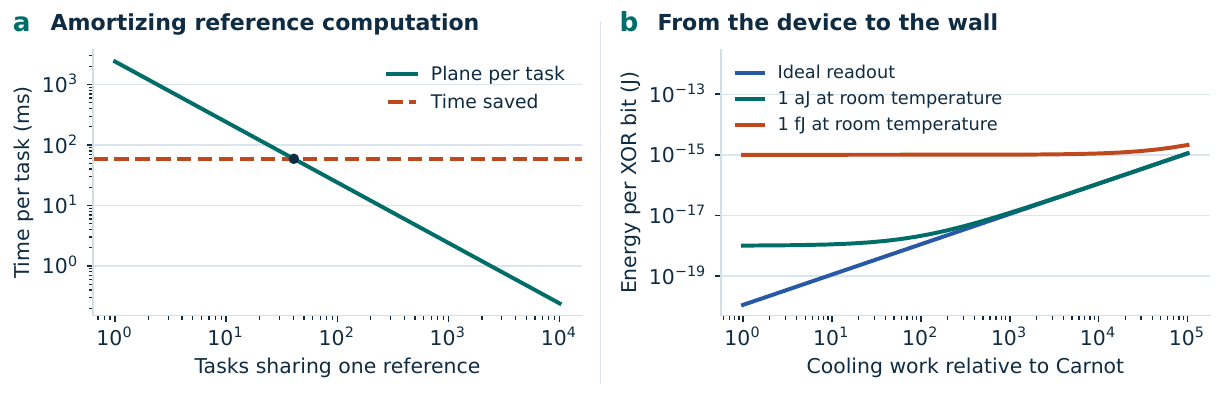}
\caption{\label{supplement:fig:costs}Two energy budgets. Left, amortizing the reference calculation at equal active power on the seven-angle task. Right, an illustrative driven array using $2.701\,k_BT$ per bit with lossless delivery, cooling and the indicated read prices. Allocated baseline power is excluded.}
\end{figure}

\clearpage
\section{Targeted generation and bounds for main Fig.~8}
\label{supplement:app:steering}

\subsection{Construction of the phase templates}\label{sm:templates}
On the torus let $b_y(x,0)=2\pi$ for $0\le x<8$, all other bond entries zero. Solve $\min_t\sum_\mu\|D_\mu t-b_\mu\|^2$ with zero mean. At nonzero momentum the solution is $\hat t=(e^{-ik_y}-1)\hat b_y/h$. The curl of the principal increments gives the two opposite endpoint charges. The smooth template is $a_s\cos(2\pi y/L)$ with amplitude chosen to match $|\langle e^{it}\rangle_{\rm sites}|$ before rounding. Discrete checks over 51 common phase offsets confirm the template charges. The assignment test minimizes the count of distances exceeding $d$ using periodic distances. An independent maximum bipartite matching check at $d=4$ agrees on all 294\,912 fields in the insertion and confirmation experiments.

\subsection{Intervention protocol and target distribution}
We test single-path gates A and B at $L=32$ with $17$ clock states. The crossing energies $k_BT_*$ are $1.073098$ and $0.953650\,\ue$, respectively. Main Fig.~8 tests prescribed statistics. Main Figs.~5--7 compare generators with thermal samples or with each other under a different intervention protocol.

Let $D$ be the minimum, over perfect matchings of opposite unit charges, of the longest periodic Euclidean link, with $D=0$ for an empty field. The controlled event is $B_4=\{D>4\}$. It is invariant under simultaneous reversal of all circulations. The binary readout theorem concerns the direction of a charge. Here we work with the full phase field.

We initialize the field with the learned gate A Fourier spectrum and apply twelve four-color heat-bath sweeps. The controller chooses one intervention. We apply three further sweeps and retain the output. In order, the ten choices are no change, three axial waves of amplitudes $0.5,0.85,1.25$ radians, four dipole templates with string lengths $3,4,6,8$ lattice spacings, and two waves of amplitudes $1.65,2.10$ radians. Each wave spans one period across the array. Each dipole uses the projection above with the corresponding string length. We draw a uniform translation, sign and axis exchange and use a common uniform rounding offset on $[0,1)$ in clock units before taking the floor modulo 17. The string length specifies the input perturbation. We measure $D$ on the final field.

A training row shares the initial field, placement, sign, rounding offset and final thermal uniforms across all ten actions. There are $6144$ independent rows at gate A. Define $F_*$ from the final $M$ values with action weights
\begin{align*}
 &(0.08,0.05,0.20,0.15,0,\\[-2pt]
 &\hspace{2em}0.05,0.10,0.30,0.06,0.01).
\end{align*}
Sort the values and interpolate linearly in cumulative weight evaluated at each mass midpoint. Give equal mass to the 5000 quantiles at $(j+1/2)/5000$ for $0\le j<5000$. At the midpoint $t$ between the two central quantiles, $F_*(t^-)=1/2$. All bounds condition on this reference. Exploratory runs at both gates informed the tasks, parameter ranges and tolerances. The four primary policies use only A for fitting. Gate B tests transfer of the frozen fit within a previously explored setting.

\subsection{Policy and training}
The controller uses eight features after sweep twelve. Four describe the current field, namely $M$, the total and maximum powers in the four lowest nonzero axial Fourier modes of $e^{i\theta}$, and the density of positive charges. Four more give $M$ after trial additions of waves of amplitudes $0.85,1.25$ and dipoles of lengths $6,8$ at the proposed placement. The trials share the rounding offset of the chosen action and use no noise from the final three sweeps. We standardize each feature with its training mean and standard deviation and clip it to $[-4,4]$.

Each corner policy maps these features to ten tanh units and then to ten softmax probabilities. The affine control drops the hidden layer. Let $p=P(M<t)$, let $r,s$ denote the two requested rates, and write
\begin{align}
 g_1 &=2[P(B_4,M<t)-rp],\\
 g_2 &=2[P(B_4,M\ge t)-s(1-p)].
\end{align}
Write $e_j=F(x_j)-F_*(x_j)$ on the grid comprising $t$ and reference points with zero-based indices $49,149,\ldots,4949$. The loss for weights and biases $\theta_{\rm net}$ is
\begin{align}
 {\cal L}=\tfrac12\big[&\tfrac1{51}\textstyle\sum_j e_j^2+0.25e_t^2
  +0.40(g_1^2+g_2^2)\nonumber\\
 &+10^{-6}\|\theta_{\rm net}\|_2^2\big],
\end{align}
where $e_t$ denotes the grid error at the split. Compute expectations over the ten actions with the policy probabilities for each row. We fit by L-BFGS-B for up to 80 iterations. Initial neural parameters are independent centered Gaussians of standard deviation $0.18$ and the affine fit starts at zero. A linear program selects fixed probabilities minimizing the largest absolute component of $z=(e_1,\ldots,e_{51},g_1,g_2)$ on the training rows. This generates the comparison grid in main Fig.~8(a).

\subsection{Fresh draws and simultaneous inference}
Each fresh input yields one action per request. We share noise across requests to pair the comparisons. The controller sees only the input features and uses independent randomization to select an action before the final updates. We replayed 2048 outputs using only the selected action, recomputed circulation from directed complex phase ratios and tested matching by bipartite graph search. Every event label agreed. Direct substitution into the cell energies provided an independent check of one update sweep at every setting.

\begin{table}[t]
\caption{\label{supplement:tab:steer}Targeted generation at $L=32$ and $T/T_*=1$. Rates are percentages. The remaining columns are percentage points. The CDF gap and $\widehat\Delta$ are measured. The last two columns are simultaneous confidence bounds, rounded outward. Dashes denote requests outside the planned lower-bound comparison.}
\centering
\begin{tabular}{ccccrrrr}
\hline\hline
Gate&Requested $(r,s)$&Measured $r'$&Measured $s'$&CDF gap&$\widehat\Delta$&Neural upper&Fixed lower\\\hline
A&(16,9)&15.28&8.56&0.57&0.72&1.37&---\\
A&(16,23)&16.53&21.49&1.21&1.51&2.25&3.96\\
A&(39,9)&39.27&8.94&1.01&1.01&1.77&3.66\\
A&(39,23)&38.75&22.04&0.86&0.96&1.71&---\\
B&(16,9)&16.14&9.33&1.17&1.17&1.93&---\\
B&(16,23)&17.34&21.68&1.89&1.89&2.65&3.79\\
B&(39,9)&39.61&9.07&2.16&2.16&2.93&3.87\\
B&(39,23)&39.77&22.77&1.28&1.28&2.05&---\\
\hline\hline
\end{tabular}
\end{table}

Table~\ref{supplement:tab:steer} uses $n=65\,536$ independent test rows per gate. Allocate $0.025/24$ to each of three intervals at each corner and gate. For the CDF gap add $\sqrt{\log(2/\alpha)/(2n)}$ to the empirical supremum at this $\alpha$, by the Dvoretzky--Kiefer--Wolfowitz inequality~\cite{steermassart}. For each conditional probability invert the binomial tails at $\alpha/2$ conditional on the observed group size~\cite{steercp}. Maximize the absolute discrepancy over each interval and take the largest of the three upper bounds. The planned tolerances are 4 pp at A and 5 pp at B. The remaining error probability 0.025 covers the lower bounds below. The family guarantee holds for the frozen training result and independent test rows, with no independence assumption between requests.

\subsection{Lower bound for the entire fixed-mixture family}
Write $z_a$ for the population vector of grid and group residuals obtained by selecting action $a$ on every field with the same random placement protocol. For fixed probabilities $\pi_a$, the residual is $\sum_a\pi_a z_a$. Use the A training rows to select a signed vector $q$ by maximizing $\min_a q^\top\widehat z_a^{\,\mathrm{train}}$ subject to $\|q\|_1\le1$, separately at $(0.16,0.23)$ and $(0.39,0.09)$. Freeze each $q$ before testing either gate.

For a single outcome replace the probabilities defining $z$ by indicators and retain the constants. Call the range of its scalar product with $q$ over $M\in[0,1]$ and both values of $\mathbf1_{B_4}$ the span $R$. It suffices to evaluate the endpoints, all grid thresholds and one point between successive thresholds. Applying Hoeffding's inequality~\cite{steerhoeff} to ten action means at each gate and request gives the simultaneous lower bound
\begin{equation}
 b=\min_a q^\top\widehat z_a^{\,\mathrm{test}}
   -R\sqrt{\frac{\log(40/0.025)}{2n}}.
\end{equation}
By linearity $b\le q^\top z$ for every fixed mixture, even when its weights depend on gate and request. For any such mixture with nonempty groups and error $\Delta$ as defined in the main text, $|p-1/2|\le\Delta$ by the left limit of the CDF at $t$. Thus
\begin{align}
 b&\le\Delta\big(\textstyle\sum_{j=1}^{51}|q_j|+2p|q_{52}|
                      +2(1-p)|q_{53}|\big)\nonumber\\
  &\le\Delta\big(\|q\|_1+2\Delta\big||q_{52}|-|q_{53}|\big|\big).
\end{align}
Inverting the increasing right side gives the last column of Table~\ref{supplement:tab:steer}. An empty group already forces a CDF gap of at least $1/2$. The comparison excludes policies that adapt to the input field or placement and applies only to this library and schedule.

\subsection{A uniform bound for intermediate requests}
Choose a corner with bilinear probabilities so that its mean requested pair is $(r,s)$. Let $\epsilon$ bound the corner CDF gaps. Convexity preserves that bound. Within one group, write $p_i$ for its mass at corner $i$, $u_i$ for its requested rate and $\eta$ for the largest corner rate error in that group. Conditional mixing reweights the corners by $p_i$. Its rate error is at most
\begin{equation}
 \eta+\frac{|\Cov(p_i,u_i)|}{\mathbb E p_i}
 \le\eta+\frac{(\max u_i-\min u_i)\epsilon}{1-2\epsilon}.
\end{equation}
Indeed, $p_i\in[1/2-\epsilon,1/2+\epsilon]$, and Cauchy--Schwarz bounds the covariance by the product of the two ranges divided by four. Apply this argument separately to the two groups using the simultaneous limits before rounding. This yields 2.54 and 2.93 pp as upper bounds on $\Delta$ over the entire rectangle at A and B. The $9\times9$ grid visualizes this mixture construction. It supplies no additional independent replicates.

\subsection{Correlation reversal with simultaneous coverage}
The integer charges give the input to the matching test. A change of distance threshold can change $B_d$ even with the entire phase configuration fixed. Thus $B_d$ is a spatial statistic of topological charges. Only the charges and specified loop degrees carry the winding interpretation.

For $X=\mathbf 1_{B_4}$, $Y=\mathbf 1_{\{M\ge t\}}$ and $p=P(Y=0)$, we have $\mathbb E[XY]=(1-p)s'$ and $\mathbb E[X]=pr'+(1-p)s'$. Subtraction gives Eq.~\eqref{eq:association} of the main article. The CDF bound gives $|p-1/2|\le\Delta$ by the left limit at $t$, so both groups have positive mass on the reported confidence event. On the same event,
\begin{equation}
 |(s'-r')-(s-r)|\le |s'-s|+|r'-r|\le 2\Delta .
\end{equation}
Using the larger of the two outward-rounded upper bounds, $\Delta\le0.0293$, gives $s'-r'\ge0.0114$ for the request $(0.16,0.23)$ and $s'-r'\le-0.2414$ for $(0.39,0.09)$ at both gates. These inequalities are consequences of the same simultaneous bounds conditional on the trained policies and reference. They require no additional draws. They establish a sign change of the ensemble covariance at a fixed geometric cutoff.

\subsection{Transfer across sizes and temperatures}
At both gates we test all combinations of $L=16,24,32$ and $T/T_*=0.95,1,1.05$. Each of the sixteen settings outside the primary test has 4096 fresh rows. We keep the reference CDF, the coherence split, the four requests and the matching radius fixed. The dipole strings retain their lengths in lattice spacings. Each wave retains one period across the array. At every setting the frozen controller exceeds five percentage points of error on at least one request. Refitting each policy on 6144 training rows per setting brings all four errors within five points only at $L=24$, $T/T_*=0.95$ at the two gates. These descriptive tests combine changes in the distribution of input fields with changes in how the prescribed interventions affect them.

\clearpage
\endgroup
\counterwithout*{equation}{section}

\onecolumngrid
\pdfbookmark[0]{References}{shared-references}
\begin{center}{\large\bfseries References\par}\end{center}
\vspace{.35em}
\twocolumngrid
\renewcommand{\bibsection}{}

\end{document}